\documentclass[12pt,letterpaper]{article}
\usepackage[margin=1.13in,top=1.02in,bottom=1.06in,footskip=29pt]{geometry}
\usepackage[T1]{fontenc}
\usepackage{lmodern,amsmath,amsthm,amssymb,mathtools,bm,booktabs}
\usepackage{microtype,setspace,enumitem,graphicx,tikz}
\usepackage[font=small,labelfont=bf,labelsep=period]{caption}
\usepackage[round,authoryear]{natbib}
\usepackage{placeins,needspace}
\definecolor{linkblue}{HTML}{164966}
\definecolor{ochre}{HTML}{B14323}
\definecolor{sea}{HTML}{155D89}
\definecolor{slate}{HTML}{404449}
\definecolor{sky}{HTML}{D6E8F1}
\definecolor{peach}{HTML}{E5A16A}
\definecolor{muted}{HTML}{A5A8AB}
\usepackage[pdfencoding=auto,psdextra,colorlinks=true,citecolor=linkblue,linkcolor=linkblue,urlcolor=linkblue,
pdftitle={Buyer-Optimal Search and Oligopoly Pricing},pdfauthor={Joosung Lee and Wenhao Li}]{hyperref}
\usepackage{bookmark}
\setlist[enumerate]{leftmargin=2.1em,itemsep=3pt,topsep=5pt}
\newtheorem{theorem}{Theorem}
\newtheorem{lemma}{Lemma}
\newtheorem{prop}{Proposition}

\theoremstyle{definition}
\newtheorem{example}{Example}
\newcommand{\E}{\mathbb E}
\newcommand{\Prb}{\mathbb P}
\newcommand{\dd}{\,\mathrm d}
\newcommand{\R}{\mathbb R}
\newcommand{\V}{\bar v}
\newcommand{\vp}{\underline v}
\newcommand{\po}{p^{o}}
\newcommand{\pb}{p^{B}}

\newcommand{\cs}{\mathrm{CS}}

\newcommand{\ind}{\mathbf 1}

\newcommand{\fnote}[1]{\par\vspace{-3pt}\begin{minipage}{.99\linewidth}\singlespacing\footnotesize #1\end{minipage}}
\newcommand{\phead}[1]{\par\medskip\noindent\textbf{#1}\enspace}
\newtheorem{definition}{Definition}
\newtheoremstyle{appproof}{8pt}{6pt}{\itshape}{}{\bfseries}{.}{.5em}{}
\theoremstyle{appproof}
\newtheorem{applemma}{Lemma}[section]
\newcommand{\db}{D^{B}}
\newcommand{\whcs}{\widehat{\cs}}
\newcommand{\vc}{\mathbf v}
\newcommand{\scost}{\mathbf s}

\newcommand{\mis}{\text{consumer does not purchase her favorite}}
\newcommand{\apstep}[1]{\par\needspace{4\baselineskip}\phead{#1}}
\newcommand{\pfend}{\unskip\nobreak\hfill\ensuremath{\square}\par}
\title{\Large\bfseries Buyer-Optimal Search and Oligopoly Pricing}
\author{Joosung Lee\\[3pt]
  \normalsize Sungkyunkwan University
  \and
  Wenhao Li\thanks{I used OpenAI's ChatGPT to assist in developing and checking mathematical arguments, reviewing the literature, and polishing the manuscript. I take full responsibility for the content of this paper.}\\[3pt]
  \normalsize HKU Business School}
\date{\normalsize December 18, 2026}

\begin{document}
\setlength{\abovedisplayskip}{8pt plus 2pt minus 3pt}
\setlength{\belowdisplayskip}{8pt plus 2pt minus 3pt}
\setlength{\abovedisplayshortskip}{3pt plus 1pt}
\setlength{\belowdisplayshortskip}{6pt plus 1pt}
\setlength{\jot}{4pt}
\hypersetup{pageanchor=false}
\maketitle
\thispagestyle{empty}
\vspace{.42in}
\begin{abstract}
\normalsize
\setstretch{1.17}
\noindent In online marketplaces, consumers search to discover products' prices and match values. A platform that knows consumers' match values can discipline oligopoly pricing by personalizing both the order in which consumers inspect products and the cost of inspecting the next product. By jointly designing the two, the platform can even eliminate market power entirely, driving prices to zero and delivering higher consumer surplus than under full-information Bertrand competition despite product differentiation. We characterize the consumer-optimal search design for any number of firms. An optimal design ranks products in descending order of match value, occasionally reversing the top two. When the second-best product comes first, the search cost equals the difference in match values, so that even the slightest price increase costs the firm the sale. In equilibrium, all consumers stop at their first inspection. In the limit as the number of firms grows, the optimal search design reduces prices by around 60\% relative to the Bertrand benchmark.
\end{abstract}
\clearpage
\hypersetup{pageanchor=true}
\setcounter{footnote}{0}
\setcounter{page}{1}
\section{Introduction}\label{sec:intro}

Online marketplaces have considerable control over how consumers search. They determine which products consumers encounter first and how easily they can discover alternatives. Moreover, with increasingly detailed information about consumers' preferences, platforms can personalize both dimensions of search. How should a platform use these instruments to promote competition among sellers and improve consumer welfare?

A natural approach is to make it as easy as possible for consumers to find and compare products. Indeed, a long-standing intuition in economics is that search frictions confer market power on firms. Eliminating these frictions would allow consumers to compare all available offers and induce firms to compete as in the standard Bertrand model. But even under Bertrand competition, product differentiation leaves firms with considerable market power. Can a platform use its knowledge of consumer preferences to intensify price competition beyond this benchmark?

We show that it can. By jointly designing the order and cost of search, a platform can even eliminate market power entirely, despite product differentiation. Perhaps more surprisingly, it can do so without any consumer searching beyond the first product in equilibrium.

Consider two firms selling differentiated products at zero marginal cost. Each consumer wishes to purchase at most one product and has independent valuations for the two products, uniformly distributed on $[0,1]$. The platform observes each consumer's valuations and commits to a personalized search order and search cost before firms simultaneously set prices. Each firm charges a single price to all consumers. Consumers learn both the price and their valuation for a product upon inspection. The first inspection is free.

Suppose the platform places every consumer's less preferred product first and sets the cost of inspecting her favorite equal to the difference between her two valuations.

To see how this design affects competition, consider a consumer whose lower valuation is $\$0.30$. Suppose both firms charge zero. Upon her first inspection, the consumer learns that she values the product at $\$0.30$. Although she knows neither her valuation for the other product nor the cost of inspecting it, she knows that whatever her valuation for the other product turns out to be, the gain from inspecting it is exactly offset by the search cost. She is therefore indifferent between purchasing the first product and continuing to search. Assume she stops when indifferent.

Now suppose the first firm raises its price by just one cent. The consumer strictly prefers to continue searching and purchases her favorite product instead. The same argument applies to every consumer with a positive lower valuation and every positive price increase. A firm that raises its price loses all its customers. Thus, both firms charging zero constitutes an equilibrium.

Every consumer purchases her less preferred product. Yet consumers are better off on average than under Bertrand competition, where they observe both prices and valuations without having to search. Consumer surplus increases by approximately $21\%$.

Can the platform do even better?

Eliminating market power comes at a cost. Every consumer forgoes the opportunity to purchase her favorite product. The optimal design places the less preferred product first for only some consumers.

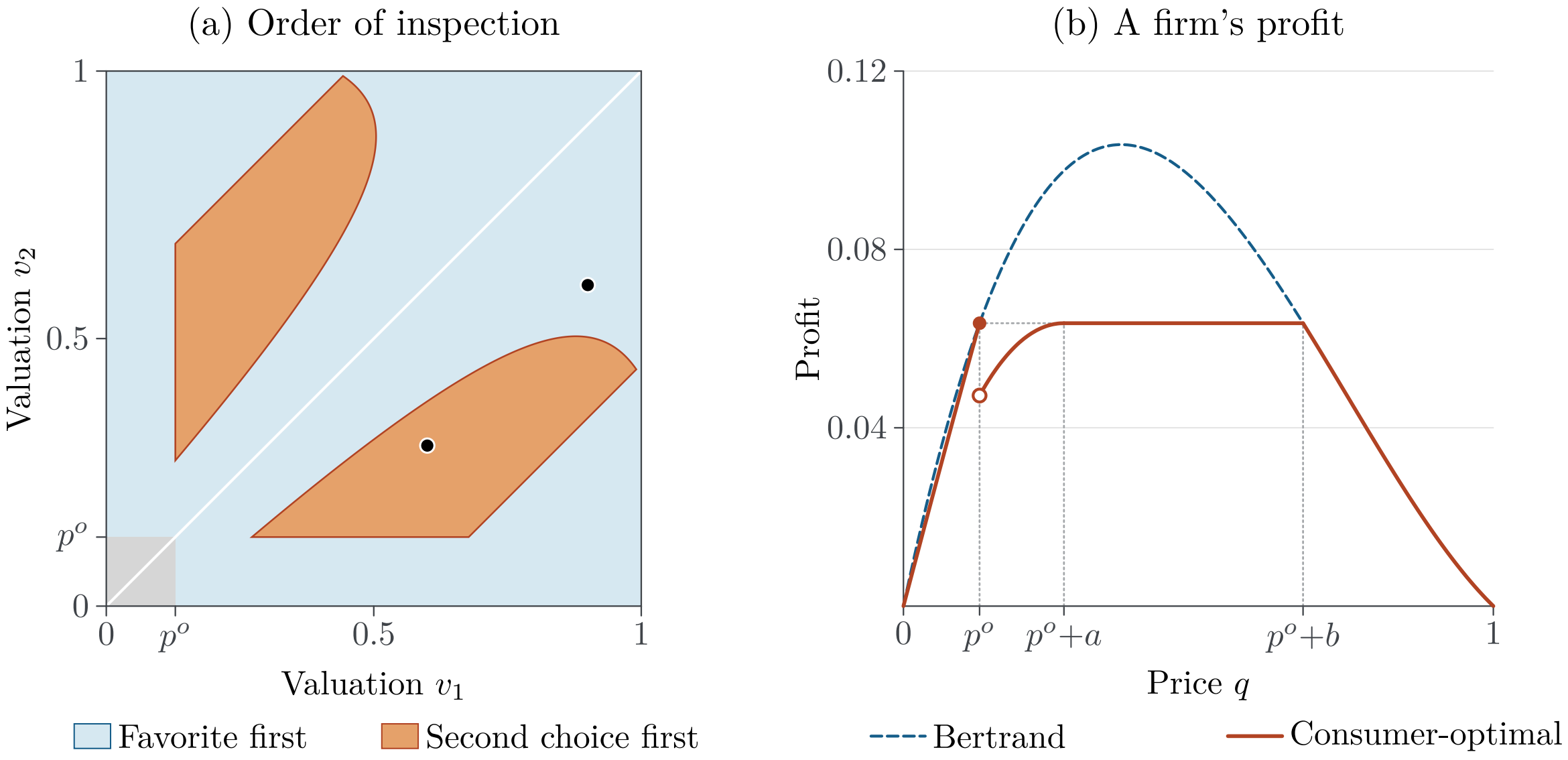
\begin{figure}[hbp]
\centering
\resizebox{.99\linewidth}{!}{\begin{tikzpicture}[font=\footnotesize,axis/.style={slate,line width=.45pt},guide/.style={muted,densely dotted,line width=.55pt},primary/.style={ochre,line width=1.12pt,line join=round},bench/.style={sea,dash pattern=on 3.2pt off 1.6pt,line width=.85pt},line cap=round]
\begin{scope}[x=5.55cm,y=5.55cm]
\fill[sky] (0,0) rectangle (1,1);
\fill[black!16] (0,0) rectangle (0.1290414,0.1290414);
\path[draw=ochre,fill=peach,line width=.5pt] plot coordinates {(0.272099,0.129041)(0.292984,0.146549)(0.313115,0.163302)(0.332527,0.179336)(0.351254,0.194686)
(0.369329,0.209383)(0.386781,0.223458)(0.403638,0.236937)(0.419928,0.249849)(0.435675,0.262219)
(0.450903,0.274069)(0.465635,0.285424)(0.479892,0.296303)(0.493695,0.306728)(0.507062,0.316718)
(0.520011,0.326289)(0.532560,0.335461)(0.544725,0.344249)(0.556522,0.352668)(0.567965,0.360733)
(0.579069,0.368459)(0.589846,0.375859)(0.600309,0.382945)(0.610471,0.389729)(0.620343,0.396223)
(0.629935,0.402438)(0.639259,0.408384)(0.648323,0.414071)(0.657139,0.419509)(0.665714,0.424706)
(0.674058,0.429672)(0.682178,0.434415)(0.690082,0.438942)(0.697779,0.443261)(0.705275,0.447380)
(0.712578,0.451305)(0.719693,0.455042)(0.726627,0.458599)(0.733387,0.461981)(0.739978,0.465194)
(0.746405,0.468244)(0.752675,0.471136)(0.758792,0.473875)(0.764760,0.476467)(0.770586,0.478915)
(0.776273,0.481224)(0.781825,0.483399)(0.787248,0.485444)(0.792545,0.487363)(0.797719,0.489160)
(0.802775,0.490838)(0.807716,0.492402)(0.812546,0.493854)(0.817267,0.495198)(0.821884,0.496437)
(0.826399,0.497574)(0.830815,0.498613)(0.835135,0.499556)(0.839362,0.500405)(0.843499,0.501164)
(0.847547,0.501835)(0.851510,0.502420)(0.855390,0.502922)(0.859189,0.503344)(0.862910,0.503687)
(0.866554,0.503953)(0.870123,0.504146)(0.873621,0.504265)(0.877048,0.504315)(0.880406,0.504296)
(0.883698,0.504210)(0.886925,0.504059)(0.890089,0.503845)(0.893191,0.503570)(0.896233,0.503234)
(0.899216,0.502840)(0.902143,0.502389)(0.905014,0.501883)(0.907831,0.501322)(0.910595,0.500708)
(0.913307,0.500043)(0.915970,0.499328)(0.918583,0.498564)(0.921149,0.497752)(0.923668,0.496893)
(0.926141,0.495989)(0.928570,0.495041)(0.930956,0.494049)(0.933299,0.493015)(0.935601,0.491939)
(0.937863,0.490823)(0.940085,0.489668)(0.942269,0.488474)(0.944415,0.487242)(0.946524,0.485974)
(0.948597,0.484670)(0.950636,0.483330)(0.952639,0.481957)(0.954610,0.480549)(0.956547,0.479109)
(0.958453,0.477637)(0.960327,0.476133)(0.962170,0.474599)(0.963983,0.473035)(0.965767,0.471441)
(0.967522,0.469819)(0.969249,0.468168)(0.970948,0.466490)(0.972621,0.464784)(0.974267,0.463053)
(0.975887,0.461295)(0.977482,0.459513)(0.979052,0.457705)(0.980597,0.455873)(0.982119,0.454018)
(0.983618,0.452139)(0.985094,0.450237)(0.986548,0.448313)(0.987979,0.446367)(0.989389,0.444400)
(0.990779,0.442412)(0.677408,0.129041)(0.272099,0.129041)} -- cycle;
\path[draw=ochre,fill=peach,line width=.5pt] plot coordinates {(0.129041,0.272099)(0.146549,0.292984)(0.163302,0.313115)(0.179336,0.332527)(0.194686,0.351254)
(0.209383,0.369329)(0.223458,0.386781)(0.236937,0.403638)(0.249849,0.419928)(0.262219,0.435675)
(0.274069,0.450903)(0.285424,0.465635)(0.296303,0.479892)(0.306728,0.493695)(0.316718,0.507062)
(0.326289,0.520011)(0.335461,0.532560)(0.344249,0.544725)(0.352668,0.556522)(0.360733,0.567965)
(0.368459,0.579069)(0.375859,0.589846)(0.382945,0.600309)(0.389729,0.610471)(0.396223,0.620343)
(0.402438,0.629935)(0.408384,0.639259)(0.414071,0.648323)(0.419509,0.657139)(0.424706,0.665714)
(0.429672,0.674058)(0.434415,0.682178)(0.438942,0.690082)(0.443261,0.697779)(0.447380,0.705275)
(0.451305,0.712578)(0.455042,0.719693)(0.458599,0.726627)(0.461981,0.733387)(0.465194,0.739978)
(0.468244,0.746405)(0.471136,0.752675)(0.473875,0.758792)(0.476467,0.764760)(0.478915,0.770586)
(0.481224,0.776273)(0.483399,0.781825)(0.485444,0.787248)(0.487363,0.792545)(0.489160,0.797719)
(0.490838,0.802775)(0.492402,0.807716)(0.493854,0.812546)(0.495198,0.817267)(0.496437,0.821884)
(0.497574,0.826399)(0.498613,0.830815)(0.499556,0.835135)(0.500405,0.839362)(0.501164,0.843499)
(0.501835,0.847547)(0.502420,0.851510)(0.502922,0.855390)(0.503344,0.859189)(0.503687,0.862910)
(0.503953,0.866554)(0.504146,0.870123)(0.504265,0.873621)(0.504315,0.877048)(0.504296,0.880406)
(0.504210,0.883698)(0.504059,0.886925)(0.503845,0.890089)(0.503570,0.893191)(0.503234,0.896233)
(0.502840,0.899216)(0.502389,0.902143)(0.501883,0.905014)(0.501322,0.907831)(0.500708,0.910595)
(0.500043,0.913307)(0.499328,0.915970)(0.498564,0.918583)(0.497752,0.921149)(0.496893,0.923668)
(0.495989,0.926141)(0.495041,0.928570)(0.494049,0.930956)(0.493015,0.933299)(0.491939,0.935601)
(0.490823,0.937863)(0.489668,0.940085)(0.488474,0.942269)(0.487242,0.944415)(0.485974,0.946524)
(0.484670,0.948597)(0.483330,0.950636)(0.481957,0.952639)(0.480549,0.954610)(0.479109,0.956547)
(0.477637,0.958453)(0.476133,0.960327)(0.474599,0.962170)(0.473035,0.963983)(0.471441,0.965767)
(0.469819,0.967522)(0.468168,0.969249)(0.466490,0.970948)(0.464784,0.972621)(0.463053,0.974267)
(0.461295,0.975887)(0.459513,0.977482)(0.457705,0.979052)(0.455873,0.980597)(0.454018,0.982119)
(0.452139,0.983618)(0.450237,0.985094)(0.448313,0.986548)(0.446367,0.987979)(0.444400,0.989389)
(0.442412,0.990779)(0.129041,0.677408)(0.129041,0.272099)} -- cycle;
\draw[white,line width=.8pt] (0,0)--(1,1);
\draw[axis] (0,0) rectangle (1,1);
\foreach \x/\t in {0/0,0.1290414/{\po},.5/{0.5},1/1}{
\draw[axis] (\x,0)--++(0,-.018) node[below,inner sep=2pt] {$\t$};
\draw[axis] (0,\x)--++(-.018,0) node[left,inner sep=2pt] {$\t$};}
\foreach \x/\y in {.6/.3,.9/.6}{\filldraw[fill=black,draw=white,line width=.6pt] (\x,\y) circle[radius=2.1pt];}
\node at (.5,-.148) {Valuation $v_1$};
\node[rotate=90] at (-.16,.5) {Valuation $v_2$};
\node[font=\small] at (.5,1.085) {(a) Order of inspection};
\fill[sky,draw=sea,line width=.4pt] (-.06,-.266) rectangle (.008,-.22);
\node[right,inner sep=2pt] at (.008,-.243){Favorite first};
\fill[peach,draw=ochre,line width=.4pt] (.515,-.266) rectangle (.583,-.22);
\node[right,inner sep=2pt] at (.583,-.243){Second choice first};
\end{scope}
\begin{scope}[shift={(8.27,0)},x=6.12cm,y=46.25cm]
\node[font=\small] at (.5,.1302){(b) A firm's profit};
\foreach \y in {.04,.08,.12}{
\draw[black!12,line width=.35pt] (0,\y)--(1,\y);
\draw[axis] (0,\y)--++(-.015,0) node[left,inner sep=2pt] {$0\y$};}
\foreach \x/\t in {0/0,0.1290414/\po,0.2720993/{\po{+}a},0.6774083/{\po{+}b},1/1}{
\draw[axis] (\x,0)--++(0,-.002) node[below,inner sep=2pt] {$\t$};}
\draw[guide] (0.1290414,0)--(0.1290414,0.0634463)--(0.6774083,0.0634463)--(0.6774083,0);
\draw[guide] (0.2720993,0)--(0.2720993,0.0634463);
\draw[axis] (0,.12)--(0,0)--(1,0);
\node[rotate=90] at (-.163,.06) {Profit};
\node at (.5,-.01776){Price $q$};
\draw[bench] plot coordinates {(0.000000,0.000000)(0.005000,0.003079)(0.010000,0.006107)(0.015000,0.009086)(0.020000,0.012014)
(0.025000,0.014893)(0.030000,0.017721)(0.035000,0.020500)(0.040000,0.023229)(0.045000,0.025907)
(0.050000,0.028536)(0.055000,0.031114)(0.060000,0.033643)(0.065000,0.036122)(0.070000,0.038550)
(0.075000,0.040929)(0.080000,0.043257)(0.085000,0.045536)(0.090000,0.047764)(0.095000,0.049943)
(0.100000,0.052072)(0.105000,0.054150)(0.110000,0.056179)(0.115000,0.058157)(0.120000,0.060086)
(0.125000,0.061964)(0.130000,0.063793)(0.135000,0.065574)(0.140000,0.067309)(0.145000,0.068997)
(0.150000,0.070640)(0.155000,0.072238)(0.160000,0.073791)(0.165000,0.075300)(0.170000,0.076764)
(0.175000,0.078185)(0.180000,0.079563)(0.185000,0.080897)(0.190000,0.082189)(0.195000,0.083439)
(0.200000,0.084647)(0.205000,0.085813)(0.210000,0.086938)(0.215000,0.088023)(0.220000,0.089067)
(0.225000,0.090072)(0.230000,0.091037)(0.235000,0.091962)(0.240000,0.092849)(0.245000,0.093697)
(0.250000,0.094508)(0.255000,0.095280)(0.260000,0.096016)(0.265000,0.096714)(0.270000,0.097376)
(0.275000,0.098001)(0.280000,0.098591)(0.285000,0.099145)(0.290000,0.099664)(0.295000,0.100149)
(0.300000,0.100599)(0.305000,0.101015)(0.310000,0.101397)(0.315000,0.101747)(0.320000,0.102063)
(0.325000,0.102348)(0.330000,0.102600)(0.335000,0.102820)(0.340000,0.103009)(0.345000,0.103167)
(0.350000,0.103294)(0.355000,0.103392)(0.360000,0.103459)(0.365000,0.103497)(0.370000,0.103506)
(0.375000,0.103486)(0.380000,0.103438)(0.385000,0.103362)(0.390000,0.103258)(0.395000,0.103128)
(0.400000,0.102970)(0.405000,0.102786)(0.410000,0.102576)(0.415000,0.102340)(0.420000,0.102078)
(0.425000,0.101792)(0.430000,0.101482)(0.435000,0.101147)(0.440000,0.100788)(0.445000,0.100406)
(0.450000,0.100000)(0.455000,0.099572)(0.460000,0.099122)(0.465000,0.098650)(0.470000,0.098156)
(0.475000,0.097641)(0.480000,0.097105)(0.485000,0.096548)(0.490000,0.095972)(0.495000,0.095376)
(0.500000,0.094760)(0.505000,0.094126)(0.510000,0.093473)(0.515000,0.092802)(0.520000,0.092113)
(0.525000,0.091406)(0.530000,0.090683)(0.535000,0.089942)(0.540000,0.089186)(0.545000,0.088413)
(0.550000,0.087625)(0.555000,0.086822)(0.560000,0.086004)(0.565000,0.085171)(0.570000,0.084325)
(0.575000,0.083464)(0.580000,0.082590)(0.585000,0.081704)(0.590000,0.080805)(0.595000,0.079893)
(0.600000,0.078970)(0.605000,0.078035)(0.610000,0.077089)(0.615000,0.076133)(0.620000,0.075166)
(0.625000,0.074189)(0.630000,0.073203)(0.635000,0.072208)(0.640000,0.071203)(0.645000,0.070190)
(0.650000,0.069169)(0.655000,0.068141)(0.660000,0.067105)(0.665000,0.066062)(0.670000,0.065013)
(0.675000,0.063957)(0.680000,0.062895)(0.685000,0.061828)(0.690000,0.060756)(0.695000,0.059680)
(0.700000,0.058599)(0.705000,0.057514)(0.710000,0.056425)(0.715000,0.055333)(0.720000,0.054239)
(0.725000,0.053142)(0.730000,0.052043)(0.735000,0.050942)(0.740000,0.049840)(0.745000,0.048736)
(0.750000,0.047633)(0.755000,0.046529)(0.760000,0.045425)(0.765000,0.044322)(0.770000,0.043220)
(0.775000,0.042119)(0.780000,0.041019)(0.785000,0.039922)(0.790000,0.038827)(0.795000,0.037735)
(0.800000,0.036647)(0.805000,0.035561)(0.810000,0.034480)(0.815000,0.033403)(0.820000,0.032331)
(0.825000,0.031263)(0.830000,0.030201)(0.835000,0.029145)(0.840000,0.028095)(0.845000,0.027052)
(0.850000,0.026015)(0.855000,0.024986)(0.860000,0.023965)(0.865000,0.022951)(0.870000,0.021946)
(0.875000,0.020950)(0.880000,0.019963)(0.885000,0.018985)(0.890000,0.018018)(0.895000,0.017060)
(0.900000,0.016114)(0.905000,0.015178)(0.910000,0.014254)(0.915000,0.013342)(0.920000,0.012441)
(0.925000,0.011554)(0.930000,0.010679)(0.935000,0.009818)(0.940000,0.008970)(0.945000,0.008136)
(0.950000,0.007317)(0.955000,0.006512)(0.960000,0.005723)(0.965000,0.004949)(0.970000,0.004192)
(0.975000,0.003450)(0.980000,0.002725)(0.985000,0.002017)(0.990000,0.001327)(0.995000,0.000654)
(1.000000,0.000000)};
\draw[primary] plot coordinates {(0.000000,0.000000)(0.004033,0.002016)(0.008065,0.004032)(0.012098,0.006048)(0.016130,0.008063)
(0.020163,0.010077)(0.024195,0.012091)(0.028228,0.014103)(0.032260,0.016113)(0.036293,0.018123)
(0.040325,0.020130)(0.044358,0.022135)(0.048391,0.024139)(0.052423,0.026139)(0.056456,0.028138)
(0.060488,0.030133)(0.064521,0.032126)(0.068553,0.034116)(0.072586,0.036102)(0.076618,0.038084)
(0.080651,0.040063)(0.084683,0.042038)(0.088716,0.044009)(0.092748,0.045975)(0.096781,0.047937)
(0.100814,0.049894)(0.104846,0.051847)(0.108879,0.053794)(0.112911,0.055736)(0.116944,0.057672)
(0.120976,0.059603)(0.125009,0.061528)(0.129041,0.063446)};
\draw[primary] plot coordinates {(0.129041,0.047229)(0.132618,0.048064)(0.136194,0.048876)(0.139771,0.049664)(0.143347,0.050429)
(0.146924,0.051170)(0.150500,0.051888)(0.154077,0.052583)(0.157653,0.053255)(0.161229,0.053904)
(0.164806,0.054530)(0.168382,0.055134)(0.171959,0.055715)(0.175535,0.056274)(0.179112,0.056811)
(0.182688,0.057326)(0.186265,0.057819)(0.189841,0.058290)(0.193417,0.058740)(0.196994,0.059168)
(0.200570,0.059575)(0.204147,0.059961)(0.207723,0.060325)(0.211300,0.060669)(0.214876,0.060992)
(0.218453,0.061294)(0.222029,0.061576)(0.225605,0.061838)(0.229182,0.062079)(0.232758,0.062300)
(0.236335,0.062501)(0.239911,0.062683)(0.243488,0.062844)(0.247064,0.062987)(0.250641,0.063109)
(0.254217,0.063213)(0.257794,0.063297)(0.261370,0.063363)(0.264946,0.063409)(0.268523,0.063437)
(0.272099,0.063446)};
\draw[primary] (0.2720993,0.0634463)--(0.6774083,0.0634463);
\draw[primary] plot coordinates {(0.677408,0.063446)(0.683860,0.062072)(0.690312,0.060689)(0.696764,0.059299)(0.703216,0.057901)
(0.709668,0.056498)(0.716119,0.055089)(0.722571,0.053675)(0.729023,0.052257)(0.735475,0.050837)
(0.741927,0.049415)(0.748379,0.047991)(0.754830,0.046566)(0.761282,0.045142)(0.767734,0.043719)
(0.774186,0.042298)(0.780638,0.040879)(0.787090,0.039464)(0.793541,0.038054)(0.799993,0.036648)
(0.806445,0.035248)(0.812897,0.033855)(0.819349,0.032470)(0.825801,0.031093)(0.832252,0.029725)
(0.838704,0.028367)(0.845156,0.027019)(0.851608,0.025684)(0.858060,0.024360)(0.864512,0.023050)
(0.870963,0.021753)(0.877415,0.020472)(0.883867,0.019206)(0.890319,0.017956)(0.896771,0.016724)
(0.903223,0.015509)(0.909674,0.014314)(0.916126,0.013138)(0.922578,0.011982)(0.929030,0.010848)
(0.935482,0.009735)(0.941934,0.008646)(0.948385,0.007580)(0.954837,0.006538)(0.961289,0.005522)
(0.967741,0.004532)(0.974193,0.003569)(0.980645,0.002633)(0.987096,0.001726)(0.993548,0.000848)
(1.000000,0.000000)};
\fill[ochre] (0.1290414,0.0634463) circle[radius=2pt];
\draw[ochre,line width=.85pt,fill=white] (0.1290414,0.0472289) circle[radius=1.9pt];
\draw[bench] (-.055,-.02916)--(.037,-.02916);
\node[right,inner sep=2pt] at (.037,-.02916) {Bertrand};
\draw[primary] (.55,-.02916)--(.642,-.02916);
\node[right,inner sep=2pt] at (.642,-.02916) {Consumer-optimal};
\end{scope}
\end{tikzpicture}
}%
\caption{Consumer-optimal search design in the uniform example}\label{fig:duo}
\fnote{In panel (a), neither valuation in the gray square exceeds the equilibrium price $\po$. The two dots mark consumers with the same valuation difference. Panel (b) holds the rival's price fixed at $\po$ under both designs. The filled dot gives equilibrium profit. The open circle gives the limit of profit as the firm's price approaches $\po$ from above.}
\end{figure}

Figure~\ref{fig:duo} illustrates the optimal design in the uniform example. For consumers in the two orange regions of panel (a), the platform places the less preferred product first and sets the search cost equal to the difference in valuations. For all other consumers, the platform places the favorite product first and sets the search cost to zero. Notice that the platform reverses the search order only for consumers with intermediate differences in valuations.

In equilibrium, both firms charge $\$0.129$, compared with $\$0.414$ under Bertrand competition. Every consumer stops at her first inspection, and every consumer whose highest valuation exceeds the equilibrium price makes a purchase. Approximately a quarter of consumers purchase their less preferred products, and no consumer incurs search costs.

Panel (b) illustrates how the optimal design sustains such a low price. Even the slightest price increase causes a firm to lose all consumers who purchase its product as their second choice, resulting in a discontinuous drop in profit. Perhaps more surprisingly, each firm is indifferent between charging the equilibrium price and any price between $\$0.272$ and $\$0.677$. Its demand is unit elastic over this entire interval.

Taking into account both the gains from lower prices and the losses from purchasing less preferred products, consumer surplus increases from $0.276$ to $0.446$, an improvement of approximately $61\%$ over Bertrand competition.

Why does the optimal design reverse the search order only for consumers with intermediate differences in valuations? One might conjecture that the platform should reverse the order for consumers whose valuations are closest, as they have the least to lose from purchasing their less preferred products. But these are precisely the consumers for whom firms already compete most fiercely under Bertrand competition.

Consider a firm contemplating a price increase of $\$0.20$. A consumer who prefers its product by only $\$0.05$ would switch to its rival even under Bertrand competition, provided both products yield nonnegative payoffs at the original price. Reversing her search order does nothing to deter this price increase. At the other extreme, when both products yield nonnegative payoffs, reversing the search order for a consumer who prefers its product by $\$0.60$ is twice as costly as doing so for one who prefers it by $\$0.30$, yet equally effective in deterring the increase.

The difficulty is that the platform must deter all possible price increases simultaneously. Suppose consumers could observe both prices and valuations without searching. Holding its rival's price fixed at $\$0.129$, a firm could profitably raise its price, as illustrated by the blue dashed curve in panel (b). Among all such price increases, the one that requires the platform to reduce the firm's sales the most to render it unprofitable is $a=\$0.143$. Consumers with smaller differences in valuations cannot help deter this increase. Once the platform deters this increase, it also deters all smaller ones. At the other end, price increases exceeding $b=\$0.548$ are unprofitable even when consumers can compare both products for free. This explains why the orange regions in panel (a) are confined to valuation differences between $a$ and $b$, precisely the interval over which price increases leave the firm's profit unchanged in panel (b).

How much of the preceding analysis extends beyond the uniform example? Our main result characterizes the consumer-optimal search design for any number of firms and any distribution of i.i.d.\ valuations with a log-concave density. We focus on symmetric pure-strategy pricing equilibria.

With more than two firms, the platform has considerably more flexibility in designing search. It can personalize the entire order in which consumers inspect products, potentially inducing them to inspect several products before making a purchase. Nevertheless, we show that the platform need only know each consumer's two highest valuations and the identities of the corresponding firms.

The optimal design takes essentially the same form as in our duopoly example. It ranks products in descending order of valuation, occasionally reversing the top two. Such reversals occur only for intermediate differences between the two highest valuations. Whenever the platform reverses the order, it sets the cost of the second inspection equal to the difference between these valuations. Otherwise, it makes search free.

Several equilibrium properties also generalize. Every consumer stops at her first inspection, and every consumer whose highest valuation exceeds the equilibrium price makes a purchase. The equilibrium price is strictly positive but strictly below the Bertrand benchmark. Moreover, each firm is indifferent between charging the equilibrium price and a continuum of higher prices. Consumer surplus strictly exceeds that under Bertrand competition.

Does search design still matter when there are many firms? As the number of firms grows, consumers have increasingly close substitutes for their favorite products, leaving firms with little market power even under Bertrand competition. One might therefore expect the scope for intensifying price competition through search design to diminish.

Yet the same force that intensifies price competition also makes it less costly for the platform to reverse the search order. As consumers' two highest valuations become closer, they have less to lose from purchasing their second choices.

We show that these two effects are of the same order. To quantify them, we return to the uniform example. As the number of firms grows, the fraction of consumers purchasing their second choices converges to $19.6\%$. The optimal search design reduces equilibrium prices by approximately $64\%$ relative to the Bertrand benchmark in the limit. Even after accounting for the losses from purchasing second choices, consumers retain approximately two-thirds of the price reduction as gains in consumer surplus.

\subsection*{Related Literature}

Our paper contributes to the literature on consumer search and oligopoly pricing by studying how a platform can jointly design personalized search orders and search costs to maximize consumer surplus.

The closest papers are \citet{CHL} and \citet{FFKT}. \citet{CHL} study how a platform can condition the search order on firms' prices and characterize the consumer-optimal search algorithm. \citet{FFKT} study how a platform can jointly determine which firm receives prominence based on prices and how costly it is to inspect the remaining products. In both papers, a platform can intensify price competition by rewarding firms that charge lower prices with more prominent positions.

Our platform, by contrast, knows consumers' preferences but cannot condition either the search order or the search cost on prices. A firm that raises its price receives exactly the same number of first visits as before. Nevertheless, by personalizing both instruments, the platform can make these consumers sufficiently responsive to price increases to eliminate market power entirely.

Our paper also builds on the literature on prominence and ordered search \citep{AVZ,Zhou,Armstrong}, which studies how a firm's position in the search order affects its pricing incentives. With personalized search orders, what matters is also \emph{which} consumers inspect a firm first. In our duopoly example, each firm receives half of all first visits under both the Bertrand benchmark with favorite products placed first and the design that eliminates market power.

Particularly related is the work of \citet{HJ}, who show that an intermediary can induce firms to lower prices by diverting consumers from their preferred stores, thereby changing the composition of demand each store faces. Our analysis highlights the importance of jointly designing the search order and search cost. In our setting, placing every consumer's less preferred product first has no effect on equilibrium prices if further search is free. Likewise, no choice of search costs can improve upon the Bertrand benchmark if every consumer's favorite product comes first. Together, however, the two instruments can eliminate market power entirely.

Our paper is also closely related to the literature on consumer-optimal information design. \citet{RS} characterize the information structure that maximizes consumer surplus under monopoly. \citet{AZ} study the corresponding problem under duopoly. They show that the consumer-optimal information structure makes products appear closer substitutes, intensifying price competition at the expense of inducing some consumers to purchase their less preferred products.

Our optimal search design shares two striking features with the optimal information structure in \citet{AZ}. Both induce some consumers to purchase their less preferred products, and both generate unit-elastic residual demand over an interval of prices above the equilibrium price. The underlying mechanisms, however, are quite different. In \citet{AZ}, consumers purchase their less preferred products because they are imperfectly informed about their preferences. In our opening example, a consumer purchases her less preferred product knowing that she prefers the other. Whatever the difference in valuations turns out to be, the cost of inspecting her favorite exactly offsets the gain from doing so.

Our paper is also related to the literature on matching with endogenous prices. \citet{CS} show that a platform can benefit consumers by distorting the matching between consumers and sellers who subsequently set prices. \citet{Li} studies how a platform can design consumers' consideration sets to maximize consumer surplus. In both \citet{Li} and our paper, the optimal design induces some consumers to purchase their less preferred products to intensify price competition.

The distinction between the two instruments is economically consequential. In \citet{Li}, the platform can freely design consumers' consideration sets, whereas in our model, consideration sets emerge endogenously from consumers' search decisions. Yet, perhaps surprisingly, search design can be more powerful in disciplining prices. It can drive prices to zero while delivering higher consumer surplus than under Bertrand competition, an outcome impossible under consideration set design.

The key difference is that in \citet{Li}, showing a consumer only her less preferred product makes her a captive customer of the firm. In our model, placing her less preferred product first and setting the search cost equal to the difference in valuations makes her sensitive to even the slightest price increase. In the uniform duopoly example, optimal search design increases consumer surplus by approximately $61\%$ relative to the Bertrand benchmark, compared with $41\%$ under optimal consideration set design.

Finally, our large-market analysis builds on \citet{Gabaix}, who show how the upper tail of the valuation distribution determines the rate at which equilibrium markups decline as the number of firms grows. We show that the same feature of the valuation distribution also determines the extent to which a platform can further intensify price competition through search design. In particular, even as the number of firms approaches infinity, it remains optimal to place the second-best product first for a strictly positive fraction of consumers.
\FloatBarrier%
\section{The Model}\label{sec:model}
\subsection{Environment}

There are $n\geq 2$ firms, each selling a differentiated product at zero marginal cost, and a unit mass of consumers. Each consumer wishes to purchase at most one product. Her valuations for the $n$ products, denoted by $\vc=(v_1,\ldots,v_n)$, are independently drawn from a common distribution $F$ with a log-concave density $f$ on $[\vp,\V]\subseteq\R_+$. A consumer who purchases product $i$ at price $p_i$ obtains a payoff of $v_i-p_i$, less any search costs incurred. Her outside option is normalized to zero.

Consumers can inspect and purchase products only through a platform. The platform observes each consumer's valuations, whereas neither consumers nor firms initially observe their realizations. The platform seeks to maximize aggregate consumer surplus.

A \emph{search design} specifies, for each realization of $\vc$, a possibly stochastic search order and a vector of search costs. Formally, a search design is a measurable mapping
\[
 \sigma:[\vp,\V]^n\longrightarrow\Delta(\Pi_n\times\R_+^{n-1}),
\]
where $\Pi_n$ denotes the set of permutations of the $n$ products. A realization $(\pi,\scost)=(\pi,s_2,\ldots,s_n)$ specifies the order in which the consumer can inspect products and the cost of each subsequent inspection. The first inspection is free.

Search costs capture the time and effort required to discover additional products. A platform can influence these costs through the placement of advertisements or other content of little interest to the consumer. For instance, the platform can intersperse relevant products with irrelevant advertisements, personalizing both the number and placement of these advertisements. The consumer must browse through this content to discover the next product, without knowing in advance how much browsing will be required.

We restrict attention to symmetric search designs.\footnote{Our characterization remains valid if we allow asymmetric search designs while maintaining the restriction to symmetric pure-strategy pricing equilibria.} That is, the search design treats firms symmetrically up to a relabeling of products. Formally, for any permutation $\tau$ of product identities, if $(\pi,\scost)$ is distributed according to $\sigma(\vc)$, then $(\tau\circ\pi,\scost)$ is distributed according to $\sigma(\tau\vc)$, where $(\tau\vc)_{\tau(i)}=v_i$.

The timing is as follows.
\begin{enumerate}
\item The platform publicly commits to a search design $\sigma$.
\item Firms simultaneously set nonnegative prices. Each firm charges a single price to all consumers. Firms observe the search design but do not observe individual consumers' realized search orders or search costs.
\item Consumers sequentially inspect products according to their assigned search orders. After each inspection, a consumer decides whether to continue searching, purchase any previously inspected product, or leave the market without purchasing.
\end{enumerate}

Consumers observe neither their assigned search orders nor their search costs in advance. Upon each inspection, a consumer learns the identity of the product, its price, her valuation for it, and the search cost incurred. She forms beliefs about the remaining products and search costs based on the publicly announced search design and her search history. Consumers have free recall but cannot deviate from their assigned search orders.

\subsection{Equilibrium and Consumer Surplus}

We focus on symmetric pure-strategy pricing equilibria. Given a search design $\sigma$ and a candidate equilibrium price $p$, each consumer expects every uninspected firm to charge $p$. She updates her beliefs about the remaining valuations, search order, and search costs according to Bayes' rule whenever possible. Observing a price different from $p$ does not affect these beliefs or her expectations about other firms' prices. This is consistent with the assumption that firms observe neither consumers' valuations nor their realized search orders and search costs.

At each inspection, the consumer chooses whether to stop or continue searching to maximize her expected payoff. We adopt the convention that consumers stop when indifferent between stopping and continuing. Ties between products or with the outside option have probability zero at any fixed price profile. Statements about individual consumers are understood up to sets of measure zero.

Let $D_i(q,p\mid\sigma)$ denote firm $i$'s demand when it charges $q$ and all other firms charge $p$, given the search design $\sigma$ and consumers' optimal search behavior.

\begin{definition}
A search design $\sigma$ \emph{implements} a price $p$ if, for every firm $i$,
\begin{equation}\label{eq:IC}
 pD_i(p,p\mid\sigma)\geq qD_i(q,p\mid\sigma)
 \qquad\text{for all }q\geq0.
\end{equation}
\end{definition}

Let $I$ denote the product purchased by a consumer, with $I=0$ indicating no purchase, and let $K$ denote the number of products she inspects. Consumer surplus is given by
\[
 \cs(\sigma,p)=\E\left[\sum_{i=1}^n\ind_{\{I=i\}}(v_i-p)-\sum_{k=2}^{K}s_k\right].
\]
The platform's problem is
\[
 \max_{\sigma,p}\ \cs(\sigma,p)
 \qquad\text{subject to }\sigma\text{ implementing }p.
\]
We refer to a solution $(\sigma^o,\po)$ as a \emph{consumer-optimal search design and price}. As is standard in the design literature, we evaluate a search design at the equilibrium most favorable to consumers whenever it admits multiple symmetric pure-strategy pricing equilibria.%
\section{The Bertrand Benchmark}\label{sec:bertrand}

Suppose consumers observe all prices and valuations without searching. We refer to the resulting equilibrium as the \emph{Bertrand benchmark}.

Let $X$ and $Y$ denote a consumer's highest and second-highest valuations, respectively. Let $W$ denote the highest valuation among a given firm's $n-1$ rivals. When the firm charges $q$ and all its rivals charge $p$, its demand is
\[
 \db(q,p)=\E[1-F(q+(W-p)_+)].
\]
The following lemma characterizes the Bertrand benchmark.

\begin{lemma}\label{lem:full}
There exists a unique symmetric Bertrand equilibrium. The equilibrium price $\pb>0$ satisfies
\[
 \pb\,\E[f(\max\{W,\pb\})]=\frac{1-F(\pb)^n}{n}.
\]
Moreover, at any common price $p<\pb$, each firm has a profitable upward price deviation.
\end{lemma}

Consumer surplus under the Bertrand benchmark is therefore $\cs^B=\E[(X-\pb)_+]$.

Can the platform improve upon this benchmark through search design? The following proposition establishes two necessary features of any improvement.

\begin{prop}\label{prop:free}
The maximum attainable consumer surplus equals $\cs^B$ under either of the following restrictions.
\begin{enumerate}
\item Search is free for every consumer.
\item Every consumer's favorite product is placed first.
\end{enumerate}
\end{prop}

The intuition is simple. Under either restriction, at any common price, every consumer whose highest valuation exceeds the price purchases her favorite product. Now consider a firm contemplating a price increase. Any consumer who would purchase its product at the higher price under Bertrand competition must still purchase it under the search design. She necessarily reaches the firm before learning of its price increase, and even inspecting every competing product would leave her with no better alternative. Consequently, a price increase is at least as profitable as under Bertrand competition.

Thus, improving upon the Bertrand benchmark requires both placing less preferred products first for some consumers and introducing positive search costs. As the example in the introduction illustrates, jointly designing these two instruments can eliminate market power entirely. We now turn to their optimal design.%
\section{Consumer-Optimal Search Design}\label{sec:optimal}

We now characterize the consumer-optimal search design for any number of firms. Recall that $X$ and $Y$ denote a consumer's highest and second-highest valuations, respectively. Let $\Delta=X-Y$ denote the difference between them.

\begin{theorem}[Consumer-Optimal Search Design]\label{thm:main}
For any $n\geq2$, a consumer-optimal search design and price $(\sigma^o,\po)$ exist. A consumer-optimal search design takes the following form.
\begin{enumerate}
\item \textbf{Search order.} Products are ranked in descending order of valuation, with the top two reversed if and only if
\[
 a<\Delta<c\quad\text{and}\quad \po\leq Y\leq k(\Delta),
\]
for some $0<a<c$ and cutoff function $k$.
\item \textbf{Search costs.} Whenever the top two products are reversed, the cost of the second inspection equals $\Delta$. All other inspections are free.
\end{enumerate}
Under this design, every consumer stops at her first inspection. Moreover, every consumer-optimal search design and associated equilibrium satisfy the following properties.
\begin{enumerate}
\item \textbf{Prices and consumer surplus.} $0<\po<\pb$ and $\cs(\sigma^o,\po)>\cs^B$.
\item \textbf{Allocation.} Every consumer whose highest valuation exceeds $\po$ purchases one of her two most preferred products. No consumer incurs search costs.
\item \textbf{Pricing incentives.} Each firm is indifferent between charging the equilibrium price and every price in a nondegenerate interval strictly above it.
\end{enumerate}
\end{theorem}

Several features of the optimal design are worth emphasizing.

First, the optimal design is remarkably simple. Although the platform can randomize over all possible search orders and personalize the cost of every inspection, it suffices to determine which of the two most preferred products comes first and how costly it is to inspect the second. The remaining products can be listed in any order. This observation allows us to characterize the consumer-optimal search design for an arbitrary number of firms, whereas the characterization of consumer-optimal consideration set design in \citet{Li} is confined to duopoly.

Second, the platform reverses the search order only for consumers with intermediate differences in their two highest valuations. This feature distinguishes our optimal design from the consumer-optimal consideration set design in \citet{Li}. Both designs, however, share a cutoff structure along each diagonal of equal valuation differences. In \citet{Li}, consumers with lower valuations are more sensitive to price increases when shown only their less preferred products. Here, all such consumers are extremely sensitive to price increases. Even the slightest price increase induces them to switch. Consequently, reversing the search order for the same mass of consumers with the highest valuations along each diagonal would be equally optimal.

Third, the optimal design involves no exclusion. Although the platform can effectively prevent a consumer from purchasing any product by making further search sufficiently costly when her first valuation is below the price, it is never optimal to do so when her highest valuation exceeds the equilibrium price. This contrasts with \citet{Li}, where consumer-optimal consideration set design can involve exclusion even under independent uniform valuations.

Finally, the optimal design intensifies price competition without inducing any search expenditure in equilibrium. What disciplines firms is the search consumers would undertake if prices were higher.

\subsection{The Cost of Intensifying Price Competition}\label{sec:bound}

We prove Theorem~\ref{thm:main} in several steps. First, we derive an upper bound on consumer surplus attainable at any given equilibrium price. We then characterize the least costly way to deter firms from raising their prices. Finally, we establish that under any consumer-optimal search design and associated equilibrium, every consumer whose highest valuation exceeds the equilibrium price makes a purchase, and we determine the consumer-optimal price. We first resolve the question of exclusion for duopoly before extending the analysis to an arbitrary number of firms.

Fix a candidate equilibrium price $p\in(0,\pb]$. If every consumer purchased her favorite product whenever its valuation exceeded $p$, without incurring any search costs, consumer surplus would be
\[
 \cs_0(p)=\E[(X-p)_+].
\]
How much of this surplus must the platform sacrifice to sustain $p$ as an equilibrium price?

Consider a consumer whose highest valuation exceeds $p$. Define
\[
 T=X-\max\{Y,p\}.
\]
The quantity $T$ has two useful interpretations.

First, it measures how much the firm selling the consumer's favorite product can raise its price without losing her business. Suppose the consumer purchases her favorite product in equilibrium. If the firm raises its price by $t<T$, she still inspects the product, since she learns its price only upon inspection. Moreover, she necessarily purchases it, since
\[
 X-p-t>\max\{Y-p,0\}.
\]
Even if she were to inspect every other product for free, she could find no better offer.

Second, $T$ measures the minimum loss in consumer surplus from inducing the consumer to forgo her favorite product. If she purchases any other product or leaves the market without purchasing, her payoff is at most $(Y-p)_+$. The resulting loss in consumer surplus is therefore at least
\[
 (X-p)-(Y-p)_+=T.
\]
Together, these observations reveal a fundamental trade-off. Consumers for whom firms have the greatest scope to raise prices are also the most costly to induce to purchase something other than their favorite products.

We now use these observations to derive an upper bound on consumer surplus. Let $Q(p)=1-F(p)^n$ denote the mass of consumers whose highest valuation exceeds $p$. Given a search design implementing $p$, let $e$ denote the mass of such consumers who do not purchase any product, and define
\[
 R(t)=\Prb\big(T>t,\ \text{the consumer does not purchase her favorite product}\big).
\]
Thus, $R(t)$ measures the mass of consumers who would continue to purchase their favorite products following a price increase of $t$ under Bertrand competition but do not purchase them in equilibrium under the search design.

\begin{lemma}[The Cost of Intensifying Price Competition]\label{lem:bound}
Any search design $\sigma$ implementing $p$ satisfies
\begin{equation}\label{eq:csbound}
 \cs(\sigma,p)\leq\cs_0(p)-\int_0^{\V-p}R(t)\dd t,
\end{equation}
and, for every $t>0$,
\begin{equation}\label{eq:basicIC}
 (p+t)\left[n\db(p+t,p)-R(t)\right]\leq p[Q(p)-e].
\end{equation}
\end{lemma}

\begin{proof}
Every consumer whose highest valuation exceeds $p$ but who does not purchase her favorite product incurs a surplus loss of at least $T$. Aggregating these losses across consumers gives
\[
\begin{aligned}
 \cs_0(p)-\cs(\sigma,p)
 &\geq \E[T_+\ind_{\{\mis\}}]\\
 &=\int_0^{\V-p}R(t)\dd t,
\end{aligned}
\]
where the equality follows from the tail integral formula.

To establish \eqref{eq:basicIC}, consider a unilateral price increase of $t$ by each firm in turn. Under Bertrand competition, the sum of firms' demands following these unilateral deviations is
\[
 n\db(p+t,p)=\Prb(T>t).
\]
Under the search design, every consumer with $T>t$ who purchases her favorite product in equilibrium continues to purchase it following the price increase. Hence,
\[
 \sum_{i=1}^nD_i(p+t,p\mid\sigma)\geq n\db(p+t,p)-R(t).
\]
Summing the firms' incentive constraints yields
\[
 (p+t)\sum_{i=1}^nD_i(p+t,p\mid\sigma)\leq p[Q(p)-e].
\]
Combining the two inequalities establishes \eqref{eq:basicIC}.
\end{proof}

Lemma~\ref{lem:bound} reduces the platform's problem to a familiar trade-off. To deter price increases, the platform must make $R(t)$ sufficiently large for every $t$. To maximize consumer surplus, it must minimize the area under $R(t)$. The difficulty is that the platform cannot choose $R(t)$ independently for different price increases. In particular, $R(t)$ must be weakly decreasing.

\subsection{The Least Costly Way to Deter Price Increases}\label{sec:least}

Rearranging \eqref{eq:basicIC} and using $e\geq0$, we obtain
\begin{equation}\label{eq:H}
 R(t)\geq n\db(p+t,p)-\frac{pQ(p)}{p+t}\equiv H_p(t).
\end{equation}
The function $H_p(t)$ has a natural economic interpretation. Suppose every consumer whose highest valuation exceeds $p$ makes a purchase. Then, whenever positive, $H_p(t)$ measures the reduction in aggregate sales, relative to Bertrand competition, required to deter a price increase of $t$.

Since $R(t)$ is nonnegative and weakly decreasing, \eqref{eq:H} implies
\begin{equation}\label{eq:B}
 R(t)\geq\sup_{u\geq t}\{H_p(u)\}_+\equiv B_p(t).
\end{equation}
In particular, even if deterring a small price increase requires only a modest reduction in sales, the platform may have to reduce sales considerably more to deter a larger price increase. Any consumer who helps deter the larger increase also helps deter the smaller one.

The following lemma characterizes the shape of $B_p$.

\begin{lemma}\label{lem:shape}
For every $p\in(0,\pb)$, there exist $0<a(p)<b(p)$ such that
\[
 B_p(t)=\begin{cases}
 H_p(a(p)),&0\leq t<a(p),\\
 H_p(t),&a(p)\leq t\leq b(p),\\
 0,&t>b(p).
 \end{cases}
\]
Moreover, $H_p$ is strictly increasing on $(0,a(p))$ and strictly decreasing on $(a(p),b(p))$.
\end{lemma}

The proof, which relies on log-concavity, is relegated to Appendix~\ref{app:shape}.

The two thresholds have straightforward interpretations. The price increase $a(p)$ requires the largest reduction in sales to deter. The price increase $b(p)$ is the largest increase that yields at least the equilibrium profit under Bertrand competition when rival firms charge $p$.

Combining Lemmas~\ref{lem:bound} and~\ref{lem:shape} yields the following upper bound on consumer surplus:
\begin{equation}\label{eq:upper}
 \cs(\sigma,p)\leq\cs_0(p)-\int_0^{\V-p}B_p(t)\dd t.
\end{equation}
Can the platform attain this bound? To do so, it must induce a distribution of purchases such that $R(t)=B_p(t)$, while ensuring that no consumer incurs search costs or suffers a loss in match value greater than necessary.

\subsection{Attaining the Upper Bound}\label{sec:attaining}

Consider a consumer whose two highest valuations satisfy $X>Y>p$. Suppose the platform reverses the order of her two most preferred products and sets the cost of the second inspection equal to $\Delta=X-Y$. As in the introductory example, the consumer purchases her second choice in equilibrium but switches to her favorite following any price increase by the first firm.

What does the platform gain from reversing this consumer's search order? Under Bertrand competition, the firm selling her favorite product would retain her business following any price increase smaller than $\Delta$. Under the proposed design, neither firm would sell to her following a unilateral increase in its own price. Thus, at a cost of $\Delta$ in consumer surplus, the platform reduces aggregate sales by one for every price increase $t<\Delta$.

This observation suggests a natural way to attain the upper bound in \eqref{eq:upper}. Let $\mu_p(t)$ denote the density, in the entire population, of consumers whose two highest valuations differ by $t$ and for whom the platform reverses the search order. To attain $R(t)=B_p(t)$, we need
\[
 \int_t^{\V-p}\mu_p(u)\dd u=B_p(t),
\]
or equivalently, almost everywhere,
\begin{equation}\label{eq:mu}
 \mu_p(t)=-B_p'(t)=\begin{cases}
 -H_p'(t),&a(p)<t<b(p),\\
 0,&\text{otherwise}.
 \end{cases}
\end{equation}

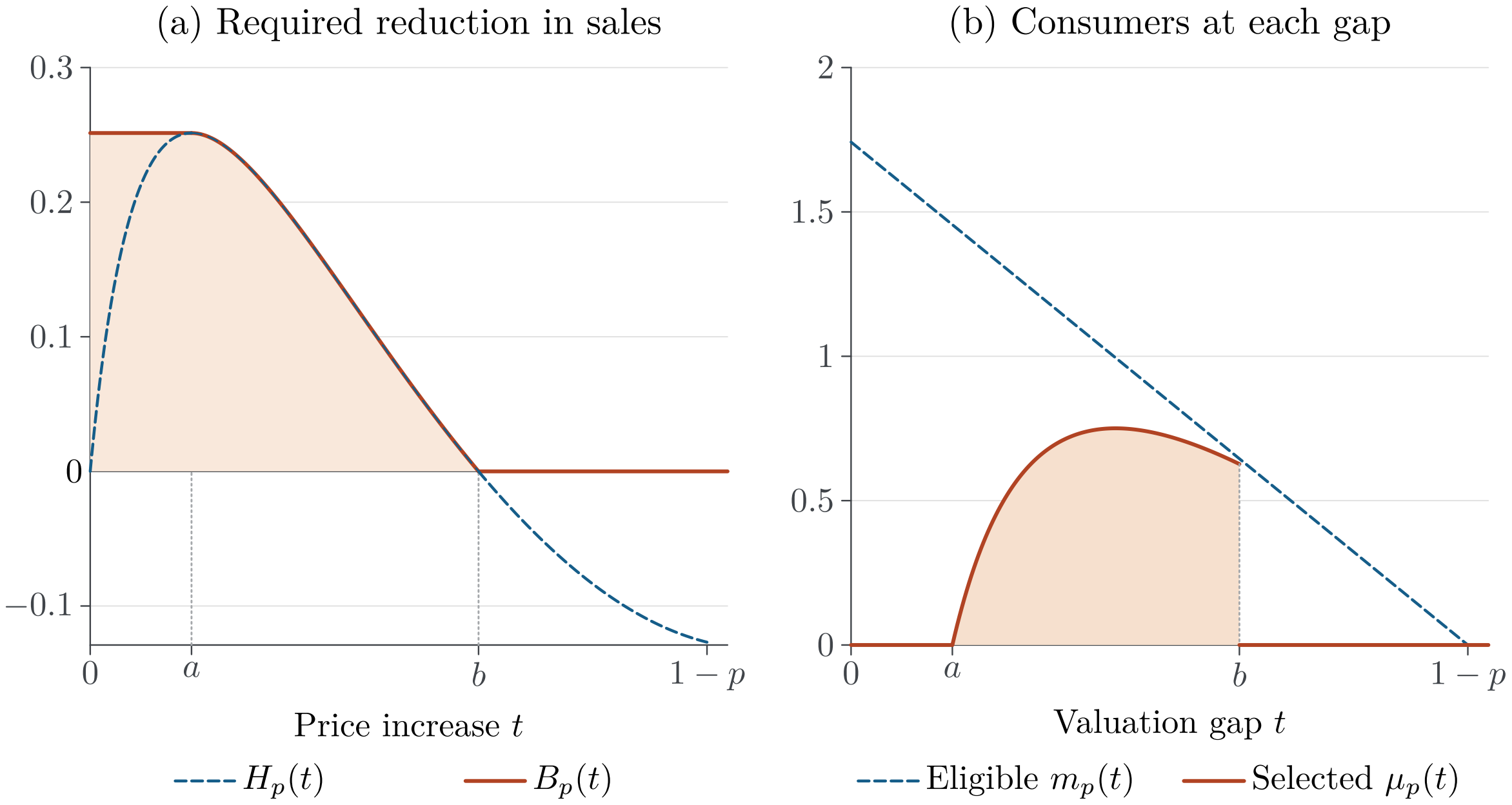
\begin{figure}[tbp]
\centering
\resizebox{.99\linewidth}{!}{\begin{tikzpicture}[font=\footnotesize,axis/.style={slate,line width=.45pt},guide/.style={muted,densely dotted,line width=.55pt},primary/.style={ochre,line width=1.12pt,line join=round},bench/.style={sea,dash pattern=on 3.2pt off 1.6pt,line width=.85pt},line cap=round]
\begin{scope}[x=7.26cm,y=13.8cm]
\node[font=\small] at (.45,.332) {(a) Required reduction in sales};
\foreach \y/\t in {-.1/{-0.1},.1/{0.1},.2/{0.2},.3/{0.3}}{
\draw[black!12,line width=.35pt] (0,\y)--(.90,\y);
\draw[axis] (0,\y)--++(-.013,0) node[left,inner sep=2pt] {$\t$};}
\draw[axis] (0,.30)--(0,-.129)--(.90,-.129);
\draw[axis] (0,0)--(.90,0);
\node[left,inner sep=2pt] at (0,0) {$0$};
\foreach \x/\t in {0/0,0.1430579/a,0.5483670/b,0.8709586/{1-p}}{
\draw[axis] (\x,-.129)--++(0,-.007) node[below,inner sep=2pt] {$\t$};}
\draw[guide] (0.1430579,-.129)--(0.1430579,0.2513513);
\draw[guide] (0.5483670,-.129)--(0.5483670,0);
\node at (.45,-.188) {Price increase $t$};
\path[fill=peach!24] (0,0)--(0,0.2513513)--(0.1430579,0.2513513) -- plot coordinates {(0.143058,0.251351)(0.146436,0.251292)(0.149813,0.251116)(0.153191,0.250831)(0.156568,0.250439)
(0.159946,0.249945)(0.163323,0.249354)(0.166701,0.248671)(0.170079,0.247898)(0.173456,0.247040)
(0.176834,0.246100)(0.180211,0.245082)(0.183589,0.243988)(0.186966,0.242823)(0.190344,0.241589)
(0.193722,0.240288)(0.197099,0.238925)(0.200477,0.237500)(0.203854,0.236018)(0.207232,0.234480)
(0.210609,0.232889)(0.213987,0.231246)(0.217365,0.229555)(0.220742,0.227816)(0.224120,0.226033)
(0.227497,0.224207)(0.230875,0.222340)(0.234252,0.220434)(0.237630,0.218490)(0.241008,0.216510)
(0.244385,0.214496)(0.247763,0.212449)(0.251140,0.210371)(0.254518,0.208263)(0.257896,0.206126)
(0.261273,0.203962)(0.264651,0.201773)(0.268028,0.199558)(0.271406,0.197321)(0.274783,0.195061)
(0.278161,0.192779)(0.281539,0.190478)(0.284916,0.188158)(0.288294,0.185820)(0.291671,0.183464)
(0.295049,0.181093)(0.298426,0.178707)(0.301804,0.176306)(0.305182,0.173892)(0.308559,0.171465)
(0.311937,0.169027)(0.315314,0.166577)(0.318692,0.164118)(0.322069,0.161649)(0.325447,0.159171)
(0.328825,0.156686)(0.332202,0.154192)(0.335580,0.151693)(0.338957,0.149187)(0.342335,0.146676)
(0.345712,0.144160)(0.349090,0.141639)(0.352468,0.139115)(0.355845,0.136588)(0.359223,0.134059)
(0.362600,0.131527)(0.365978,0.128994)(0.369355,0.126459)(0.372733,0.123924)(0.376111,0.121389)
(0.379488,0.118855)(0.382866,0.116321)(0.386243,0.113788)(0.389621,0.111257)(0.392999,0.108728)
(0.396376,0.106202)(0.399754,0.103678)(0.403131,0.101158)(0.406509,0.098641)(0.409886,0.096129)
(0.413264,0.093620)(0.416642,0.091116)(0.420019,0.088618)(0.423397,0.086124)(0.426774,0.083636)
(0.430152,0.081154)(0.433529,0.078679)(0.436907,0.076210)(0.440285,0.073747)(0.443662,0.071292)
(0.447040,0.068845)(0.450417,0.066405)(0.453795,0.063973)(0.457172,0.061549)(0.460550,0.059133)
(0.463928,0.056727)(0.467305,0.054329)(0.470683,0.051940)(0.474060,0.049561)(0.477438,0.047191)
(0.480815,0.044831)(0.484193,0.042482)(0.487571,0.040142)(0.490948,0.037813)(0.494326,0.035495)
(0.497703,0.033187)(0.501081,0.030891)(0.504458,0.028606)(0.507836,0.026332)(0.511214,0.024070)
(0.514591,0.021819)(0.517969,0.019581)(0.521346,0.017355)(0.524724,0.015141)(0.528102,0.012939)
(0.531479,0.010750)(0.534857,0.008574)(0.538234,0.006411)(0.541612,0.004261)(0.544989,0.002124)
(0.548367,0.000000)} -- cycle;
\draw[primary] (0,0.2513513)--(0.1430579,0.2513513);
\draw[primary] plot coordinates {(0.143058,0.251351)(0.147111,0.251266)(0.151164,0.251015)(0.155217,0.250608)(0.159270,0.250052)
(0.163323,0.249354)(0.167376,0.248523)(0.171430,0.247565)(0.175483,0.246486)(0.179536,0.245291)
(0.183589,0.243988)(0.187642,0.242581)(0.191695,0.241076)(0.195748,0.239478)(0.199801,0.237790)
(0.203854,0.236018)(0.207907,0.234166)(0.211960,0.232238)(0.216014,0.230237)(0.220067,0.228168)
(0.224120,0.226033)(0.228173,0.223837)(0.232226,0.221582)(0.236279,0.219272)(0.240332,0.216909)
(0.244385,0.214496)(0.248438,0.212036)(0.252491,0.209531)(0.256544,0.206984)(0.260598,0.204397)
(0.264651,0.201773)(0.268704,0.199113)(0.272757,0.196419)(0.276810,0.193694)(0.280863,0.190940)
(0.284916,0.188158)(0.288969,0.185350)(0.293022,0.182518)(0.297075,0.179663)(0.301128,0.176787)
(0.305182,0.173892)(0.309235,0.170978)(0.313288,0.168048)(0.317341,0.165103)(0.321394,0.162143)
(0.325447,0.159171)(0.329500,0.156187)(0.333553,0.153193)(0.337606,0.150190)(0.341659,0.147178)
(0.345712,0.144160)(0.349766,0.141135)(0.353819,0.138105)(0.357872,0.135071)(0.361925,0.132033)
(0.365978,0.128994)(0.370031,0.125952)(0.374084,0.122910)(0.378137,0.119869)(0.382190,0.116828)
(0.386243,0.113788)(0.390296,0.110751)(0.394350,0.107718)(0.398403,0.104687)(0.402456,0.101662)
(0.406509,0.098641)(0.410562,0.095627)(0.414615,0.092618)(0.418668,0.089616)(0.422721,0.086622)
(0.426774,0.083636)(0.430827,0.080659)(0.434880,0.077690)(0.438934,0.074732)(0.442987,0.071783)
(0.447040,0.068845)(0.451093,0.065918)(0.455146,0.063002)(0.459199,0.060098)(0.463252,0.057207)
(0.467305,0.054329)(0.471358,0.051463)(0.475411,0.048612)(0.479464,0.045774)(0.483518,0.042951)
(0.487571,0.040142)(0.491624,0.037349)(0.495677,0.034570)(0.499730,0.031808)(0.503783,0.029062)
(0.507836,0.026332)(0.511889,0.023619)(0.515942,0.020922)(0.519995,0.018244)(0.524048,0.015582)
(0.528102,0.012939)(0.532155,0.010314)(0.536208,0.007707)(0.540261,0.005119)(0.544314,0.002550)
(0.548367,0.000000)};
\draw[primary] (0.5483670,0)--(.9,0);
\draw[bench] plot coordinates {(0.000000,0.000000)(0.002235,0.012278)(0.004471,0.024006)(0.006706,0.035210)(0.008941,0.045918)
(0.011176,0.056152)(0.013412,0.065937)(0.015647,0.075293)(0.017882,0.084240)(0.020118,0.092797)
(0.022353,0.100982)(0.024588,0.108811)(0.026823,0.116301)(0.029059,0.123466)(0.031294,0.130319)
(0.033529,0.136875)(0.035764,0.143146)(0.038000,0.149144)(0.040235,0.154879)(0.042470,0.160363)
(0.044706,0.165606)(0.046941,0.170617)(0.049176,0.175405)(0.051411,0.179979)(0.053647,0.184347)
(0.055882,0.188517)(0.058117,0.192496)(0.060353,0.196293)(0.062588,0.199912)(0.064823,0.203361)
(0.067058,0.206646)(0.069294,0.209773)(0.071529,0.212748)(0.073764,0.215575)(0.076000,0.218260)
(0.078235,0.220808)(0.080470,0.223224)(0.082705,0.225512)(0.084941,0.227676)(0.087176,0.229721)
(0.089411,0.231650)(0.091646,0.233468)(0.093882,0.235177)(0.096117,0.236782)(0.098352,0.238286)
(0.100588,0.239693)(0.102823,0.241004)(0.105058,0.242224)(0.107293,0.243354)(0.109529,0.244399)
(0.111764,0.245361)(0.113999,0.246241)(0.116235,0.247043)(0.118470,0.247770)(0.120705,0.248422)
(0.122940,0.249003)(0.125176,0.249515)(0.127411,0.249960)(0.129646,0.250339)(0.131882,0.250656)
(0.134117,0.250911)(0.136352,0.251106)(0.138587,0.251243)(0.140823,0.251325)(0.143058,0.251351)};
\draw[sea,densely dashed,line width=.55pt] plot coordinates {(0.143058,0.251351)(0.147883,0.251231)(0.152708,0.250878)(0.157533,0.250308)(0.162358,0.249533)
(0.167183,0.248566)(0.172009,0.247418)(0.176834,0.246100)(0.181659,0.244622)(0.186484,0.242994)
(0.191309,0.241224)(0.196134,0.239321)(0.200959,0.237292)(0.205784,0.235146)(0.210609,0.232889)
(0.215435,0.230527)(0.220260,0.228068)(0.225085,0.225516)(0.229910,0.222878)(0.234735,0.220158)
(0.239560,0.217363)(0.244385,0.214496)(0.249210,0.211562)(0.254035,0.208566)(0.258861,0.205511)
(0.263686,0.202401)(0.268511,0.199240)(0.273336,0.196032)(0.278161,0.192779)(0.282986,0.189486)
(0.287811,0.186155)(0.292636,0.182788)(0.297461,0.179390)(0.302286,0.175962)(0.307112,0.172507)
(0.311937,0.169027)(0.316762,0.165525)(0.321587,0.162002)(0.326412,0.158462)(0.331237,0.154905)
(0.336062,0.151335)(0.340887,0.147753)(0.345712,0.144160)(0.350538,0.140558)(0.355363,0.136949)
(0.360188,0.133335)(0.365013,0.129718)(0.369838,0.126097)(0.374663,0.122476)(0.379488,0.118855)
(0.384313,0.115235)(0.389138,0.111619)(0.393964,0.108006)(0.398789,0.104399)(0.403614,0.100798)
(0.408439,0.097205)(0.413264,0.093620)(0.418089,0.090045)(0.422914,0.086480)(0.427739,0.082927)
(0.432564,0.079385)(0.437390,0.075858)(0.442215,0.072344)(0.447040,0.068845)(0.451865,0.065361)
(0.456690,0.061895)(0.461515,0.058445)(0.466340,0.055013)(0.471165,0.051600)(0.475990,0.048206)
(0.480815,0.044831)(0.485641,0.041478)(0.490466,0.038145)(0.495291,0.034834)(0.500116,0.031546)
(0.504941,0.028280)(0.509766,0.025038)(0.514591,0.021819)(0.519416,0.018625)(0.524241,0.015456)
(0.529067,0.012312)(0.533892,0.009194)(0.538717,0.006103)(0.543542,0.003038)(0.548367,0.000000)};
\draw[bench] plot coordinates {(0.548367,0.000000)(0.553255,-0.003049)(0.558142,-0.006070)(0.563030,-0.009061)(0.567918,-0.012023)
(0.572806,-0.014955)(0.577693,-0.017857)(0.582581,-0.020728)(0.587469,-0.023568)(0.592357,-0.026377)
(0.597244,-0.029154)(0.602132,-0.031899)(0.607020,-0.034612)(0.611908,-0.037293)(0.616796,-0.039941)
(0.621683,-0.042555)(0.626571,-0.045136)(0.631459,-0.047683)(0.636347,-0.050196)(0.641234,-0.052675)
(0.646122,-0.055120)(0.651010,-0.057530)(0.655898,-0.059904)(0.660785,-0.062244)(0.665673,-0.064548)
(0.670561,-0.066816)(0.675449,-0.069049)(0.680336,-0.071245)(0.685224,-0.073405)(0.690112,-0.075528)
(0.695000,-0.077615)(0.699887,-0.079664)(0.704775,-0.081677)(0.709663,-0.083652)(0.714551,-0.085590)
(0.719438,-0.087490)(0.724326,-0.089352)(0.729214,-0.091176)(0.734102,-0.092962)(0.738989,-0.094710)
(0.743877,-0.096419)(0.748765,-0.098089)(0.753653,-0.099721)(0.758540,-0.101313)(0.763428,-0.102867)
(0.768316,-0.104381)(0.773204,-0.105856)(0.778091,-0.107291)(0.782979,-0.108687)(0.787867,-0.110043)
(0.792755,-0.111359)(0.797642,-0.112635)(0.802530,-0.113871)(0.807418,-0.115066)(0.812306,-0.116221)
(0.817193,-0.117336)(0.822081,-0.118410)(0.826969,-0.119443)(0.831857,-0.120436)(0.836744,-0.121387)
(0.841632,-0.122298)(0.846520,-0.123167)(0.851408,-0.123995)(0.856295,-0.124782)(0.861183,-0.125527)
(0.866071,-0.126231)(0.870959,-0.126893)};
\draw[bench] (.12,-.23)--(.204,-.23);
\node[right,inner sep=2pt] at (.204,-.23) {$H_p(t)$};
\draw[primary] (.53,-.23)--(.614,-.23);
\node[right,inner sep=2pt] at (.614,-.23) {$B_p(t)$};
\end{scope}
\begin{scope}[shift={(7.80,-1.78)},x=7.26cm,y=2.96cm]
\node[font=\small] at (.45,2.15) {(b) Consumers at each gap};
\foreach \y/\t in {0/0,.5/{0.5},1/1,1.5/{1.5},2/2}{
\draw[black!12,line width=.35pt] (0,\y)--(.90,\y);
\draw[axis] (0,\y)--++(-.013,0) node[left,inner sep=2pt] {$\t$};}
\draw[axis] (0,2)--(0,0)--(.90,0);
\foreach \x/\t in {0/0,0.1430579/a,0.5483670/b,0.8709586/{1-p}}{
\draw[axis] (\x,0)--++(0,-.034) node[below,inner sep=2pt] {$\t$};}
\node at (.45,-.275) {Valuation gap $t$};
\path[fill=peach!33] (0.1430579,0) -- plot coordinates {(0.143058,0.000000)(0.146436,0.035014)(0.149813,0.068520)(0.153191,0.100590)(0.156568,0.131289)
(0.159946,0.160684)(0.163323,0.188832)(0.166701,0.215792)(0.170079,0.241616)(0.173456,0.266355)
(0.176834,0.290056)(0.180211,0.312765)(0.183589,0.334524)(0.186966,0.355374)(0.190344,0.375352)
(0.193722,0.394496)(0.197099,0.412839)(0.200477,0.430414)(0.203854,0.447253)(0.207232,0.463384)
(0.210609,0.478836)(0.213987,0.493635)(0.217365,0.507807)(0.220742,0.521375)(0.224120,0.534363)
(0.227497,0.546793)(0.230875,0.558685)(0.234252,0.570059)(0.237630,0.580935)(0.241008,0.591330)
(0.244385,0.601262)(0.247763,0.610747)(0.251140,0.619801)(0.254518,0.628440)(0.257896,0.636677)
(0.261273,0.644527)(0.264651,0.652002)(0.268028,0.659116)(0.271406,0.665880)(0.274783,0.672306)
(0.278161,0.678406)(0.281539,0.684190)(0.284916,0.689668)(0.288294,0.694850)(0.291671,0.699746)
(0.295049,0.704365)(0.298426,0.708715)(0.301804,0.712805)(0.305182,0.716643)(0.308559,0.720237)
(0.311937,0.723594)(0.315314,0.726721)(0.318692,0.729625)(0.322069,0.732313)(0.325447,0.734791)
(0.328825,0.737066)(0.332202,0.739143)(0.335580,0.741028)(0.338957,0.742727)(0.342335,0.744245)
(0.345712,0.745587)(0.349090,0.746758)(0.352468,0.747762)(0.355845,0.748605)(0.359223,0.749291)
(0.362600,0.749824)(0.365978,0.750208)(0.369355,0.750448)(0.372733,0.750547)(0.376111,0.750509)
(0.379488,0.750337)(0.382866,0.750036)(0.386243,0.749608)(0.389621,0.749057)(0.392999,0.748386)
(0.396376,0.747598)(0.399754,0.746696)(0.403131,0.745683)(0.406509,0.744561)(0.409886,0.743334)
(0.413264,0.742004)(0.416642,0.740574)(0.420019,0.739045)(0.423397,0.737421)(0.426774,0.735704)
(0.430152,0.733896)(0.433529,0.731999)(0.436907,0.730015)(0.440285,0.727947)(0.443662,0.725795)
(0.447040,0.723564)(0.450417,0.721253)(0.453795,0.718865)(0.457172,0.716402)(0.460550,0.713865)
(0.463928,0.711257)(0.467305,0.708578)(0.470683,0.705831)(0.474060,0.703016)(0.477438,0.700136)
(0.480815,0.697191)(0.484193,0.694184)(0.487571,0.691116)(0.490948,0.687987)(0.494326,0.684799)
(0.497703,0.681554)(0.501081,0.678253)(0.504458,0.674897)(0.507836,0.671486)(0.511214,0.668023)
(0.514591,0.664508)(0.517969,0.660943)(0.521346,0.657328)(0.524724,0.653664)(0.528102,0.649953)
(0.531479,0.646195)(0.534857,0.642392)(0.538234,0.638544)(0.541612,0.634652)(0.544989,0.630717)
(0.548367,0.626741)} -- (0.5483670,0) -- cycle;
\draw[bench] plot coordinates {(0.000000,1.741917)(0.870959,0.000000)};
\draw[primary] plot coordinates {(0.143058,0.000000)(0.146436,0.035014)(0.149813,0.068520)(0.153191,0.100590)(0.156568,0.131289)
(0.159946,0.160684)(0.163323,0.188832)(0.166701,0.215792)(0.170079,0.241616)(0.173456,0.266355)
(0.176834,0.290056)(0.180211,0.312765)(0.183589,0.334524)(0.186966,0.355374)(0.190344,0.375352)
(0.193722,0.394496)(0.197099,0.412839)(0.200477,0.430414)(0.203854,0.447253)(0.207232,0.463384)
(0.210609,0.478836)(0.213987,0.493635)(0.217365,0.507807)(0.220742,0.521375)(0.224120,0.534363)
(0.227497,0.546793)(0.230875,0.558685)(0.234252,0.570059)(0.237630,0.580935)(0.241008,0.591330)
(0.244385,0.601262)(0.247763,0.610747)(0.251140,0.619801)(0.254518,0.628440)(0.257896,0.636677)
(0.261273,0.644527)(0.264651,0.652002)(0.268028,0.659116)(0.271406,0.665880)(0.274783,0.672306)
(0.278161,0.678406)(0.281539,0.684190)(0.284916,0.689668)(0.288294,0.694850)(0.291671,0.699746)
(0.295049,0.704365)(0.298426,0.708715)(0.301804,0.712805)(0.305182,0.716643)(0.308559,0.720237)
(0.311937,0.723594)(0.315314,0.726721)(0.318692,0.729625)(0.322069,0.732313)(0.325447,0.734791)
(0.328825,0.737066)(0.332202,0.739143)(0.335580,0.741028)(0.338957,0.742727)(0.342335,0.744245)
(0.345712,0.745587)(0.349090,0.746758)(0.352468,0.747762)(0.355845,0.748605)(0.359223,0.749291)
(0.362600,0.749824)(0.365978,0.750208)(0.369355,0.750448)(0.372733,0.750547)(0.376111,0.750509)
(0.379488,0.750337)(0.382866,0.750036)(0.386243,0.749608)(0.389621,0.749057)(0.392999,0.748386)
(0.396376,0.747598)(0.399754,0.746696)(0.403131,0.745683)(0.406509,0.744561)(0.409886,0.743334)
(0.413264,0.742004)(0.416642,0.740574)(0.420019,0.739045)(0.423397,0.737421)(0.426774,0.735704)
(0.430152,0.733896)(0.433529,0.731999)(0.436907,0.730015)(0.440285,0.727947)(0.443662,0.725795)
(0.447040,0.723564)(0.450417,0.721253)(0.453795,0.718865)(0.457172,0.716402)(0.460550,0.713865)
(0.463928,0.711257)(0.467305,0.708578)(0.470683,0.705831)(0.474060,0.703016)(0.477438,0.700136)
(0.480815,0.697191)(0.484193,0.694184)(0.487571,0.691116)(0.490948,0.687987)(0.494326,0.684799)
(0.497703,0.681554)(0.501081,0.678253)(0.504458,0.674897)(0.507836,0.671486)(0.511214,0.668023)
(0.514591,0.664508)(0.517969,0.660943)(0.521346,0.657328)(0.524724,0.653664)(0.528102,0.649953)
(0.531479,0.646195)(0.534857,0.642392)(0.538234,0.638544)(0.541612,0.634652)(0.544989,0.630717)
(0.548367,0.626741)};
\draw[guide] (0.5483670,0.6267405)--(0.5483670,0);
\draw[primary] (0,0)--(0.1430579,0) (0.5483670,0)--(.9,0);
\draw[bench] (.01,-.471)--(.095,-.471);
\node[right,inner sep=2pt] at (.095,-.471) {Eligible $m_p(t)$};
\draw[primary] (.47,-.471)--(.555,-.471);
\node[right,inner sep=2pt] at (.555,-.471) {Selected $\mu_p(t)$};
\end{scope}
\end{tikzpicture}
}%
\caption{From profitable price increases to the optimal search order}\label{fig:bound}
\fnote{Two firms, uniform valuations and $p\simeq0.129$. The shaded areas give the loss in match value in panel (a) and the fraction of consumers purchasing their second choices in panel (b).}
\end{figure}

Figure~\ref{fig:bound} illustrates the construction in the uniform duopoly example at $p\simeq0.129$. Panel (a) plots $H_p(t)$ and its least weakly decreasing nonnegative majorant $B_p(t)$. The shaded area measures the minimum loss in consumer surplus required to sustain $p$. Panel (b) plots the corresponding density $\mu_p(t)$. The shaded area measures the fraction of consumers whose search orders are reversed.

There is, however, a feasibility constraint. At each valuation difference $t$, the platform can induce second-choice purchases only for consumers whose second-highest valuation exceeds $p$. The density of such consumers is
\[
 m_p(t)=n(n-1)\int_p^{\V-t}F(y)^{n-2}f(y)f(y+t)\dd y,
 \qquad 0\leq t\leq\V-p.
\]
Thus, our construction is feasible if
\begin{equation}\label{eq:feasible}
 \mu_p(t)\leq m_p(t)\qquad\text{for almost every }t.
\end{equation}
In panel (b), this condition requires that the solid curve lie below the dashed curve. When it holds, the platform has enough consumers at each valuation difference to attain the upper bound without excluding any consumer whose highest valuation exceeds the equilibrium price.

\begin{prop}[Attaining the Upper Bound]\label{prop:implement}
Suppose condition \eqref{eq:feasible} holds for some $p\in(0,\pb)$. Then there exists a deterministic search design implementing $p$ that attains the upper bound in \eqref{eq:upper}. Moreover, every consumer stops at her first inspection, and each firm is indifferent between charging $p$ and any price in $[p+a(p),p+b(p)]$.
\end{prop}

\begin{proof}
We construct the search design and verify consumers' search incentives and firms' pricing incentives in turn.

\phead{\emph{Search design.}} For each $t\in(a(p),b(p))$, choose $k_p(t)$ satisfying
\begin{equation}\label{eq:cut}
 n(n-1)\int_p^{k_p(t)}F(y)^{n-2}f(y)f(y+t)\dd y=\mu_p(t).
\end{equation}
Such a cutoff exists by \eqref{eq:feasible}.\footnote{Take the smallest solution in $[p,\V-t]$. It is measurable because the integral is measurable in $t$ and continuous and nondecreasing in its upper limit. Values on null sets do not affect the solution.} Rank products in descending order of valuation, reversing the top two whenever
\[
 a(p)<\Delta<b(p)\quad\text{and}\quad p\leq Y\leq k_p(\Delta).
\]
Whenever the order is reversed, set the cost of the second inspection equal to $\Delta$. All other inspections are free.

\phead{\emph{Consumer behavior.}} Suppose all firms charge $p$. Upon her first inspection, a consumer need not know whether she has encountered her favorite product or her second choice. Nevertheless, she is indifferent between stopping and continuing in either case. If she has encountered her favorite product, further search is free but yields no improvement. If she has encountered her second choice, the gain from inspecting her favorite is exactly offset by the search cost. No subsequent product can improve upon the first two offers at the anticipated prices. Thus, every consumer stops at her first inspection.

Every consumer whose highest valuation exceeds $p$ makes a purchase, and no consumer incurs search costs. By construction, the resulting consumer surplus is
\[
\begin{aligned}
 \cs(\sigma,p)&=\cs_0(p)-\int_0^{\V-p}t\mu_p(t)\dd t\\
 &=\cs_0(p)-\int_0^{\V-p}B_p(t)\dd t.
\end{aligned}
\]

\phead{\emph{Upward price deviations.}} Suppose firm $i$ raises its price to $p+t$, where $t>0$. A consumer who encounters this firm first now weakly benefits from continuing in every state and strictly benefits whenever the search order has been reversed. Indeed, in a reversed state the gain from continuing, net of search cost, is $Y-p-(Y-p-t)_+>0$. In a state with the favorite first, inspection is free and the consumer can always return to the first product.

Thus, whenever continuing is strictly beneficial ex post, the consumer continues almost surely, even though the cost is unobserved when she decides.\footnote{If $Z\geq0$ is the realized gain from continuing and $\mathcal H$ is the consumer's information after the first inspection, then $\E[Z\mid\mathcal H]=0$ implies $Z=0$ almost surely on that event.} Every consumer whose search order has been reversed and who visits $i$ first therefore switches to her favorite. Among consumers who encounter their favorite product first, firm $i$ retains precisely those who would purchase its product under Bertrand competition. Consumers who visit another firm first still stop there.

By symmetry, firm $i$'s demand is therefore
\begin{equation}\label{eq:residual}
 D_i(p+t,p\mid\sigma)=\db(p+t,p)-\frac{B_p(t)}{n}.
\end{equation}
Since $B_p(t)\geq H_p(t)$,
\[
 (p+t)D_i(p+t,p\mid\sigma)\leq\frac{pQ(p)}n.
\]
Thus, no upward deviation is profitable. Moreover, equality holds for every $t\in[a(p),b(p)]$, since $B_p(t)=H_p(t)$ throughout this interval.

\phead{\emph{Downward price deviations.}} Suppose instead that firm $i$ lowers its price to $q<p$. A price reduction only makes stopping more attractive. Moreover, since consumers learn prices upon inspection, the firm cannot attract additional visits by lowering its price. Its only additional sales come from consumers who encounter it first and whose highest valuations are between $q$ and $p$. Hence,
\[
 D_i(q,p\mid\sigma)=\frac{1-F(q)^n}{n}.
\]
Since $q[1-F(q)^n]$ is increasing on $[0,\pb]$, as established in Lemma~\ref{lem:cuts} in the appendix, no downward deviation is profitable.
\end{proof}

Proposition~\ref{prop:implement} leaves one question unanswered. Does the platform always have enough consumers at each valuation difference to satisfy \eqref{eq:feasible}? As we show next, the answer depends on the number of firms.

\subsection{When Are There Enough Consumers to Reverse the Search Order?}\label{sec:supply}

With three or more firms, condition \eqref{eq:feasible} always holds for any positive candidate price below the Bertrand benchmark. With two firms, however, it can fail even under uniform valuations. We begin with the more challenging case of duopoly.

\subsubsection{Duopoly}

Suppose the platform wishes to implement a price $p\in(0,\pb)$ without excluding any consumer whose highest valuation exceeds $p$. What can it do if there are too few consumers at some valuation differences to satisfy \eqref{eq:feasible}?

Recall that reversing the search order for a consumer whose valuation difference is $t$ helps deter every price increase smaller than $t$. Consequently, a shortage of consumers at a particular valuation difference can be compensated for by reversing the search order for consumers with larger valuation differences. Doing so, however, entails a greater loss in match value.

To formalize this observation, define
\[
 M_p(t)=\Prb(Y\geq p,\Delta>t)=2\int_p^{\V-t}f(y)[1-F(y+t)]\dd y.
\]
For any $0\leq u\leq t$, the mass of consumers with valuation differences between $u$ and $t$ who can purchase their second choices is at most $M_p(u)-M_p(t)$. Hence, in the absence of exclusion,
\[
 R(u)-R(t)\leq M_p(u)-M_p(t).
\]
Combining this inequality with $R(u)\geq B_p(u)$ yields
\begin{equation}\label{eq:R}
 R(t)\geq M_p(t)+\max_{0\leq u\leq t}\{B_p(u)-M_p(u)\}\equiv R_p^0(t).
\end{equation}
The function $R_p^0$ incorporates both the firms' pricing incentives and the availability of consumers at each valuation difference. When condition \eqref{eq:feasible} holds, $R_p^0=B_p$. Otherwise, $R_p^0$ exceeds $B_p$ over some range of valuation differences.

\begin{lemma}\label{lem:attain}
Among all search designs implementing $p$ without excluding any consumer whose highest valuation exceeds $p$, the maximum attainable consumer surplus is
\begin{equation}\label{eq:U}
 U_2(p)=\cs_0(p)-\int_0^{\V-p}R_p^0(t)\dd t.
\end{equation}
A deterministic search design of the form described in Theorem~\ref{thm:main} attains this value.
\end{lemma}

The proof follows the construction in Proposition~\ref{prop:implement}, replacing the required density $-B_p'(t)$ with $-(R_p^0)'(t)$. We show in Appendix~\ref{app:supply} that $0\leq-(R_p^0)'(t)\leq m_p(t)$ almost everywhere, so the corresponding search design is feasible. The upper endpoint $c(p)$ of the reversal region can now exceed $b(p)$.

The preceding analysis raises a natural question. If reversing the search order for consumers with larger valuation differences is particularly costly, might the platform prefer to exclude some consumers altogether?

\subsubsection{Is It Ever Optimal to Exclude Consumers?}\label{sec:excl}

Since the first inspection is free, a consumer who values both products above the equilibrium price necessarily makes a purchase. Thus, in duopoly, the platform can exclude only consumers whose valuations satisfy $Y<p<X$.

Excluding such a consumer has two opposing effects. On the one hand, it reduces firms' equilibrium profits, making price increases more attractive. On the other hand, it can help deter price increases at a lower cost to consumer surplus than reversing the search order for consumers with large valuation differences.

To see the latter effect, consider a consumer with $Y<p<X$. Excluding her entails a surplus loss of $X-p$ if she incurs no search costs and helps deter every price increase smaller than $X-p$. If condition \eqref{eq:feasible} fails, the platform might otherwise have to reverse the search order for a consumer whose valuation difference exceeds $X-p$, incurring a greater surplus loss.

Indeed, the second effect can dominate.

\begin{example}\label{ex:excl}
Suppose valuations are independently and uniformly distributed on $[0,1]$. At the target price $p=0.01$, the platform can achieve strictly higher consumer surplus by excluding some consumers whose highest valuations exceed $p$ than under any search design implementing $p$ without such exclusion.
\end{example}

We provide the construction in Appendix~\ref{app:example}.

The example highlights the importance of distinguishing between the optimal search design conditional on a given equilibrium price and the optimal search design when the platform is free to choose which price to implement. Our next result establishes that exclusion is never optimal in the latter problem.

\begin{prop}[No Exclusion in Duopoly]\label{prop:noe}
Under any consumer-optimal search design and associated equilibrium, every consumer whose highest valuation exceeds the equilibrium price makes a purchase.
\end{prop}

The proof, relegated to Appendix~\ref{app:duo}, proceeds by jointly considering the optimality conditions for the equilibrium price and the mass of excluded consumers. We show that whenever positive exclusion maximizes the upper bound on consumer surplus conditional on a given price, the platform can raise this bound by implementing a slightly higher price. Although the higher price reduces consumer surplus from existing purchases, it also relaxes firms' pricing constraints, allowing the platform to improve match quality. At a candidate optimum with positive exclusion, the latter gain outweighs the former loss. The last step of the proof uses a finite calculation with rational interval bounds.

Consequently, the platform's problem in duopoly reduces to choosing a single price to maximize $U_2(p)$.

\subsubsection{Three or More Firms}\label{sec:many}

With three or more firms, the platform has considerably more flexibility in designing search. It can place a consumer's third or even less preferred product first, induce her to inspect several products before purchasing, or effectively exclude her from trade even when she values several products above the equilibrium price.

Perhaps surprisingly, the platform's problem becomes simpler.

\begin{prop}\label{prop:many}
For any $n\geq3$ and $p\in(0,\pb)$, condition \eqref{eq:feasible} holds. Consequently, the upper bound in \eqref{eq:upper} is attainable. Every search design attaining this bound satisfies the following properties.
\begin{enumerate}
\item Every consumer whose highest valuation exceeds $p$ purchases one of her two most preferred products.
\item No consumer incurs search costs.
\end{enumerate}
\end{prop}

\begin{proof}
Recall that the density of consumers whose search orders must be reversed to attain the upper bound is $\mu_p(t)=-H_p'(t)$ for $t\in(a(p),b(p))$. Differentiating $H_p(t)$ yields
\begin{equation}\label{eq:manymu}
 \mu_p(t)=m_p(t)+nF(p)^{n-1}f(p+t)-\frac{pQ(p)}{(p+t)^2}.
\end{equation}
Thus, condition \eqref{eq:feasible} holds if and only if
\begin{equation}\label{eq:manyineq}
 nF(p)^{n-1}f(p+t)\leq\frac{pQ(p)}{(p+t)^2}
\end{equation}
for almost every $t\in(a(p),b(p))$.

The left-hand side of \eqref{eq:manyineq} is the density of consumers whose highest valuation is $p+t$ and whose remaining valuations are below $p$. These consumers are precisely those for whom the platform cannot induce a second-choice purchase at price $p$.

The following lemma establishes that there are sufficiently few such consumers whenever there are at least three firms.

\begin{lemma}\label{lem:chord}
Suppose $n\geq3$. For any $p>0$ and $t>0$ such that $H_p(t)>0$,
\[
 nF(p)^{n-1}(p+t)^2f(p+t)<p[1-F(p)^n].
\]
\end{lemma}

The proof is provided in Appendix~\ref{app:chord}.

Lemma~\ref{lem:chord} immediately implies \eqref{eq:manyineq}. By Proposition~\ref{prop:implement}, the platform can therefore attain the upper bound in \eqref{eq:upper}.

Finally, any positive mass of excluded consumers strictly tightens the incentive constraints in \eqref{eq:basicIC}. At $t=a(p)$ this raises the lower bound on $R(t)$ by $pe/(p+a(p))$, so $R$ strictly exceeds $B_p$ throughout $[0,a(p)]$. Likewise, any positive search expenditure or any purchase of a product ranked below the second choice on a set of positive measure entails a surplus loss strictly greater than that accounted for in \eqref{eq:csbound}. This establishes both properties.
\end{proof}

The distinction between duopoly and oligopoly is worth emphasizing. In duopoly, ruling out exclusion requires us to exploit the optimality of the equilibrium price. With three or more firms, we obtain a stronger result. Even conditional on any given positive equilibrium price below the Bertrand benchmark, the platform never benefits from excluding consumers whose highest valuations exceed that price.

\subsection{The Consumer-Optimal Price}\label{sec:strict}

We have reduced the platform's problem to choosing a single price. For any $n\geq2$, let
\[
 U_n(p)=\cs_0(p)-\int_0^{\V-p}R_p^0(t)\dd t,
\]
where $R_p^0$ is given by \eqref{eq:R} for $n=2$ and equals $B_p$ for $n\geq3$ at positive prices. At zero, set $R_0^0(t)=\Prb(\Delta>t)$. The platform solves
\begin{equation}\label{eq:price}
 \max_{p\in[0,\pb]}U_n(p).
\end{equation}
We can restrict attention to prices no higher than the Bertrand benchmark because even if every consumer purchased her favorite product whenever its valuation exceeded the equilibrium price, any higher price would yield lower consumer surplus than the Bertrand benchmark.

\begin{lemma}\label{lem:strict}
The function $U_n$ attains its maximum. Every maximizing price $\po$ satisfies $0<\po<\pb$ and $U_n(\po)>\cs^B$.
\end{lemma}

\begin{proof}
We establish continuity of $U_n$ and provide the technical details of the following arguments in Appendix~\ref{app:interior}. Here we explain why neither endpoint can be optimal.

\phead{Why not eliminate market power entirely?} At a zero equilibrium price, no positive mass of consumers can purchase their favorite products. Otherwise, some firm could profitably raise its price slightly while retaining a positive mass of consumers. The best the platform can therefore achieve is to induce every consumer to purchase her second choice, yielding $U_n(0)=\E[Y]$.

The platform can improve upon this outcome by implementing a slightly positive price. Although consumers now pay more, the platform can allow sufficiently many consumers to purchase their favorite products that the gain in match value outweighs the additional payments.

\phead{Why not implement the Bertrand price?} At the Bertrand price, the platform can attain $\cs_0(\pb)$ without reversing any consumer's search order. Consider reducing the equilibrium price by a small amount $\varepsilon>0$. The resulting gain from lower prices is of first order:
\[
 \cs_0(\pb-\varepsilon)-\cs_0(\pb)=\varepsilon Q(\pb)+o(\varepsilon).
\]
By contrast, the loss in match value required to sustain the lower price is of smaller order:
\[
 \int_0^{\V-\pb+\varepsilon}R_{\pb-\varepsilon}^0(t)\dd t=o(\varepsilon).
\]
Intuitively, when the target price is close to the Bertrand price, only small price increases are profitable. The platform can deter these increases by reversing the search orders of a small mass of consumers whose two highest valuations are close. Both the fraction of consumers affected and the loss in match value per affected consumer vanish as the target price approaches the Bertrand price.

Consequently, a small reduction in the equilibrium price strictly increases consumer surplus.
\end{proof}

\subsubsection*{Completing the Proof of Theorem~\ref{thm:main}}

Lemma~\ref{lem:strict} establishes that the consumer-optimal price is strictly positive and below the Bertrand benchmark. Propositions~\ref{prop:noe} and~\ref{prop:many} establish that every consumer whose highest valuation exceeds this price makes a purchase. The construction in Proposition~\ref{prop:implement} and Lemma~\ref{lem:attain} establishes that a deterministic search design of the stated form attains the optimum.

At any optimum, equality must hold in \eqref{eq:csbound}, so no consumer incurs search costs. Moreover, $R(t)\geq R_{\po}^0(t)$, and the two tails have equal integrals. Since both are continuous, they coincide everywhere.

It remains to establish the indifference property. With three or more firms, $R_{\po}^0$ coincides with $H_{\po}$ on $[a(\po),b(\po)]$. In duopoly, even when the feasibility constraint binds, $R_{\po}^0(t)$ coincides with $H_{\po}(t)$ over a nondegenerate interval immediately to the right of $a(\po)$, as established in Appendix~\ref{app:supply}. On either interval, \eqref{eq:basicIC} holds with equality. Since the sum of the individual pricing constraints can bind only if each binds, each firm earns its equilibrium profit over a nondegenerate interval of higher prices. This completes the proof of Theorem~\ref{thm:main}.\pfend%
\section{Uniform Valuations}\label{sec:uniform}

We return to the uniform example in the introduction and extend it to an arbitrary number of firms. In this setting, we obtain a particularly tractable characterization of the optimal search design and establish the uniqueness of the consumer-optimal price.

Suppose valuations are independently and uniformly distributed on $[0,1]$. The Bertrand price satisfies $n\pb+(\pb)^n=1$. Moreover, for any price increase $t\in[0,1-p]$, we have
\[
 n\db(p+t,p)=(1-t)^n-p^n.
\]
Consequently,
\[
 H_p(t)=(1-t)^n-p^n-\frac{p(1-p^n)}{p+t}.
\]
Recall that $a(p)$ maximizes $H_p(t)$ and $b(p)$ is its largest zero. To simplify notation, we suppress their dependence on $p$.

\begin{prop}[Uniform Valuations]\label{prop:uniform}
For any $n\geq2$, the consumer-optimal price $\po$ is unique. It is the unique solution in $(0,\pb)$ to
\begin{equation}\label{eq:uniformprice}
 aK_p(a)+\int_a^bK_p(t)\dd t=1,
\end{equation}
where
\[
 K_p(t)=\frac{t}{(p+t)^2}+\frac{np^{n-1}}{1-p^n}\frac{t}{p+t}.
\]
The optimal search design takes the form described in Theorem~\ref{thm:main}, with $c=b$ and the cutoff function
\begin{equation}\label{eq:uniformcut}
 k_p(t)=\left[p^{n-1}+(1-t)^{n-1}
 -\frac{p(1-p^n)}{n(p+t)^2}\right]^{\frac1{n-1}},
 \qquad a<t<b,
\end{equation}
evaluated at $p=\po$. The fraction of consumers purchasing their second choices is $H_p(a)$.
\end{prop}

The proof is provided in Appendix~\ref{app:uniform}.

Equation~\eqref{eq:uniformprice} captures the platform's fundamental trade-off. Increasing the equilibrium price marginally raises consumer expenditure but allows the platform to reverse fewer consumers' search orders. At the consumer-optimal price, the marginal gain in match value exactly offsets the marginal increase in consumer expenditure.

\begin{table}[tbp]
\centering
\caption{Equilibrium outcomes under uniform valuations}\label{tab:uniform}
\small
\setlength{\tabcolsep}{5pt}
\begin{tabular}{@{}rrrrrrrr@{}}
\toprule
& \multicolumn{2}{c}{Price} & \multicolumn{2}{c}{Valuation difference} & & \multicolumn{2}{c}{Consumer surplus}\\
\cmidrule(lr){2-3}\cmidrule(lr){4-5}\cmidrule(l){7-8}
$n$ & Bertrand & Optimal & $a$ & $b$ & 2nd choice & Bertrand & Optimal\\
\midrule
  2 & 0.4142 & 0.1290 & 0.1431 & 0.5484 & 25.14\% & 0.2761 & 0.4458\\
  3 & 0.3222 & 0.0917 & 0.1032 & 0.4441 & 25.04\% & 0.4305 & 0.5876\\
  5 & 0.1999 & 0.0610 & 0.0655 & 0.2987 & 23.03\% & 0.6334 & 0.7298\\
 10 & 0.1000 & 0.0332 & 0.0342 & 0.1625 & 21.33\% & 0.8091 & 0.8549\\
 50 & 0.0200 & 0.0071 & 0.0071 & 0.0348 & 19.94\% & 0.9604 & 0.9691\\
100 & 0.0100 & 0.0036 & 0.0036 & 0.0176 & 19.77\% & 0.9801 & 0.9844\\
\bottomrule
\end{tabular}
\fnote{The endpoints $a$ and $b$ and the fraction of all consumers who purchase their second choices are evaluated at the consumer-optimal price.}
\end{table}

Table~\ref{tab:uniform} illustrates how the optimal search design and its equilibrium outcomes vary with the number of firms. Two observations stand out.

First, the proportional reduction in prices remains substantial even in highly competitive markets. With two firms, the optimal design reduces equilibrium prices by approximately $69\%$ relative to the Bertrand benchmark. With a hundred firms, the reduction is still approximately $64\%$.

Second, although the range of valuation differences over which the platform reverses the search order shrinks considerably as the number of firms grows, the fraction of consumers purchasing their second choices declines only modestly. Even with a hundred firms, almost one in five consumers purchases her second choice.

These observations motivate our analysis of large markets.
\FloatBarrier%
\section{Large Markets}\label{sec:large}

Does search design still matter when there are many firms? As the number of firms grows, consumers have increasingly close substitutes for their favorite products, leaving firms with little market power even under Bertrand competition. Yet precisely because products become closer substitutes, the cost of inducing consumers to purchase their second choices also declines. Which of these two forces dominates?

We show that both effects are of the same order. Consequently, the platform can achieve a substantial proportional reduction in prices even in the limit.

Suppose that, for some $C>0$ and $\alpha\geq1$,
\begin{equation}\label{eq:tail}
 1-F(\V-h)\sim Ch^\alpha\quad\text{as }h\downarrow0.
\end{equation}
This assumption allows the valuation density to vanish at the upper endpoint of its support. When $f(\V-)>0$, it holds with $\alpha=1$ and $C=f(\V-)$.

Let $\po_n$ and $\pb_n$ denote a consumer-optimal price and the Bertrand price with $n$ firms, respectively. Let $M_n^o$ denote the fraction of consumers purchasing their second choices under the optimal design.

\begin{theorem}[Large Markets]\label{thm:large}
Suppose \eqref{eq:tail} holds. As $n\to\infty$,
\begin{enumerate}
\item Both $\po_n$ and $\pb_n$ converge to zero at rate $n^{-1/\alpha}$.
\item The ratio $\po_n/\pb_n$ converges to a constant strictly between zero and one.
\item The fraction $M_n^o$ converges to a strictly positive constant.
\end{enumerate}
Both limiting constants depend only on $\alpha$. In particular, when $f(\V-)>0$,
\[
 \lim_{n\to\infty}\frac{\po_n}{\pb_n}\simeq0.363,\qquad
 \lim_{n\to\infty}M_n^o\simeq0.196.
\]
\end{theorem}

The proof and the characterization of the limiting constants for arbitrary $\alpha$ are provided in Appendix~\ref{app:limit}.

Theorem~\ref{thm:large} establishes that the scope for intensifying price competition through search design remains substantial even in large markets. When the valuation density is positive at its upper endpoint, the optimal design reduces equilibrium prices by approximately $64\%$ relative to the Bertrand benchmark, while inducing approximately one in five consumers to purchase their second choices. Both figures are independent of the underlying valuation distribution within this class.

\begin{figure}[tbp]
\centering
\resizebox{.99\linewidth}{!}{\begin{tikzpicture}[font=\footnotesize,axis/.style={slate,line width=.45pt},guide/.style={muted,densely dotted,line width=.55pt},primary/.style={ochre,line width=1.12pt,line join=round},bench/.style={sea,dash pattern=on 3.2pt off 1.6pt,line width=.85pt},line cap=round,
nTwo/.style={sea,line width=.92pt},
nFive/.style={slate,line width=.87pt,dash pattern=on 4pt off 2pt},
nTwenty/.style={teal!70!black,line width=1.08pt,dash pattern=on .45pt off 1.65pt},
nInf/.style={ochre,line width=1.18pt}]
\begin{scope}[shift={(0,0)},x=10.64cm,y=18.75cm]
\node[font=\small] at (0.3,.303) {(a) Unscaled gaps};
\foreach \y/\t in {0/0,.05/{0.05},.1/{0.10},.15/{0.15},.2/{0.20},.25/{0.25}}{
\draw[black!12,line width=.35pt] (0,\y)--(0.6,\y);
\draw[axis] (0,\y)--++(-.09cm,0) node[left,inner sep=2pt] {$\t$};}
\draw[axis] (0,.275)--(0,0)--(0.6,0);
\foreach \x/\t in {0/0,.15/{0.15},.30/{0.30},.45/{0.45},.60/{0.60}}{
\draw[axis] (\x,0)--++(0,-.005) node[below,inner sep=2pt] {$\t$};}
\node at (0.3,-.044){Valuation gap $\Delta$};
\draw[nTwo] plot coordinates {(0.000000,0.251351)(0.143058,0.251351)(0.147561,0.251246)(0.152065,0.250938)(0.156568,0.250439)
(0.161072,0.249759)(0.165575,0.248909)(0.170079,0.247898)(0.174582,0.246736)(0.179085,0.245430)
(0.183589,0.243988)(0.188092,0.242419)(0.192596,0.240729)(0.197099,0.238925)(0.201603,0.237013)
(0.206106,0.234999)(0.210609,0.232889)(0.215113,0.230688)(0.219616,0.228401)(0.224120,0.226033)
(0.228623,0.223589)(0.233127,0.221074)(0.237630,0.218490)(0.242133,0.215842)(0.246637,0.213135)
(0.251140,0.210371)(0.255644,0.207554)(0.260147,0.204686)(0.264651,0.201773)(0.269154,0.198815)
(0.273658,0.195816)(0.278161,0.192779)(0.282664,0.189707)(0.287168,0.186601)(0.291671,0.183464)
(0.296175,0.180299)(0.300678,0.177108)(0.305182,0.173892)(0.309685,0.170654)(0.314188,0.167395)
(0.318692,0.164118)(0.323195,0.160824)(0.327699,0.157515)(0.332202,0.154192)(0.336706,0.150858)
(0.341209,0.147513)(0.345712,0.144160)(0.350216,0.140798)(0.354719,0.137431)(0.359223,0.134059)
(0.363726,0.130683)(0.368230,0.127304)(0.372733,0.123924)(0.377236,0.120544)(0.381740,0.117165)
(0.386243,0.113788)(0.390747,0.110414)(0.395250,0.107044)(0.399754,0.103678)(0.404257,0.100319)
(0.408761,0.096966)(0.413264,0.093620)(0.417767,0.090283)(0.422271,0.086955)(0.426774,0.083636)
(0.431278,0.080328)(0.435781,0.077032)(0.440285,0.073747)(0.444788,0.070476)(0.449291,0.067217)
(0.453795,0.063973)(0.458298,0.060743)(0.462802,0.057528)(0.467305,0.054329)(0.471809,0.051146)
(0.476312,0.047980)(0.480815,0.044831)(0.485319,0.041701)(0.489822,0.038588)(0.494326,0.035495)
(0.498829,0.032421)(0.503333,0.029366)(0.507836,0.026332)(0.512340,0.023318)(0.516843,0.020326)
(0.521346,0.017355)(0.525850,0.014405)(0.530353,0.011478)(0.534857,0.008574)(0.539360,0.005693)
(0.543864,0.002834)(0.548367,0.000000)};
\draw[nFive] plot coordinates {(0.000000,0.230318)(0.065474,0.230318)(0.068065,0.230175)(0.070656,0.229759)(0.073247,0.229092)
(0.075838,0.228193)(0.078428,0.227080)(0.081019,0.225771)(0.083610,0.224279)(0.086201,0.222621)
(0.088792,0.220807)(0.091383,0.218852)(0.093974,0.216766)(0.096565,0.214559)(0.099155,0.212243)
(0.101746,0.209825)(0.104337,0.207314)(0.106928,0.204719)(0.109519,0.202046)(0.112110,0.199303)
(0.114701,0.196495)(0.117292,0.193630)(0.119882,0.190713)(0.122473,0.187749)(0.125064,0.184743)
(0.127655,0.181700)(0.130246,0.178624)(0.132837,0.175519)(0.135428,0.172389)(0.138018,0.169238)
(0.140609,0.166069)(0.143200,0.162886)(0.145791,0.159690)(0.148382,0.156486)(0.150973,0.153275)
(0.153564,0.150060)(0.156155,0.146844)(0.158745,0.143629)(0.161336,0.140416)(0.163927,0.137208)
(0.166518,0.134006)(0.169109,0.130813)(0.171700,0.127629)(0.174291,0.124457)(0.176881,0.121297)
(0.179472,0.118152)(0.182063,0.115021)(0.184654,0.111907)(0.187245,0.108811)(0.189836,0.105733)
(0.192427,0.102675)(0.195018,0.099637)(0.197608,0.096620)(0.200199,0.093625)(0.202790,0.090653)
(0.205381,0.087704)(0.207972,0.084780)(0.210563,0.081879)(0.213154,0.079004)(0.215745,0.076155)
(0.218335,0.073332)(0.220926,0.070535)(0.223517,0.067766)(0.226108,0.065023)(0.228699,0.062308)
(0.231290,0.059622)(0.233881,0.056963)(0.236471,0.054332)(0.239062,0.051731)(0.241653,0.049158)
(0.244244,0.046614)(0.246835,0.044099)(0.249426,0.041614)(0.252017,0.039158)(0.254608,0.036731)
(0.257198,0.034334)(0.259789,0.031967)(0.262380,0.029629)(0.264971,0.027321)(0.267562,0.025043)
(0.270153,0.022794)(0.272744,0.020575)(0.275335,0.018385)(0.277925,0.016225)(0.280516,0.014094)
(0.283107,0.011993)(0.285698,0.009922)(0.288289,0.007879)(0.290880,0.005866)(0.293471,0.003882)
(0.296061,0.001926)(0.298652,0.000000)};
\draw[nTwenty] plot coordinates {(0.000000,0.204670)(0.017472,0.204670)(0.018221,0.204522)(0.018970,0.204094)(0.019718,0.203411)
(0.020467,0.202495)(0.021216,0.201366)(0.021964,0.200043)(0.022713,0.198542)(0.023462,0.196880)
(0.024210,0.195070)(0.024959,0.193126)(0.025708,0.191060)(0.026456,0.188884)(0.027205,0.186608)
(0.027954,0.184242)(0.028702,0.181794)(0.029451,0.179274)(0.030200,0.176687)(0.030948,0.174043)
(0.031697,0.171347)(0.032446,0.168605)(0.033194,0.165823)(0.033943,0.163007)(0.034692,0.160160)
(0.035440,0.157289)(0.036189,0.154397)(0.036938,0.151487)(0.037686,0.148565)(0.038435,0.145632)
(0.039184,0.142692)(0.039932,0.139748)(0.040681,0.136804)(0.041430,0.133860)(0.042178,0.130920)
(0.042927,0.127986)(0.043676,0.125060)(0.044424,0.122144)(0.045173,0.119239)(0.045922,0.116347)
(0.046670,0.113470)(0.047419,0.110609)(0.048168,0.107765)(0.048916,0.104939)(0.049665,0.102133)
(0.050414,0.099348)(0.051162,0.096583)(0.051911,0.093842)(0.052660,0.091123)(0.053408,0.088428)
(0.054157,0.085757)(0.054906,0.083111)(0.055654,0.080491)(0.056403,0.077897)(0.057152,0.075329)
(0.057900,0.072789)(0.058649,0.070275)(0.059398,0.067788)(0.060146,0.065330)(0.060895,0.062899)
(0.061644,0.060497)(0.062392,0.058122)(0.063141,0.055777)(0.063890,0.053459)(0.064638,0.051171)
(0.065387,0.048911)(0.066136,0.046680)(0.066884,0.044477)(0.067633,0.042303)(0.068382,0.040158)
(0.069130,0.038042)(0.069879,0.035954)(0.070628,0.033895)(0.071376,0.031864)(0.072125,0.029861)
(0.072874,0.027887)(0.073622,0.025940)(0.074371,0.024022)(0.075120,0.022132)(0.075868,0.020269)
(0.076617,0.018433)(0.077366,0.016625)(0.078114,0.014844)(0.078863,0.013090)(0.079612,0.011362)
(0.080360,0.009661)(0.081109,0.007986)(0.081858,0.006338)(0.082606,0.004715)(0.083355,0.003118)
(0.084104,0.001546)(0.084852,0.000000)};
\end{scope}
\begin{scope}[shift={(7.85,0)},x=3.19cm,y=18.75cm]
\node[font=\small] at (1.0,.303) {(b) Gaps in units of $1/n$};
\foreach \y/\t in {0/0,.05/{0.05},.1/{0.10},.15/{0.15},.2/{0.20},.25/{0.25}}{
\draw[black!12,line width=.35pt] (0,\y)--(2,\y);
\draw[axis] (0,\y)--++(-.09cm,0) node[left,inner sep=2pt] {$\t$};}
\draw[axis] (0,.275)--(0,0)--(2,0);
\foreach \x/\t in {0/0,.5/{0.5},1/1,1.5/{1.5},2/2}{
\draw[axis] (\x,0)--++(0,-.005) node[below,inner sep=2pt] {$\t$};}
\node at (1.0,-.044){Scaled gap $n\Delta$};
\draw[nTwo] plot coordinates {(0.000000,0.251351)(0.286116,0.251351)(0.295123,0.251246)(0.304130,0.250938)(0.313136,0.250439)
(0.322143,0.249759)(0.331150,0.248909)(0.340157,0.247898)(0.349164,0.246736)(0.358171,0.245430)
(0.367178,0.243988)(0.376185,0.242419)(0.385191,0.240729)(0.394198,0.238925)(0.403205,0.237013)
(0.412212,0.234999)(0.421219,0.232889)(0.430226,0.230688)(0.439233,0.228401)(0.448240,0.226033)
(0.457246,0.223589)(0.466253,0.221074)(0.475260,0.218490)(0.484267,0.215842)(0.493274,0.213135)
(0.502281,0.210371)(0.511288,0.207554)(0.520294,0.204686)(0.529301,0.201773)(0.538308,0.198815)
(0.547315,0.195816)(0.556322,0.192779)(0.565329,0.189707)(0.574336,0.186601)(0.583343,0.183464)
(0.592349,0.180299)(0.601356,0.177108)(0.610363,0.173892)(0.619370,0.170654)(0.628377,0.167395)
(0.637384,0.164118)(0.646391,0.160824)(0.655397,0.157515)(0.664404,0.154192)(0.673411,0.150858)
(0.682418,0.147513)(0.691425,0.144160)(0.700432,0.140798)(0.709439,0.137431)(0.718446,0.134059)
(0.727452,0.130683)(0.736459,0.127304)(0.745466,0.123924)(0.754473,0.120544)(0.763480,0.117165)
(0.772487,0.113788)(0.781494,0.110414)(0.790500,0.107044)(0.799507,0.103678)(0.808514,0.100319)
(0.817521,0.096966)(0.826528,0.093620)(0.835535,0.090283)(0.844542,0.086955)(0.853549,0.083636)
(0.862555,0.080328)(0.871562,0.077032)(0.880569,0.073747)(0.889576,0.070476)(0.898583,0.067217)
(0.907590,0.063973)(0.916597,0.060743)(0.925603,0.057528)(0.934610,0.054329)(0.943617,0.051146)
(0.952624,0.047980)(0.961631,0.044831)(0.970638,0.041701)(0.979645,0.038588)(0.988652,0.035495)
(0.997658,0.032421)(1.006665,0.029366)(1.015672,0.026332)(1.024679,0.023318)(1.033686,0.020326)
(1.042693,0.017355)(1.051700,0.014405)(1.060706,0.011478)(1.069713,0.008574)(1.078720,0.005693)
(1.087727,0.002834)(1.096734,0.000000)};
\draw[nFive] plot coordinates {(0.000000,0.230318)(0.327371,0.230318)(0.340325,0.230175)(0.353279,0.229759)(0.366234,0.229092)
(0.379188,0.228193)(0.392142,0.227080)(0.405097,0.225771)(0.418051,0.224279)(0.431005,0.222621)
(0.443960,0.220807)(0.456914,0.218852)(0.469868,0.216766)(0.482823,0.214559)(0.495777,0.212243)
(0.508731,0.209825)(0.521686,0.207314)(0.534640,0.204719)(0.547595,0.202046)(0.560549,0.199303)
(0.573503,0.196495)(0.586458,0.193630)(0.599412,0.190713)(0.612366,0.187749)(0.625321,0.184743)
(0.638275,0.181700)(0.651229,0.178624)(0.664184,0.175519)(0.677138,0.172389)(0.690092,0.169238)
(0.703047,0.166069)(0.716001,0.162886)(0.728955,0.159690)(0.741910,0.156486)(0.754864,0.153275)
(0.767818,0.150060)(0.780773,0.146844)(0.793727,0.143629)(0.806681,0.140416)(0.819636,0.137208)
(0.832590,0.134006)(0.845544,0.130813)(0.858499,0.127629)(0.871453,0.124457)(0.884407,0.121297)
(0.897362,0.118152)(0.910316,0.115021)(0.923271,0.111907)(0.936225,0.108811)(0.949179,0.105733)
(0.962134,0.102675)(0.975088,0.099637)(0.988042,0.096620)(1.000997,0.093625)(1.013951,0.090653)
(1.026905,0.087704)(1.039860,0.084780)(1.052814,0.081879)(1.065768,0.079004)(1.078723,0.076155)
(1.091677,0.073332)(1.104631,0.070535)(1.117586,0.067766)(1.130540,0.065023)(1.143494,0.062308)
(1.156449,0.059622)(1.169403,0.056963)(1.182357,0.054332)(1.195312,0.051731)(1.208266,0.049158)
(1.221220,0.046614)(1.234175,0.044099)(1.247129,0.041614)(1.260083,0.039158)(1.273038,0.036731)
(1.285992,0.034334)(1.298947,0.031967)(1.311901,0.029629)(1.324855,0.027321)(1.337810,0.025043)
(1.350764,0.022794)(1.363718,0.020575)(1.376673,0.018385)(1.389627,0.016225)(1.402581,0.014094)
(1.415536,0.011993)(1.428490,0.009922)(1.441444,0.007879)(1.454399,0.005866)(1.467353,0.003882)
(1.480307,0.001926)(1.493262,0.000000)};
\draw[nTwenty] plot coordinates {(0.000000,0.204670)(0.349450,0.204670)(0.364423,0.204522)(0.379396,0.204094)(0.394370,0.203411)
(0.409343,0.202495)(0.424316,0.201366)(0.439290,0.200043)(0.454263,0.198542)(0.469236,0.196880)
(0.484209,0.195070)(0.499183,0.193126)(0.514156,0.191060)(0.529129,0.188884)(0.544102,0.186608)
(0.559076,0.184242)(0.574049,0.181794)(0.589022,0.179274)(0.603996,0.176687)(0.618969,0.174043)
(0.633942,0.171347)(0.648915,0.168605)(0.663889,0.165823)(0.678862,0.163007)(0.693835,0.160160)
(0.708809,0.157289)(0.723782,0.154397)(0.738755,0.151487)(0.753728,0.148565)(0.768702,0.145632)
(0.783675,0.142692)(0.798648,0.139748)(0.813621,0.136804)(0.828595,0.133860)(0.843568,0.130920)
(0.858541,0.127986)(0.873515,0.125060)(0.888488,0.122144)(0.903461,0.119239)(0.918434,0.116347)
(0.933408,0.113470)(0.948381,0.110609)(0.963354,0.107765)(0.978327,0.104939)(0.993301,0.102133)
(1.008274,0.099348)(1.023247,0.096583)(1.038221,0.093842)(1.053194,0.091123)(1.068167,0.088428)
(1.083140,0.085757)(1.098114,0.083111)(1.113087,0.080491)(1.128060,0.077897)(1.143033,0.075329)
(1.158007,0.072789)(1.172980,0.070275)(1.187953,0.067788)(1.202927,0.065330)(1.217900,0.062899)
(1.232873,0.060497)(1.247846,0.058122)(1.262820,0.055777)(1.277793,0.053459)(1.292766,0.051171)
(1.307739,0.048911)(1.322713,0.046680)(1.337686,0.044477)(1.352659,0.042303)(1.367633,0.040158)
(1.382606,0.038042)(1.397579,0.035954)(1.412552,0.033895)(1.427526,0.031864)(1.442499,0.029861)
(1.457472,0.027887)(1.472445,0.025940)(1.487419,0.024022)(1.502392,0.022132)(1.517365,0.020269)
(1.532339,0.018433)(1.547312,0.016625)(1.562285,0.014844)(1.577258,0.013090)(1.592232,0.011362)
(1.607205,0.009661)(1.622178,0.007986)(1.637151,0.006338)(1.652125,0.004715)(1.667098,0.003118)
(1.682071,0.001546)(1.697045,0.000000)};
\draw[nInf] plot coordinates {(0.000000,0.195886)(0.357374,0.195886)(0.373107,0.195736)(0.388841,0.195307)(0.404575,0.194621)
(0.420309,0.193703)(0.436042,0.192574)(0.451776,0.191252)(0.467510,0.189755)(0.483243,0.188099)
(0.498977,0.186299)(0.514711,0.184369)(0.530444,0.182321)(0.546178,0.180166)(0.561912,0.177915)
(0.577645,0.175578)(0.593379,0.173164)(0.609113,0.170681)(0.624847,0.168138)(0.640580,0.165540)
(0.656314,0.162895)(0.672048,0.160208)(0.687781,0.157486)(0.703515,0.154733)(0.719249,0.151955)
(0.734982,0.149155)(0.750716,0.146338)(0.766450,0.143508)(0.782184,0.140669)(0.797917,0.137822)
(0.813651,0.134973)(0.829385,0.132123)(0.845118,0.129274)(0.860852,0.126431)(0.876586,0.123593)
(0.892319,0.120765)(0.908053,0.117947)(0.923787,0.115141)(0.939521,0.112350)(0.955254,0.109573)
(0.970988,0.106814)(0.986722,0.104072)(1.002455,0.101350)(1.018189,0.098648)(1.033923,0.095968)
(1.049656,0.093309)(1.065390,0.090673)(1.081124,0.088061)(1.096857,0.085473)(1.112591,0.082910)
(1.128325,0.080373)(1.144059,0.077862)(1.159792,0.075376)(1.175526,0.072918)(1.191260,0.070487)
(1.206993,0.068083)(1.222727,0.065707)(1.238461,0.063358)(1.254194,0.061037)(1.269928,0.058745)
(1.285662,0.056481)(1.301396,0.054245)(1.317129,0.052038)(1.332863,0.049859)(1.348597,0.047709)
(1.364330,0.045587)(1.380064,0.043493)(1.395798,0.041428)(1.411531,0.039391)(1.427265,0.037382)
(1.442999,0.035401)(1.458733,0.033448)(1.474466,0.031524)(1.490200,0.029626)(1.505934,0.027757)
(1.521667,0.025915)(1.537401,0.024100)(1.553135,0.022312)(1.568868,0.020550)(1.584602,0.018816)
(1.600336,0.017108)(1.616069,0.015426)(1.631803,0.013770)(1.647537,0.012140)(1.663271,0.010536)
(1.679004,0.008957)(1.694738,0.007403)(1.710472,0.005873)(1.726205,0.004369)(1.741939,0.002888)
(1.757673,0.001432)(1.773406,0.000000)};
\end{scope}
\foreach \x/\sty/\labelname in {1.10/nTwo/{n=2},4.10/nFive/{n=5},7.10/nTwenty/{n=20},10.10/nInf/{n\to\infty}}{
\draw[\sty] (\x,-1.36)--++(.83,0) node[right,black,inner sep=3pt] {$\labelname$};}
\end{tikzpicture}
}%
\caption{Valuation differences among consumers purchasing their second choices}\label{fig:scaled}
\fnote{Valuations are uniform on $[0,1]$. The vertical axis gives the fraction of all consumers who purchase their second choices and whose valuation difference, in the indicated units, is at least the value on the horizontal axis.}
\end{figure}
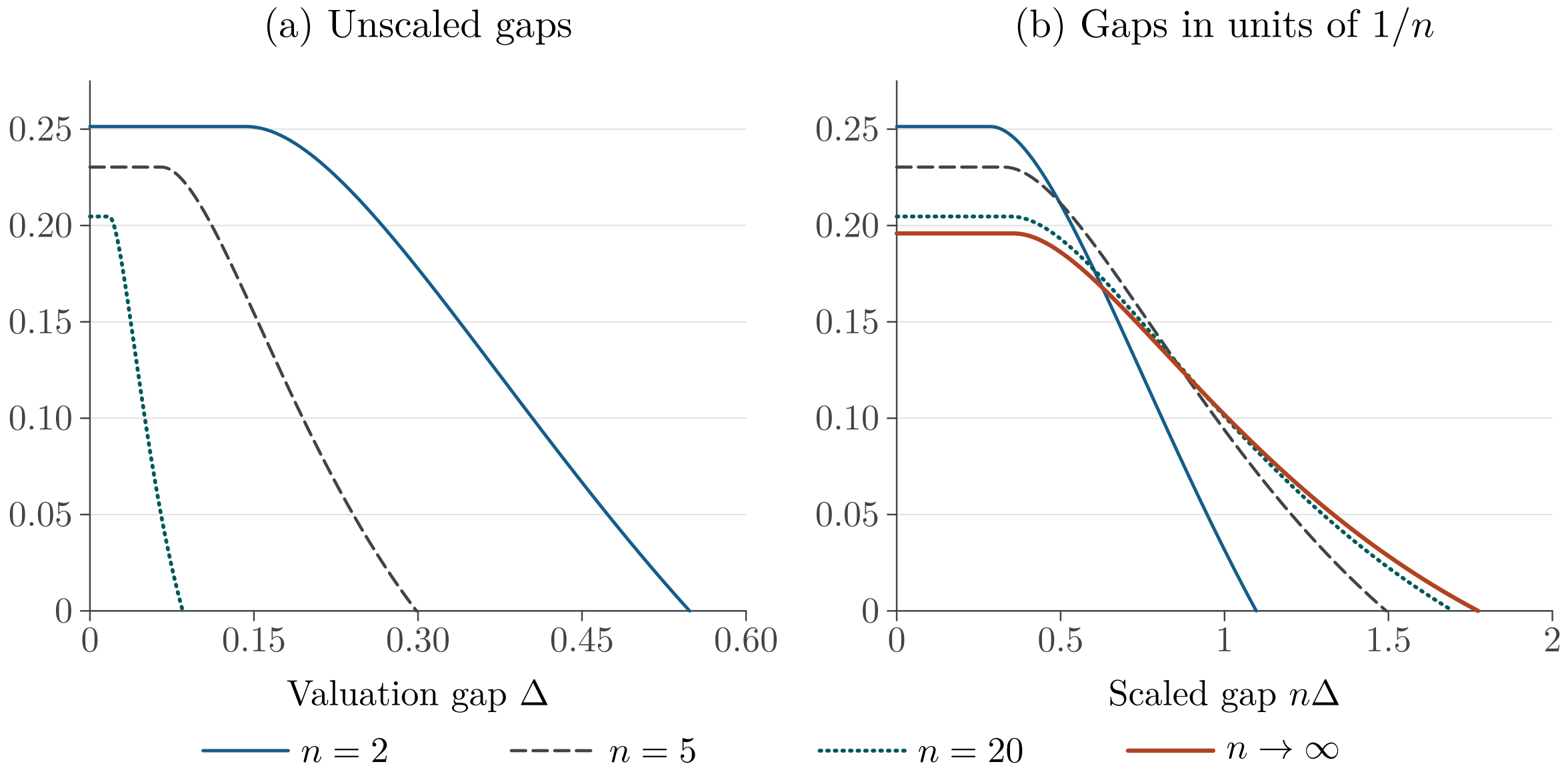
\FloatBarrier

Figure~\ref{fig:scaled} illustrates the result under uniform valuations. Panel (a) plots the fraction of consumers who purchase their second choices and whose two highest valuations differ by at least the value on the horizontal axis. The vertical intercept measures the fraction of consumers purchasing their second choices, while the area under the curve measures the aggregate loss in match value. As the number of firms grows, the area shrinks considerably faster than the intercept.

Panel (b) rescales the horizontal axis by the number of firms. The resulting curves converge to a nondegenerate limit. Thus, although a substantial fraction of consumers continue to purchase their second choices, the loss in match value per affected consumer vanishes at the same rate as the Bertrand price.

How much of the price reduction ultimately benefits consumers? When $f(\V-)>0$, we obtain
\[
 \lim_{n\to\infty}\frac{\cs_n^o-\cs_n^B}{\pb_n-\po_n}\simeq0.678.
\]
Thus, even after accounting for the loss in match value, consumers retain approximately two-thirds of the price reduction as gains in consumer surplus.
\FloatBarrier%
\section{Conclusion}\label{sec:conclusion}

How should a platform use its knowledge of consumers' preferences to promote price competition? We have shown that by jointly personalizing search orders and search costs, a platform can intensify competition beyond the Bertrand benchmark and even eliminate market power entirely.

The consumer-optimal design strikes a balance between intensifying price competition and preserving match quality. It occasionally places consumers' second choices first and makes further search just costly enough for them to stop. The resulting threat of search disciplines firms' pricing decisions, even though no consumer searches beyond the first product in equilibrium. This mechanism remains powerful even in markets with many competing firms.

Our analysis also suggests that observed search behavior alone may reveal little about the intensity of price competition. In our duopoly example, a platform that always places consumers' favorite products first and makes further search free can sustain the Bertrand price. A platform that always places their second choices first and sets search costs equal to valuation differences can sustain a price of zero. Under both designs, each firm receives half of all first visits, and every consumer stops after inspecting a single product. What distinguishes the two markets is how consumers would respond to a price increase.%
\clearpage
\begingroup\singlespacing\fontsize{11}{13.3}\selectfont\setlength{\bibsep}{6pt}

\endgroup%
\clearpage
\appendix
\setstretch{1.17}
\numberwithin{equation}{section}
\renewcommand{\theHequation}{app.\Alph{section}.\arabic{equation}}
\section{The Bertrand Benchmark}\label{app:benchmark}
\subsection{Proof of Lemma~\ref{lem:full}}\label{app:full}

Write $S=1-F$ and let $h=f/S$ denote the hazard rate. Log-concavity of $f$ implies that $F$ and $S$ are log-concave and that $h$ is weakly increasing.

Recall that a firm's demand when it charges $q$ and all other firms charge $p$ is
\[
 \db(q,p)=\E[S(q+(W-p)_+)].
\]
By the marginalization theorem of \citet{Prekopa}, $\db(q,p)$ is log-concave in $q$. Indeed, the joint density of valuations is log-concave, and the inequalities defining a purchase are linear in valuations and $q$. Consequently, the firm's profit $q\db(q,p)$ is strictly log-concave wherever it is positive.

At a symmetric equilibrium, the first-order condition is
\[
 p\,\E[f(\max\{W,p\})]=\frac{1-F(p)^n}{n}.
\]
It remains to establish existence and uniqueness. Let $Z_p=\max\{W,p\}$ and define
\[
 \lambda(p)=\frac{\E[f(Z_p)]}{\E[S(Z_p)]}
 =\frac{\E[h(Z_p)S(Z_p)]}{\E[S(Z_p)]}.
\]
The equilibrium condition can equivalently be written as $p\lambda(p)=1$.

We claim that $\lambda(p)$ is weakly increasing. To see this, observe that $\lambda(p)$ is a weighted average of $h(Z_p)$, with weights proportional to $S(Z_p)$. Increasing $p$ weakly increases $h(Z_p)$ for every realization of $W$. Moreover, for $p'>p$, the ratio
\[
 \frac{S(\max\{W,p'\})}{S(\max\{W,p\})}
\]
is weakly increasing in $W$. Thus, increasing $p$ also shifts relative weight toward realizations with higher hazard rates.

It follows that $p\lambda(p)$ is strictly increasing on $(0,\V)$. Continuity follows by dominated convergence, including at $\vp$ since $\Prb(W\leq\vp)=0$. The expression approaches zero as $p\downarrow0$ and diverges as $p\uparrow\V$, since $\lambda(p)\geq h(p)$ and the increasing hazard rate must diverge at the finite upper endpoint. Hence, there exists a unique solution $\pb>0$. A common price at or above $\V$ cannot be an equilibrium since a price reduction would be profitable.

Finally, for every $p<\pb$, we have $p\lambda(p)<1$. The derivative of the firm's profit with respect to its own price, evaluated at $q=p$, is therefore strictly positive. Thus, each firm has a profitable upward deviation.\pfend

\begin{applemma}\label{lem:cuts}
The function $p[1-F(p)^n]$ is strictly increasing on $[0,\pb]$.
\end{applemma}
\begin{proof}
Since $\lambda(p)\geq h(p)$, we have $ph(p)<1$ for every $p<\pb$. Consequently, $pS(p)$ is strictly increasing on this interval. In particular, $\pb$ is no greater than the monopoly price. The result follows from the decomposition
\[
 p[1-F(p)^n]=pS(p)\sum_{j=0}^{n-1}F(p)^j,
\]
since the second factor is positive and weakly increasing.
\end{proof}

\subsection{Proof of Proposition~\ref{prop:free}}

Under either restriction, a consumer can attain $(X-p)_+$ when all firms charge $p$. If search is free, she can inspect every product. If her favorite product is placed first, she can obtain the same payoff by stopping immediately.

Consequently, every consumer whose highest valuation exceeds $p$ purchases her favorite product, and no consumer incurs search costs. Each firm's equilibrium demand therefore equals its demand under Bertrand competition.

Now suppose firm $i$ raises its price to $q>p$. Consider any consumer who would purchase product $i$ at this price under Bertrand competition. She necessarily purchased product $i$ at the original price. Since she observes its price only upon inspection, the deviation cannot prevent her from inspecting it. Moreover, no other product yields a higher payoff. Hence,
\[
 D_i(q,p\mid\sigma)\geq\db(q,p).
\]
By Lemma~\ref{lem:full}, no price below $\pb$ can be implemented under either restriction.

Finally, placing every consumer's favorite product first and making all subsequent inspections free implements $\pb$. Following a price increase, consumers can discover their best alternative at no cost, so the firm retains exactly its Bertrand demand. Following a price reduction, the deviating firm cannot attract additional visits and can sell only to consumers who would purchase its product under Bertrand competition. Thus, neither deviation is profitable.

The maximum attainable consumer surplus under either restriction is therefore $\cs^B$.\pfend%
\section{Consumer-Optimal Search Design}
\subsection{Proof of Lemma~\ref{lem:shape}}\label{app:shape}

Fix $p\in(0,\pb)$. Recall that
\[
 H_p(t)=n\db(p+t,p)-\frac{pQ(p)}{p+t}.
\]
Since $H_p(0)=0$ and, by Lemma~\ref{lem:full}, a sufficiently small price increase is profitable under Bertrand competition, $H_p(t)>0$ for all sufficiently small $t>0$. Moreover, $H_p(\V-p)<0$.

By strict log-concavity of the firm's profit under Bertrand competition, there exists a unique $b(p)>0$ such that $H_p(t)>0$ if and only if $t\in(0,b(p))$.

We next establish that $H_p$ is strictly log-concave on this interval. Rewrite
\[
 H_p(t)=n\db(p+t,p)\left[1-\frac{pQ(p)}{n(p+t)\db(p+t,p)}\right].
\]
The first factor is log-concave by the argument in Lemma~\ref{lem:full}. Since the firm's profit is strictly log-concave, its reciprocal is strictly log-convex and hence strictly convex. The second factor is therefore strictly concave and positive on $(0,b(p))$, implying that it is strictly log-concave.

Consequently, $H_p$ has a unique maximizer $a(p)\in(0,b(p))$. It is strictly increasing before $a(p)$ and strictly decreasing thereafter until $b(p)$.

The characterization of $B_p(t)$ follows immediately from its definition in \eqref{eq:B}.\pfend

\subsection{Proof of Lemma~\ref{lem:attain}}\label{app:supply}

Fix $n=2$ and $p\in(0,\pb)$. Recall that
\[
 R_p^0(t)=M_p(t)+\max_{0\leq u\leq t}\{B_p(u)-M_p(u)\}.
\]
We have already established that $R(t)\geq R_p^0(t)$ for any search design implementing $p$ without excluding consumers whose highest valuations exceed $p$. It remains to show that this bound is attainable.

\apstep{Step 1. Show that $B_p(t)\leq M_p(t)$.}
Write $P=F(p)$ and $Q=1-P^2$. Decompose Bertrand demand as
\[
 2\db(p+t,p)=M_p(t)+N_p(t),
\]
where $N_p(t)=2PS(p+t)$ is the mass of consumers whose lower valuation is below $p$ and whose higher valuation exceeds $p+t$.

It suffices to establish that
\begin{equation}\label{eq:Nbound}
 (p+t)N_p(t)\leq pQ
\end{equation}
for every $t\geq0$. Indeed, \eqref{eq:Nbound} implies $H_p(t)\leq M_p(t)$. Since $M_p$ is nonnegative and weakly decreasing, it follows that $B_p(t)\leq M_p(t)$.

If $P=0$, the result is immediate. Otherwise, let $\alpha=ph(p)$. By Lemma~\ref{lem:full} and the monotonicity of the hazard rate, $P\leq-\log S(p)\leq ph(p)=\alpha\leq1$. Moreover, log-concavity of $S$ implies $S(p+t)/S(p)\leq e^{-h(p)t}$. Consequently,
\[
\begin{aligned}
 \frac{(p+t)N_p(t)}{pQ}
 &\leq\frac{2P}{1+P}\left(1+\frac tp\right)e^{-h(p)t}\\
 &\leq\frac{2P}{1+P}\frac{e^{\alpha-1}}{\alpha}
 \leq\frac{2e^{\alpha-1}}{1+\alpha}\leq1.
\end{aligned}
\]
The second inequality follows by maximizing $ve^{-\alpha(v-1)}$ over $v\geq1$, and the last follows from $\alpha\leq1$.

\apstep{Step 2. Establish feasibility.}
Define $L_p(t)=\max_{0\leq u\leq t}\{B_p(u)-M_p(u)\}$. Since $B_p$ is weakly decreasing, for any $t'>t$,
\[
 0\leq L_p(t')-L_p(t)\leq M_p(t)-M_p(t').
\]
Thus, $R_p^0=M_p+L_p$ is absolutely continuous and satisfies $0\leq-(R_p^0)'(t)\leq m_p(t)$ almost everywhere. Furthermore, Step~1 implies $R_p^0(\V-p)=0$.

It follows that the density of second-choice purchases required to attain $R_p^0$ is feasible. Applying the construction in Proposition~\ref{prop:implement} with $\mu_p(t)=-(R_p^0)'(t)$ establishes that the maximum attainable consumer surplus is $U_2(p)$. Indeed, in \eqref{eq:residual} the term $B_p(t)$ is now replaced by $R_p^0(t)\geq H_p(t)$, so the pricing constraints continue to hold.

\apstep{Step 3. Characterize the reversal region.}
For $t\leq a(p)$, $B_p(t)$ is constant, so $R_p^0(t)=B_p(t)$. On $(a(p),b(p))$, $B_p(t)$ is strictly decreasing. Wherever $R_p^0(t)>B_p(t)$, the running maximum $L_p(t)$ is locally constant, and hence $-(R_p^0)'(t)=m_p(t)$.

For $t\geq b(p)$, we have
\[
 R_p^0(t)=\left[M_p(t)+\max_{0\leq u\leq b(p)}\{B_p(u)-M_p(u)\}\right]_+.
\]
Consequently, there exists $c(p)\geq b(p)$ such that the density of second-choice purchases is strictly positive almost everywhere on $(a(p),c(p))$ and zero elsewhere.

Finally, since $H_p'(a(p))=0$ and $M_p'(a(p))<0$, the function $H_p-M_p$ is strictly increasing in a right neighborhood of $a(p)$. Thus, $R_p^0$ coincides with $H_p$ on a nondegenerate interval immediately to the right of $a(p)$. Each firm is therefore indifferent between charging the equilibrium price and every price in the corresponding interval of higher prices.\pfend

\subsection{Proof of Example~\ref{ex:excl}}\label{app:example}

Suppose valuations are independently and uniformly distributed on $[0,1]$, and fix $p=0.01$. We construct a search design that implements $p$ and strictly improves upon the optimal design without exclusion.

For notational convenience, we index the following functions by the deviating firm's price $q=p+t$, rather than the price increase $t$. Write $Q=1-p^2$ and let $e$ denote the mass of consumers excluded despite having a highest valuation above $p$. For $p\leq q\leq1$, define
\[
\begin{aligned}
 M(q)&=(1-q)^2,\\
 J_e(q)&=2p(1-q)-\frac{p(Q-e)}q,\\
 H_e(q)&=M(q)+J_e(q).
\end{aligned}
\]
Let $A_e$ and $u_e$ denote the maximizers of $H_e$ and $J_e$, respectively. In particular, $u_e=\sqrt{(Q-e)/2}$. Write $A=A_0$ and $u=u_0$.

\apstep{Step 1. Characterize the optimal design without exclusion.}
Direct calculation gives $0.073<A<0.074$, $0.707<u<0.708$, and $H_0(u)>0$. Since $J_0$ is strictly decreasing above $u$, equation~\eqref{eq:R} implies that the optimal tail of second-choice purchases without exclusion is
\[
 R_0(q)=\begin{cases}
 H_0(A),&p\leq q\leq A,\\
 H_0(q),&A<q\leq u,\\
 M(q)+J_0(u),&u<q\leq c,\\
 0,&c<q\leq1,
 \end{cases}
\]
where $c=1-\sqrt{-J_0(u)}\in(0.908,0.910)$.

The feasibility constraint binds throughout $(u,c)$. At these valuation differences $q-p$, the platform reverses the search order for every consumer whose lower valuation exceeds $p$.

\apstep{Step 2. Show that introducing exclusion reduces the surplus loss.}
For sufficiently small $e>0$, define $d_e>u_e$ and $c_e$ by
\[
 J_e(u_e)-J_e(d_e)=e,\qquad c_e=1-\sqrt{e-J_e(u_e)}.
\]
Since $d_e\to u$ as $e\downarrow0$, we have $A_e<u_e<d_e<c_e$ for sufficiently small $e$. Consider the following candidate tail:
\[
 R_e(q)=\begin{cases}
 H_e(A_e),&p\leq q\leq A_e,\\
 H_e(q),&A_e<q\leq d_e,\\
 M(q)+J_e(u_e)-e,&d_e<q\leq c_e,\\
 0,&c_e<q\leq1.
 \end{cases}
\]
By construction, $R_e(q)\geq H_e(q)$ for every $q\in[p,1]$. Let $L(e)=\int_p^1 R_e(q)\dd q$ denote the aggregate surplus loss. Since $J_e(u_e)-J_e(d_e)=2p(d_e-u_e)^2/d_e$, the cutoff $d_e$ has no finite right derivative at zero. We therefore differentiate first at $e>0$. The boundary terms cancel because adjacent pieces of $R_e$ agree at each cutoff. Using $H_e'(A_e)=J_e'(u_e)=0$, we obtain
\[
 L'(e)=p\left[\frac{A_e-p}{A_e}+\log\frac{d_e}{A_e}+\frac{c_e-d_e}{u_e}\right]-(c_e-d_e).
\]
Since $L$ is continuous at zero and $d_e\to u$, the mean value theorem gives
\[
 L'(0^+)=\lim_{e\downarrow0}L'(e)
 =p\left[\frac{A-p}{A}+\log\frac{u}{A}+\frac{c-u}u\right]-(c-u)<0.
\]
The bounds in Step~1 and $\log(u/A)<3$ suffice for the sign. Thus, provided that $R_e$ is implementable, introducing a sufficiently small mass of excluded consumers strictly increases consumer surplus.

\apstep{Step 3. Construct the search design.}
Let $g_e(q)=-R_e'(q)$ and $m(q)=-M'(q)$. The excess density $(g_e(q)-m(q))_+$ equals $-J_e'(q)$ on $(u_e,d_e)$ and zero elsewhere. Moreover, $\int_{u_e}^{d_e}-J_e'(q)\dd q=e$.

We construct the following search design.
\begin{itemize}[leftmargin=1.6em,topsep=4pt,itemsep=3pt]
\item \emph{Second-choice purchases.} At each valuation difference $q-p$, reverse the search order for a density $\min\{g_e(q),m(q)\}$ of consumers, using the cutoff construction in Proposition~\ref{prop:implement}. Set the search cost equal to the valuation difference.
\item \emph{Exclusion.} For consumers with $X=q\in(u_e,d_e)$ and $Y\leq-J_e'(q)/2$, place the less preferred product first and set the search cost equal to $X-p$.
\item \emph{Remaining consumers.} Place the favorite product first and make further search free.
\end{itemize}

Since the joint density of $(X,Y)$ is two and $-J_e'(q)\leq2p$, the second group consists of exactly a mass $e$ of consumers satisfying $Y<p<X$.

At equilibrium prices, the gain from continuing equals the search cost state by state for all three groups. Thus, every consumer stops at her first inspection, and consumers in the second group leave without purchasing. The resulting consumer surplus equals $\cs_0(p)-\int_p^1R_e(q)\dd q$.

\apstep{Step 4. Verify firms' pricing incentives.}
No upward deviation is profitable because $R_e(q)\geq H_e(q)$ and the construction attains the lower bound on deviation demand in Lemma~\ref{lem:bound}. In particular, an excluded consumer still leaves if the first firm raises its price, and the other firm's price is unobserved when she stops.

Consider a price reduction to $w<p$. A firm retains all its equilibrium sales. Additional sales may come from consumers whose highest valuations are below $p$ or from previously excluded consumers.

Since the exclusion rule selects consumers with the lowest $Y$ at each $X$, the fraction of excluded consumers whose lower valuation exceeds $w$ is at most $(p-w)/p$. Aggregating across the two firms' separate deviations, the additional revenue is therefore bounded above by
\[
 w\left[p^2-w^2+e\frac{p-w}{p}\right]
 \leq(p-w)(2p^2+e)<(p-w)(Q-e),
\]
where the final inequality holds for sufficiently small $e$.

The additional revenue is therefore smaller than the revenue lost on existing sales. By symmetry, neither firm benefits from lowering its price.

The proposed search design implements $p$ and, by Step~2, delivers strictly higher consumer surplus than any design implementing $p$ without exclusion.\pfend%
\section{Proof of Proposition~\ref{prop:noe}}\label{app:duo}

We establish that, in duopoly, no consumer-optimal search design excludes a positive mass of consumers whose highest valuations exceed the equilibrium price.

The difficulty, as illustrated by Example~\ref{ex:excl}, is that exclusion can be desirable conditional on the equilibrium price. Our proof therefore exploits the optimality of both the equilibrium price and the mass of excluded consumers.

The argument proceeds in three steps. First, we derive an upper bound on consumer surplus for any given equilibrium price and mass of excluded consumers. This bound is attained whenever there is no exclusion. Second, we establish a necessary condition for positive exclusion to maximize this bound conditional on the equilibrium price. Finally, we show that whenever this condition holds, a marginal increase in the equilibrium price strictly increases the upper bound. Consequently, the two optimality conditions cannot hold simultaneously.

The final step relies on an inequality implied by log-concavity. We reduce it to an inequality involving two parameters and verify it using rigorous rational interval bounds.

\subsection{A Relaxed Problem}

Fix an equilibrium price $p\in(0,\pb]$ and a mass $e$ of consumers whose highest valuations exceed $p$ but who do not purchase either product. Write $P=F(p)$, $Q=1-P^2$, and $r=Q-e$. Since the first inspection is free, $0\leq e\leq2P(1-P)$.

As in Appendix~\ref{app:example}, we index functions by the deviating firm's price $q\geq p$, rather than the price increase $q-p$. Define
\[
\begin{aligned}
 M(q)&=2\int_p^{\V}f(y)S(y+q-p)\dd y,\\
 N(q)&=2PS(q),\\
 D(q)&=M(q)+N(q).
\end{aligned}
\]
Recall that $M(q)$ and $N(q)$ measure the masses of consumers who would continue to purchase their favorite products under Bertrand competition following a price increase to $q$, according to whether their lower valuations exceed $p$.

Define
\[
 H_e(q)=D(q)-\frac{pr}{q},\quad
 J_e(q)=N(q)-\frac{pr}{q},\quad
 B_e(q)=\max_{v\geq q}\{H_e(v)\}_+.
\]
By Lemma~\ref{lem:bound} and the monotonicity of $R$, any search design implementing $p$ and excluding a mass $e$ of consumers must satisfy
\begin{equation}\label{eq:Ce1}
 R(q-p)\geq B_e(q).
\end{equation}
We next incorporate the feasibility constraint. For any $p\leq u\leq q$, at most $M(u)-M(q)$ consumers with valuation differences between $u-p$ and $q-p$ can purchase their second choices. Moreover, at most $e$ consumers can be excluded. Consequently,
\[
 R(q-p)\geq R(u-p)-M(u)+M(q)-e.
\]
Since $R(u-p)\geq H_e(u)$, we obtain
\begin{equation}\label{eq:Ce2}
 R(q-p)\geq M(q)+\max_{p\leq u\leq q}J_e(u)-e.
\end{equation}
Combining \eqref{eq:Ce1} and \eqref{eq:Ce2}, define
\begin{equation}\label{eq:Re}
 R_e(q)=\max\left\{B_e(q),\ M(q)+\max_{p\leq u\leq q}J_e(u)-e\right\}.
\end{equation}
Consumer surplus is therefore bounded above by
\begin{equation}\label{eq:relax}
 \mathcal V(p,e)=\cs_0(p)-\int_p^{\V}R_e(q)\dd q.
\end{equation}
For any fixed $p$, $\mathcal V(p,e)$ is concave in $e$, since $R_e(q)$ is the pointwise maximum of affine functions of $e$. Moreover, when $e=0$, \eqref{eq:Re} coincides with \eqref{eq:R}.\footnote{In \eqref{eq:R}, write $B_p(u-p)=\max_{v\geq u}\{H_0(v)\}_+$. For $v\geq q$, $M(q)-M(u)\leq0$. For $u\leq v\leq q$, $M(u)\geq M(v)$. The reverse bounds follow by choosing $u=q$ and using $B_p(u-p)\geq H_0(u)$.} By Lemma~\ref{lem:attain}, the upper bound is then attainable.

Consider the relaxed problem
\begin{equation}\label{eq:relprob}
 \max_{0\leq p\leq\pb,\;0\leq e\leq2F(p)S(p)}\mathcal V(p,e),
\end{equation}
where we define $\mathcal V(0,0)=\E[Y]$.

To establish Proposition~\ref{prop:noe}, it suffices to show that every solution to \eqref{eq:relprob} satisfies $e=0$. Crucially, we do not need to establish that the upper bound is attainable for positive $e$.

\subsection{When Does the Feasibility Constraint Bind?}

We begin by establishing that the relaxed problem admits a solution. For $p>0$, continuity of $\mathcal V(p,e)$ follows from continuity of the integrals and maxima defining $R_e$. By \eqref{eq:Nbound}, $J_e(q)\leq pe/q\leq e$. As $p\downarrow0$, the inequalities $H_e(q)\leq R_e(q)\leq D(q)$ imply that $R_e(q)\to\Prb(\Delta\geq q)$ for every $q>0$. Hence, by dominated convergence,
\[
 \lim_{p\downarrow0}\mathcal V(p,e)=\E[X]-\E[\Delta]=\E[Y].
\]
The feasible set is compact, so a solution exists.

Suppose, toward a contradiction, that a solution involves $e>0$. Necessarily, $\vp<p<\pb$. Indeed, exclusion is impossible when $p\leq\vp$, and at $p=\pb$, the platform can attain $\cs_0(\pb)$ without exclusion, whereas $H_e(p)=e>0$ would require a strictly positive loss.

For the remainder of the proof, we suppress the dependence of $H_e$, $J_e$, and $B_e$ on $e$.

\phead{The shape of $B$.} By the same argument as in Lemma~\ref{lem:shape}, $H$ is strictly log-concave wherever it is positive. Since $H(p)=e>0$ and $H(\V)<0$, it has a unique maximizer $a\geq p$ and a unique zero $b_0>a$ on the decreasing portion of the function. Consequently,
\[
 B(q)=\begin{cases}
 H(a),&p\leq q\leq a,\\
 H(q),&a<q\leq b_0,\\
 0,&q>b_0.
 \end{cases}
\]

\phead{The shape of $J$.} Differentiating $J$ gives $J'(q)=-2Pf(q)+pr/q^2$. Thus, $J$ is strictly decreasing whenever $2Pq^2f(q)>pr$. Since $q^2f(q)$ is strictly log-concave, the set of prices satisfying this inequality is an interval. Consequently, $J$ can first increase, then decrease, and finally increase again.

Recall from \eqref{eq:Re} that the feasibility constraint binds whenever
\begin{equation}\label{eq:binding}
 M(q)+\max_{p\leq v\leq q}J(v)-e>B(q).
\end{equation}
The maximum on the left-hand side cannot be attained at $p$, since
\[
 M(q)+J(p)-e=M(q)-M(p)\leq0.
\]
Nor can it be attained at $q$, since $M(q)+J(q)-e=H(q)-e<B(q)$. Thus, whenever \eqref{eq:binding} holds, the running maximum of $J$ must be attained at an interior local maximum $u$ satisfying $J'(u)=0$.

Moreover, if \eqref{eq:binding} holds at some $q>u$, then
\[
 H(u)\geq M(q)+J(u)>e=H(p).
\]
Since $H'(u)=M'(u)<0$, it follows that $p<a<u<b_0$.

\phead{The binding interval.} The preceding observations imply that the set of prices at which the feasibility constraint binds, if nonempty, consists of a single interval $(d,c)$. Its lower endpoint $d>u$ satisfies
\begin{equation}\label{eq:drop}
 J(u)-J(d)=e.
\end{equation}
The interval ends when either $J(q)$ returns to $J(u)-e$ or $M(q)+J(u)-e$ falls to zero, whichever occurs first. In particular,
\begin{equation}\label{eq:ap-interval}
 H(d)>0,\qquad M(c)\geq e-J(u)>0.
\end{equation}
Here $J(u)\leq pe/u<e$. Furthermore, \eqref{eq:drop} implies
\begin{equation}\label{eq:interiore}
 e=J(u)-J(d)<N(u)<2PS(p).
\end{equation}
Thus, whenever the feasibility constraint binds, the mass of excluded consumers is strictly below its upper bound.

Finally, if the feasibility constraint never binds, a marginal reduction in $e$ strictly increases $\mathcal V(p,e)$. Indeed, reducing exclusion raises equilibrium profits and relaxes the pricing constraints without imposing any additional loss from the limited availability of consumers who can purchase their second choices. Formally, $B$ has strictly positive derivative in $e$ wherever positive, except possibly at a boundary. Its ties with the second term in \eqref{eq:Re} are isolated by the strict decrease of $M$ and the shape of $J$. The integrand is $1$-Lipschitz in $e$, so differentiation under the integral is valid.

We conclude that any solution involving positive exclusion must be interior and must have a nondegenerate interval over which the feasibility constraint binds.

\subsection{The Two Optimality Conditions}

Normalize valuations and prices by $u$, so that $u=1$. We keep this normalization fixed when varying $p$ and $e$. By the preceding analysis, $p<a<1<d<c$.

Define $\lambda=f(1)$, $\rho=f(p)/\lambda$, and $G=P/(p\lambda)$. Let $L=c-d$ denote the length of the interval over which the feasibility constraint binds, and let $\ell=\max\{b_0,c\}$. Since $J'(1)=0$, we have
\begin{equation}\label{eq:normalize}
 2P\lambda=pr,\qquad r=2G\lambda^2.
\end{equation}

\subsubsection{The Optimality Condition for Exclusion}

Consider a marginal increase in $e$, holding the equilibrium price fixed. Differentiating \eqref{eq:Re} yields, almost everywhere,
\[
 \frac{\partial R_e(q)}{\partial e}=
 \begin{cases}
 p/a,&p<q<a,\\
 p/q,&a<q<d,\\
 p-1,&d<q<c,\\
 p/q,&c<q<\ell,\\
 0,&q>\ell.
 \end{cases}
\]
The economic trade-off is apparent. Outside the binding interval, additional exclusion reduces equilibrium profits and tightens firms' pricing constraints. Within the binding interval, however, additional exclusion allows the platform to avoid reversing the search order for consumers with larger valuation differences.

Since the optimal mass of excluded consumers is interior, the first-order condition $\mathcal V_e(p,e)=0$ implies
\begin{equation}\label{eq:ap-foc}
 (1-p)L=p\left[1-\frac pa+\log\frac da+\log\frac{\ell}c\right].
\end{equation}
Define $\tau(a)=(1-p/a-\log a)/(1-p)$. Since $d>1$ and $\ell\geq c$, equation~\eqref{eq:ap-foc} implies
\begin{equation}\label{eq:Lbound}
 \frac Lp=\tau(a)+\frac{\log d+\log(\ell/c)}{1-p}\geq\tau(a).
\end{equation}
Thus, for positive exclusion to be optimal, the feasibility constraint must bind over a sufficiently long interval of prices.

\subsubsection{The Optimality Condition for the Equilibrium Price}

We now consider a marginal increase in the equilibrium price, holding the mass of excluded consumers fixed. We show that the lower bound on the length of the binding interval derived above implies $\mathcal V_p(p,e)>0$, contradicting optimality.

For convenience, define
\[
 W(q)=2Pf(q)-\frac{pr}{q^2}=-J'(q),\qquad K=r-2pPf(p).
\]
Throughout the differentiation, we hold the price increase $q-p$ fixed. The derivative of $M(q)$ with respect to $p$ is $-2f(p)S(q)$, which cancels the corresponding term in the derivative of $N(q)$. Consequently,
\[
 \frac{\partial H(q)}{\partial p}=-\frac Kq-W(q).
\]
On the binding interval $(d,c)$, the corresponding derivative is
\[
 \frac{\partial}{\partial p}[M(q)+J(1)-e]=2f(p)[S(1)-S(q)]-K.
\]
The envelope theorem allows us to disregard the movements of the maximizing arguments of $H$ and $J$. Moreover, the expressions defining $R_e$ coincide at their switching points, so the movements of these points have no first-order effect on the integral. Locally bounded derivatives at fixed increases give a common Lipschitz bound for the maxima and justify differentiation under the integral. We extend $R_e$ by zero for increases above $\V-p$.

Differentiating \eqref{eq:relax} and collecting terms gives
\begin{equation}\label{eq:Vp}
\begin{aligned}
 \mathcal V_p(p,e)={}&-Q+\frac{KL}{p}+(a-p)W(a)+\int_a^dW(q)\dd q\\
 &+\int_c^\ell W(q)\dd q-2f(p)\int_d^c[S(1)-S(q)]\dd q,
\end{aligned}
\end{equation}
where we have used \eqref{eq:ap-foc} to simplify the coefficient on $K$.

Recall from \eqref{eq:drop} that $\int_1^dW(q)\dd q=J(1)-J(d)=e$. Thus, combining this integral with the first term in \eqref{eq:Vp} yields $-Q+e=-r$. Furthermore,
\[
 \int_c^\ell W(q)\dd q\geq-\frac{pr}{c}\log\frac{\ell}{c}.
\]
Define
\[
\begin{aligned}
 C_*&=1-p^2\rho-\frac{p\rho}{G}\frac{S(1)-S(c)}{\lambda},\\
 I_*&=(a-p)\frac{f(a)}{\lambda}+\int_a^1\frac{f(q)}{\lambda}\dd q.
\end{aligned}
\]
Using \eqref{eq:normalize}, we obtain
\[
 \frac{(a-p)W(a)+\int_a^1 W(q)\dd q}{r}
 =pI_*-\frac{2p}a+\frac{p^2}{a^2}+p.
\]
Since $K/r=1-p^2\rho$, the terms involving $L$ and the integral over $(d,c)$ together contribute at least $C_*L/p$ after division by $r$. For any $p<C\leq C_*$, the logarithmic terms in $CL/p$ from \eqref{eq:Lbound} cover the possible loss on $(c,\ell)$, since $C/(1-p)>p/c$. Combining these inequalities gives
\begin{equation}\label{eq:ap-slope}
 \frac{\mathcal V_p(p,e)}r\geq-2+p+pI_*+C\tau(a)+\left(1-\frac pa\right)^2.
\end{equation}
It remains to establish that the right-hand side of \eqref{eq:ap-slope} is strictly positive. We do so in the following two subsections using log-concavity of the valuation density.

\subsection{Implications of Log-Concavity}

We now derive bounds on the terms appearing in \eqref{eq:ap-slope}. The key observation is that log-concavity allows us to control the valuation density using only its values at $p$ and $1$. This reduces the problem to verifying an inequality involving two parameters.

For convenience, define
\[
 \psi(x)=\int_0^1e^{tx}\dd t=
 \begin{cases}(e^x-1)/x,&x\ne0,\\1,&x=0.\end{cases}
\]
Let $\beta=\log\rho/(1-p)$ and $g(x)=e^{\beta(1-x)}$, and write $A=\psi(\beta(1-p))$ and $B_1=(1-p)A$.

By construction, $\log g$ is the chord connecting the values of $\log(f/\lambda)$ at $p$ and $1$. Log-concavity therefore implies $f(x)/\lambda\geq g(x)$ on $[p,1]$ and $f(x)/\lambda\leq g(x)$ on $[0,p]$. Moreover, since $q^2f(q)$ crosses the threshold $pr/(2P)$ from below at $q=1$, the right derivative of $\log f$ at $1$ is at least $-2$. Hence $\beta\leq2$.

It follows that
\begin{equation}\label{eq:ap-chord}
\begin{aligned}
 G&\leq\overline G\equiv\rho\psi(\beta p),\\
 I_*&\geq I(a)\equiv(a-p)g(a)+(1-a)\psi(\beta(1-a)).
\end{aligned}
\end{equation}

\subsubsection{Bounding the Location of the Maximum}

Since $a$ maximizes $H$, its first-order condition gives
\[
 \frac{pr}{a^2}=2Pf(a)+2\int_p^{\V}f(y)f(y+a-p)\dd y.
\]
Restricting the integral to $[p,1-a+p]$ and applying the exponential lower bound derived above, we obtain
\[
\begin{aligned}
 \int_p^{\V}f(y)f(y+a-p)\dd y
 &\geq\lambda^2\int_p^{1-a+p}g(y)g(y+a-p)\dd y\\
 &\geq\lambda^2\rho(1-a),
\end{aligned}
\]
where the second inequality follows from Jensen's inequality. Substituting this bound into the first-order condition, using \eqref{eq:normalize} and \eqref{eq:ap-chord}, and rearranging yields
\begin{equation}\label{eq:ap-peak}
 \frac{1+a}{a^2}\geq\beta\psi(\beta(1-a))+\frac{1}{p\psi(\beta p)}
 \geq\frac1p+\frac{\beta}{2}.
\end{equation}
The last inequality follows from $e^x\geq1+x$ and $1/\psi(x)\geq1-x/2$.\footnote{The latter follows from $(x/2)\coth(x/2)\geq1$, with the value at zero given by continuity.}

\subsubsection{Bounding the Length of the Binding Interval}

Define $z=S(p)/\lambda$, $s_1=S(1)/\lambda$, and $h_0=1-p-pB_1$. The exponential lower bound on $f$ over $[p,1]$ implies $s_1\leq z-B_1$. Moreover, since $e=Q-r$, equation~\eqref{eq:normalize} gives $e/\lambda^2=z^2+2pGz-2G$. Consequently,
\begin{equation}\label{eq:z0}
 z\geq z_0(G)\equiv\frac{2}{\sqrt{p^2+2/G}+p}.
\end{equation}

We next exploit the restriction on the upper endpoint of the binding interval. The increasing hazard rate implies that, for $p\leq y<\V$,
\[
 \frac{S(y+q-p)}{S(y)}\leq\frac{S(q)}{S(p)}.
\]
Integrating gives $M(q)\leq S(p)S(q)$. Combining this inequality with \eqref{eq:ap-interval}, we obtain $e-J(1)\leq M(c)\leq S(p)S(c)$. Since $c\geq1+L$, the increasing hazard rate also implies $S(c)/\lambda\leq s_1e^{-L/s_1}$. Combining these inequalities yields
\begin{equation}\label{eq:ap-tail}
\begin{aligned}
 z^2-2Gh_0&\leq\frac{e-J(1)}{\lambda^2}\\
 &=z^2-2G[1-p-p(z-s_1)]\\
 &\leq z(z-B_1)\exp\left(-\frac{L}{z-B_1}\right).
\end{aligned}
\end{equation}
In particular, $2Gh_0>B_1z$. We also obtain
\begin{equation}\label{eq:ap-tail2}
 \frac{S(1)-S(c)}{\lambda G}\leq\frac{2h_0}{z}-\frac{B_1}{G}.
\end{equation}

Write $z_0=z_0(G)$. We first establish that $z_0>B_1$. Otherwise,
\[
 2Gh_0\leq2G(1-pz_0)=z_0^2\leq B_1z,
\]
a contradiction. For $z>B_1$, the derivative of $z(z-B_1)\exp(-L/(z-B_1))$ is strictly smaller than $2z$, since $(1+x)e^{-x}\leq1$ for $x\geq0$. Thus, the inequality between the two extremes of \eqref{eq:ap-tail} remains valid when $z$ is replaced by $z_0$. Substituting $2G=z_0^2/(1-pz_0)$ and rearranging gives
\[
 \frac{(1-p)z_0-B_1}{z_0-B_1}\geq
 (1-pz_0)\left[1-\exp\left(-\frac{L}{z_0-B_1}\right)\right].
\]
The left-hand side is increasing in $z_0$, while the right-hand side is decreasing. Since $z_0(G)$ is increasing in $G$, we can replace $G$ with $\overline G$.

Define $Z=z_0(\overline G)$, $t=Z-B_1$, and $\delta=(1-p)(Z-A)$. Using $L\geq p\tau(a)$ from \eqref{eq:Lbound}, we obtain the following necessary conditions:
\begin{equation}\label{eq:ap-length}
 Z>A,\qquad \frac{\delta}{t}\geq(1-pZ)\left[1-\exp\left(-\frac{p\tau(a)}{t}\right)\right].
\end{equation}

\subsubsection{Restricting the Parameter Space}

The condition $Z>A$ is equivalent to $pA+A^2/(2\overline G)<1$. By Jensen's inequality, $A^2\geq\rho$. Moreover, $A\geq1+\beta(1-p)/2$. Using $1/\psi(x)\geq1-x/2$, we obtain
\[
 1>pA+\frac{A^2}{2\overline G}\geq 1+\left(p-\frac12\right)\left(1-\frac{\beta p}{2}\right).
\]
Since $\beta\leq2$ and $p<1$, this implies $p<1/2$. When $\beta<0$, we also have
\[
 \left(\frac{\sinh(|\beta|(1-p)/2)}{|\beta|(1-p)/2}\right)^2
 =\frac{A^2}{\rho}<2\psi(\beta p)\leq2.
\]
Since $\sinh(3/2)/(3/2)>\sqrt{2}$ and $\psi(-2)<1/2$, it follows that $|\beta|(1-p)<3$ and $|\beta|p<2$. Consequently, any candidate optimum involving positive exclusion must satisfy
\begin{equation}\label{eq:rectangle}
 0<p<\frac12,\qquad -5<\beta\leq2.
\end{equation}

\subsubsection{A Lower Bound on \texorpdfstring{$C_*$}{C*}}

Replacing $z$ with $z_0$ in \eqref{eq:ap-tail2} gives
\[
 \frac{S(1)-S(c)}{\lambda G}\leq\frac{2[(1-p)z_0-B_1]}{z_0^2}.
\]
The right-hand side is increasing in $z_0$ for $z_0\leq2A$. Moreover, $Z\leq\sqrt{2\overline G}<2\sqrt{\rho}\leq2A$, where the second inequality follows from $\psi(\beta p)\leq\psi(1)<2$. We therefore obtain the following lower bound:
\begin{equation}\label{eq:ap-coeff}
 C_*\geq C\equiv 1-p^2\rho-\frac{2p\rho\delta}{Z^2}.
\end{equation}
Combining \eqref{eq:ap-slope}, \eqref{eq:ap-chord}, and \eqref{eq:ap-coeff}, it remains to verify that $C>p$ and
\begin{equation}\label{eq:target}
 -2+p+pI(a)+C\tau(a)+\left(1-\frac pa\right)^2>0
\end{equation}
whenever the restrictions in \eqref{eq:ap-peak}, \eqref{eq:ap-length}, and \eqref{eq:rectangle} are satisfied.

\subsection{Verification of the Final Inequality}

The following lemma completes the argument.

\begin{applemma}\label{lem:ap-finite}
Suppose $0<p<1/2$, $-5<\beta\leq2$, and $p\leq a\leq1$. If \eqref{eq:ap-peak} and \eqref{eq:ap-length} hold, then $C>p$ and
\begin{equation}\label{eq:ap-final}
 -2+p+pI(a)+C\tau(a)+\left(1-\frac pa\right)^2>\frac1{100}.
\end{equation}
\end{applemma}

\begin{proof}
We establish the result using rigorous interval arithmetic. We partition the parameter space $[0,1/2]\times[-5,2]$ of $(p,\beta)$ into rectangles. On each rectangle, we either establish that the necessary conditions for positive exclusion cannot hold or verify \eqref{eq:ap-final} uniformly over all admissible values of $a$.

We describe the verification procedure below. The accompanying replication code implements all calculations using rational arithmetic.

\apstep{Step 1. Bounding the admissible parameter space.}
Consider a rectangle $[l,h]\times[m,n]$. Throughout the proof, subscripts $\downarrow$ and $\uparrow$ denote lower and upper bounds, respectively.

Let $x$ and $y$ denote the minimum and maximum of $\beta(1-p)$ over the rectangle. Both are attained at corners. By monotonicity, we obtain the bounds
\[
\begin{aligned}
 A_\downarrow&=\psi(x),\qquad \rho_\uparrow=e^y,\\
 \overline G_\uparrow&=\rho_\uparrow\psi(\max\{nl,nh\}),\\
 Z_\uparrow&=\frac{2}{\sqrt{l^2+2/\overline G_\uparrow}+l}.
\end{aligned}
\]
We round these bounds outward as described in Step~3. If $Z_\uparrow\leq A_\downarrow$, condition \eqref{eq:ap-length} cannot hold, and we discard the rectangle.

Next, by \eqref{eq:ap-peak}, an upper bound $a_0$ on $a$ is given by the positive solution to
\[
 \frac{1+a_0}{a_0^2}=\frac1h+\frac m2,
\]
whenever the right-hand side exceeds two. Otherwise, set $a_0=1$.

Since $\tau$ is decreasing on $[p,1]$,
\[
 \tau(a)\geq\tau_0\equiv\max\left\{1,\frac{1-h/a_0-\log a_0}{1-l}\right\}.
\]
Let $t_\uparrow=Z_\uparrow-(1-h)A_\downarrow$. Using the identity $\delta/t=1-pZ/t$, a necessary condition for \eqref{eq:ap-length} is
\begin{equation}\label{eq:lengthtest}
 1-\frac{lZ_\uparrow}{t_\uparrow}\geq
 (1-hZ_\uparrow)\left[1-\exp\left(-\frac{l\tau_0}{t_\uparrow}\right)\right].
\end{equation}
Indeed, $Z/t$ decreases in $Z$ for fixed $B_1$ and increases in $B_1$ for fixed $Z$. If $hZ_\uparrow>1$, we can use zero as the lower bound on the right. We discard any rectangle violating the necessary condition.

\apstep{Step 2. Bounding the marginal benefit of raising the price.}
For each remaining rectangle, let $z'=\min\{Z_\uparrow,2A_\downarrow\}$. Maximizing $(Z-A_\downarrow)/Z^2$ over $0<Z\leq Z_\uparrow$ gives the lower bound
\[
 C_\downarrow=1-h^2\rho_\uparrow-
 2h\rho_\uparrow(1-l)\frac{z'-A_\downarrow}{(z')^2}.
\]
We require $C_\downarrow>h$. A lower bound on $I(a)$ is
\[
 I_\downarrow=\begin{cases}
 (1-h)A_\downarrow,&m\leq0,\\
 1-h+\dfrac m2(1-a_0)(1+a_0-2h),&m>0.
 \end{cases}
\]
To obtain this bound, observe that $I'(a)=-\beta(a-p)g(a)$. When $\beta\leq0$, $I(a)\geq I(p)$. When $\beta>0$, the bound follows from $e^x\geq1+x$ at $a_0$ and in the integral from $a_0$ to one. If $m\leq0<\beta$, the weaker bound $I(a)\geq1-p$ suffices.

Finally, differentiating with respect to $a$ gives
\[
 \frac{d}{da}\left[C\tau(a)+\left(1-\frac pa\right)^2\right]
 =\frac{a-p}{a^2}\left[\frac{2p}{a}-\frac{C}{1-p}\right].
\]
The expression in brackets is decreasing in $a$. Consequently, the minimum over $[p,a_0]$ is attained at an endpoint. It therefore suffices to verify that
\begin{equation}\label{eq:pricetest}
 -2+l+lI_\downarrow+\min\left\{
 C_\downarrow\frac{-\log h}{1-l},\
 C_\downarrow\tau_0+(1-h/a_0)^2
 \right\}>\frac1{100}.
\end{equation}

\apstep{Step 3. Exact verification.}
Whenever neither test is conclusive, we bisect the rectangle, alternating between the two coordinates and beginning with $p$.

All arithmetic is performed using rational numbers, with outward rounding at precision $\varepsilon=10^{-10}$. For square roots we use $\varepsilon\lfloor\sqrt{x/\varepsilon^2}\rfloor$, computed by integer arithmetic. For $Z_\uparrow$ and $a_0$, the program uses lower square roots in the denominators, rounds the quotient down, and adds $\varepsilon$, capping $a_0$ at one.

For $-5\leq x\leq2$, we use the Taylor expansion
\[
 \left|\psi(x)-\sum_{j=0}^{40}\frac{x^j}{(j+1)!}\right|
 \leq\frac{3^5\,5^{41}}{41!}<\varepsilon.
\]
The program rounds the sum down, then subtracts $\varepsilon$ for the lower bound and adds $2\varepsilon$ for the upper bound. It uses $e^x=1+x\psi(x)$ with the appropriate sign of $x$.

For logarithmic terms, letting $v=(1-w)/(1+w)$, we use
\[
 -\log w\geq2\left(v+\frac{v^3}{3}+\frac{v^5}{5}+\frac{v^7}{7}\right),\qquad 0<w\leq1.
\]
We also use
\[
 1-e^{-x}\geq1-\frac{1}{1+x+x^2/2+x^3/6+x^4/24},\qquad x\geq0.
\]
The logarithmic lower bound and the lower bounds on $\tau_0$, $-\log h/(1-l)$ and $C$ are rounded down.

The procedure terminates after at most 20 successive bisections. Of the 1,968 terminal rectangles, 1,328 violate \eqref{eq:lengthtest}, and the remaining 640 satisfy $C_\downarrow>h$ and \eqref{eq:pricetest}. Since the rectangles cover the entire parameter space, including their boundaries, the result follows.
\end{proof}

\subsection{Completing the Proof of Proposition~\ref{prop:noe}}

Suppose a solution to the relaxed problem involves positive exclusion. By \eqref{eq:ap-slope}, \eqref{eq:ap-chord}, and Lemma~\ref{lem:ap-finite},
\[
 \mathcal V_p(p,e)>\frac{r}{100}>0.
\]
Since the solution is interior, a marginal increase in the equilibrium price is feasible and strictly improves the relaxed objective, contradicting optimality.

Thus, every solution to the relaxed problem satisfies $e=0$. Since the upper bound is attainable without exclusion by Lemma~\ref{lem:attain} for positive prices and by the zero-price design at $p=0$, every consumer-optimal search design and associated equilibrium induces all consumers whose highest valuations exceed the equilibrium price to purchase a product.\pfend%
\section{Proof of Lemma~\ref{lem:chord}}\label{app:chord}

Fix $n\geq3$, $p>0$, and $t>0$ such that $H_p(t)>0$. Write $q=p+t$, $P=F(p)$, and $Q=1-P^n$. We wish to establish that
\begin{equation}\label{eq:chordgoal}
 nP^{n-1}q^2f(q)<pQ.
\end{equation}
The proof proceeds in three steps.

\apstep{Step 1. Establish a necessary condition for a profitable price increase.}
Recall that $S=1-F$. By log-concavity of $S$, for every $p\leq y<\V$,
\[
 \frac{S(y+t)}{S(y)}\leq\frac{S(q)}{S(p)}.
\]
Consequently,
\[
\begin{aligned}
 n\db(q,p)&=n\E[S(\max\{W,p\}+t)]\\
 &\leq n\E[S(\max\{W,p\})]\frac{S(q)}{S(p)}
 =Q\frac{S(q)}{S(p)}.
\end{aligned}
\]
Since $H_p(t)>0$, we have $nq\db(q,p)>pQ$. Combining these inequalities yields
\begin{equation}\label{eq:monoprofit}
 qS(q)>pS(p).
\end{equation}
Thus, any price increase that is profitable under Bertrand competition must also be profitable for a monopolist facing the same valuation distribution.

\apstep{Step 2. Derive bounds from log-concavity.}
If $P=0$, \eqref{eq:chordgoal} holds immediately. Otherwise, both $p$ and $q$ lie in the interior of the support. Define
\[
 x=\frac pq,\qquad z=\frac{S(p)}{qf(q)},\qquad G=\frac{P}{pf(q)},\qquad
 \beta=\frac{\log(f(p)/f(q))}{1-x}.
\]
Recall from Appendix~\ref{app:duo} that $\psi(w)=\int_0^1 e^{sw}\dd s$. Let $A=\psi(\beta(1-x))$.

By log-concavity, $\log f$ lies above the chord connecting its values at $p$ and $q$ on $[p,q]$, and below the extension of this chord to the left of $p$. Integrating the corresponding exponential bounds and using \eqref{eq:monoprofit}, we obtain
\[
 (1-x)S(p)>F(q)-F(p)\geq(q-p)f(q)A,
\]
and
\[
 G\leq e^{\beta(1-x)}\psi(\beta x)\leq A^2\psi(\beta x),
\]
where the last inequality follows from Jensen's inequality.

The first inequality implies $z>A$. Moreover, using $\psi(w)\geq1+w/2$ and $1/\psi(w)\geq1-w/2$, we obtain
\begin{equation}\label{eq:dthird}
 xA+(1-x)\frac{A^2}{G}\geq x\left(1+\frac{\beta(1-x)}2\right)
 +(1-x)\left(1-\frac{\beta x}2\right)=1.
\end{equation}

\apstep{Step 3. Exploit the presence of at least three firms.}
Expanding $Q=[P+S(p)]^n-P^n$ and retaining the first two terms gives
\[
 Q\geq nP^{n-1}S(p)+\frac{n(n-1)}2P^{n-2}S(p)^2.
\]
The two terms on the right-hand side are the probabilities that exactly one and exactly two valuations exceed $p$, respectively. Consequently,
\[
\begin{aligned}
 \frac{pQ}{nP^{n-1}q^2f(q)}
 &\geq xz+\frac{n-1}2\frac{z^2}{G}\\
 &> xA+(1-x)\frac{A^2}{G}\geq1,
\end{aligned}
\]
where the strict inequality follows from $z>A$, $0<x<1$, and $(n-1)/2\geq1$. The final inequality follows from \eqref{eq:dthird}. This establishes \eqref{eq:chordgoal}.\pfend%
\section{Proof of Lemma~\ref{lem:strict}}\label{app:interior}

We establish that $U_n$ is continuous on $[0,\pb]$ and that neither endpoint maximizes consumer surplus.

Throughout this appendix, let $G(t)=\Prb(\Delta>t)$. For convenience, extend all tail functions by zero beyond their respective supports.

\subsection{Continuity and the Zero-Price Equilibrium}

For $p>0$, continuity of $U_n(p)$ follows from continuity of the integrals and maxima defining $R_p^0$.

Consider the limit as $p\downarrow0$. For every $t>0$, we have $H_p(t)\leq R_p^0(t)\leq G(t)$. Since $H_p(t)\to G(t)$, the dominated convergence theorem implies
\[
 \lim_{p\downarrow0}U_n(p)=\E[X]-\int_0^{\V}G(t)\dd t
 =\E[X]-\E[\Delta]=\E[Y].
\]
We next establish that $\E[Y]$ is precisely the maximum attainable consumer surplus at a zero equilibrium price.

Suppose a positive mass of consumers purchase their favorite products. Then, for some $t>0$, a positive mass of these consumers have valuation differences exceeding $t$. By the argument in Lemma~\ref{lem:bound}, some firm can profitably raise its price to $t$, contradicting equilibrium.

Consequently, consumer surplus cannot exceed $\E[Y]$. This upper bound is attained by placing every consumer's second choice first, her favorite second, and setting the cost of the second inspection equal to $\Delta$. All subsequent inspections are free. As in Proposition~\ref{prop:implement}, every consumer stops at her first inspection and switches after any price increase by the first firm.

Thus, $U_n(0)=\E[Y]$, establishing continuity at zero. Since $[0,\pb]$ is compact, $U_n$ attains its maximum.

\subsection{A Zero Price Is Never Optimal}

We show that, for sufficiently small $p>0$, the gain in match value from increasing the equilibrium price from zero to $p$ exceeds the additional consumer expenditure.

First, we establish that there exists $\delta>0$ such that $R_p^0(t)=B_p(t)$ for all $t\in[0,\delta]$ and sufficiently small $p>0$.

For $n\geq3$, this follows immediately from Proposition~\ref{prop:many}. For $n=2$, let $K$ be an upper bound on $f$. Since $F(p)\leq Kp$,
\[
\begin{aligned}
 \frac{d}{dt}[H_p(t)-M_p(t)]&=\frac{pQ(p)}{(p+t)^2}-2F(p)f(p+t)\\
 &\geq p\left[\frac{Q(p)}{(p+t)^2}-2K^2\right].
\end{aligned}
\]
Choosing $\delta$ sufficiently small makes this expression positive almost everywhere on $[0,\delta]$ for sufficiently small $p$. The desired equality then follows from \eqref{eq:R}.

Next, let $m>0$ be a lower bound on the density of $\Delta$ over $[0,2\delta]$, reducing $\delta$ if necessary. Such a bound exists because $f$ is strictly positive and continuous in the interior of its support. In the formula for $m_0$ in Section~\ref{sec:attaining}, it suffices to restrict the integral to a closed interval strictly inside the support.

Fix $t\in[\sqrt p,\delta]$. For any $v\geq t$, consider two cases. If $v\leq2t$, then, for sufficiently small $p$,
\[
 G(t)-H_p(v)\geq\frac{pQ(p)}{p+v}\geq\frac{p}{6t}.
\]
If $v>2t$, then
\[
 G(t)-H_p(v)\geq G(t)-G(v)\geq mt\geq\frac{mp}{t}.
\]
Since $G(t)\geq mt$, it follows from the definition of $B_p$ that
\[
 G(t)-R_p^0(t)\geq\min\left\{\frac16,m\right\}\frac pt.
\]
Integrating over $t\in[\sqrt p,\delta]$ and using $R_p^0\leq G$ elsewhere, we obtain
\[
 \int_0^{\V}[G(t)-R_p^0(t)]\dd t
 \geq\min\left\{\frac16,m\right\}p\log\frac{\delta}{\sqrt p}.
\]
The right-hand side exceeds $p$ for sufficiently small $p$. Meanwhile, $\cs_0(0)-\cs_0(p)\leq p$. Consequently, $U_n(p)>U_n(0)$ for all sufficiently small $p>0$.

\subsection{The Bertrand Price Is Never Optimal}

At $p=\pb$, strict log-concavity of the firm's profit implies that $H_{\pb}(t)<0$ for every $t>0$.

Consider reducing the equilibrium price to $p=\pb-\varepsilon$, where $\varepsilon>0$. Since
\[
 \frac{\partial}{\partial p}[n\db(p+t,p)]=-nF(p)^{n-1}f(p+t)
\]
almost everywhere, and $f$ is bounded, we have
\[
 \sup_{t\geq0}|H_p(t)-H_{\pb}(t)|=O(\varepsilon).
\]
Consequently, $B_p(t)=O(\varepsilon)$ uniformly in $t$. Moreover, for every fixed $t>0$, $B_p(t)=0$ for sufficiently small $\varepsilon$, since it suffices to consider increases up to $\V$.

For $n\geq3$, Proposition~\ref{prop:many} and dominated convergence therefore imply
\begin{equation}\label{eq:small}
 \int_0^{\V}R_p^0(t)\dd t=o(\varepsilon).
\end{equation}

For $n=2$, we must additionally account for the feasibility constraint. Recall from \eqref{eq:Re} with $e=0$ that
\[
 R_p^0(t)=\max\left\{B_p(t),\
 \max_{0\leq u\leq t}\{M_p(t)-M_p(u)+H_p(u)\}\right\}.
\]
At $p=\pb$, the second term is strictly negative for every fixed $t>0$. For $u>0$, this follows from $H_{\pb}(u)<0$. For $u=0$, it follows from $M_{\pb}(t)<M_{\pb}(0)$.

By continuity, the second term remains negative for each fixed $t>0$ when $\varepsilon$ is sufficiently small. Moreover, it is uniformly bounded above by $O(\varepsilon)$. Thus, \eqref{eq:small} also holds for duopoly.

Finally, $\cs_0(\pb-\varepsilon)-\cs_0(\pb)=\varepsilon Q(\pb)+o(\varepsilon)$. Combining this expression with \eqref{eq:small} yields
\[
 U_n(\pb-\varepsilon)-U_n(\pb)=\varepsilon Q(\pb)+o(\varepsilon)>0
\]
for sufficiently small $\varepsilon>0$.

We conclude that every consumer-optimal price satisfies $0<\po<\pb$ and $U_n(\po)>\cs^B$.\pfend%
\section{Proof of Proposition~\ref{prop:uniform}}\label{app:uniform}

We first establish that the upper bound on consumer surplus derived in Section~\ref{sec:least} admits a unique maximizing price. We then show that this upper bound is attainable at the maximizing price, including in duopoly.

\subsection{Characterizing the Optimal Price}

Under uniform valuations, the upper bound in \eqref{eq:upper} becomes
\begin{equation}\label{eq:uniformrelax}
 \whcs(p)=\frac{n}{n+1}-p+\frac{p^{n+1}}{n+1}
 -aH_p(a)-\int_a^bH_p(t)\dd t.
\end{equation}
Recall that $a$ and $b$ satisfy $H_p'(a)=0$ and $H_p(b)=0$, respectively. Equivalently,
\begin{equation}\label{eq:uniformab}
\begin{aligned}
 n(1-a)^{n-1}(p+a)^2&=pQ,\\
 (1-b)^n-p^n&=\frac{pQ}{p+b},
\end{aligned}
\end{equation}
where $Q=1-p^n$ and $a$ is the smallest positive root of the first equation.

By dominated convergence, $\whcs$ extends continuously to both endpoints, with $\whcs(0)=\E[Y]$ and $\whcs(\pb)=\cs^B$. The endpoint comparisons in Appendix~\ref{app:interior} imply that its maximum is attained in the interior.

Differentiating $H_p(t)$ with respect to $p$ yields $-\partial_pH_p(t)=QK_p(t)$, where
\[
 K_p(t)=\frac{t}{(p+t)^2}+\frac{np^{n-1}}{Q}\frac{t}{p+t}.
\]
Differentiating \eqref{eq:uniformrelax} and using $H_p'(a)=H_p(b)=0$, we obtain
\begin{equation}\label{eq:score}
 \frac{\whcs'(p)}Q=-1+aK_p(a)+\int_a^bK_p(t)\dd t.
\end{equation}
The first-order condition therefore coincides with \eqref{eq:uniformprice}.

\subsection{Uniqueness}

We establish that the normalized derivative in \eqref{eq:score} is strictly decreasing in $p$.

Let $\lambda=np^{n-1}/Q$ and $w=p+t$. Differentiating $K_p(t)$ with respect to $p$ gives
\[
 \frac{\partial K_p(t)}{\partial p}
 =\frac{t}{w^3}\left[-2-\lambda w+\lambda'w^2\right],
 \qquad \lambda'=\frac{n(n-1)p^{n-2}}{Q}+\lambda^2.
\]
We first show that $\partial K_p(t)/\partial p<0$ for every $t\in(0,b]$.

For $n\geq4$, since $p<\pb<1/n$, we have $\lambda'<1$.\footnote{Indeed $n(n-1)p^{n-2}\leq3/4$, $np^{n-1}\leq1/16$, and $Q\geq255/256$.} For $n=3$, we have
\[
 \lambda'-\lambda\leq\frac53\frac{27}{26}+\left(\frac9{26}\right)^2<2.
\]
In both cases, the quadratic expression in brackets is negative at $w=0$ and $w=1$. By convexity, it is negative throughout $[0,1]$.

For $n=2$, observe that $H_p(1-2p)=2p^2-p<0$. Consequently, $w\leq p+b<1-p$, implying
\[
 \lambda'w^2<\frac{2(1+p^2)}{(1+p)^2}<2.
\]
Thus, $\partial K_p(t)/\partial p<0$ for every $n\geq2$.

It remains to account for the dependence of $a$ and $b$ on $p$. Differentiating \eqref{eq:score} and collecting the terms involving $a'$ and $b'$, we obtain
\[
 aa'\partial_t K_p(a)+b'K_p(b)
 =\frac{aQ[\partial_t K_p(a)]^2}{H_p''(a)}
 +\frac{QK_p(b)^2}{H_p'(b)}<0,
\]
where the equality follows from implicit differentiation of \eqref{eq:uniformab}. The inequality follows from $H_p'(b)<0$ and $H_p''(a)<0$. The latter holds because $(1-t)^{n-1}(p+t)^2$ is strictly increasing at its first crossing of $pQ/n$.

Consequently, the normalized derivative in \eqref{eq:score} is strictly decreasing. Since the maximum is interior, the first-order condition admits a unique solution.

\subsection{Attainability}

For $n\geq3$, attainability follows immediately from Proposition~\ref{prop:many}. It remains to establish attainability in duopoly.

When $n=2$, the required density of second-choice purchases on $(a,b)$ is
\[
 \mu_p(t)=2(1-t)-\frac{pQ}{(p+t)^2},
\]
whereas the available density is $m_p(t)=2(1-p-t)$. Hence, condition \eqref{eq:feasible} holds if and only if $2(p+b)^2\leq Q$.

Solving the second equation in \eqref{eq:uniformab} gives
\[
 p+b=\frac{2+p-\sqrt{4p+5p^2}}{2}.
\]
Substitution shows that the feasibility condition is equivalent to
\begin{equation}\label{eq:fcheck}
 11p^2+8p\geq1.
\end{equation}
We show that the unique maximizer of \eqref{eq:uniformrelax} satisfies \eqref{eq:fcheck}. Evaluating \eqref{eq:uniformab} at $p=0.12$ gives $0.142<a<0.143$ and $0.568<b<0.569$. Using
\[
 \int_a^b K_p(t)\dd t=(1-\lambda p)\log\frac{p+b}{p+a}
 +\frac{p}{p+b}-\frac{p}{p+a}+\lambda(b-a),
\]
these bounds imply $\whcs'(0.12)/Q>0.05$.\footnote{To verify the logarithmic bound, let $r=(b-a)/(2p+a+b)>0.425/0.951$. Then $\log[(p+b)/(p+a)]>2(r+r^3/3)>0.95$.}

Since the normalized derivative is strictly decreasing, the maximizing price exceeds $0.12$, at which \eqref{eq:fcheck} already holds.

Thus, the upper bound is attainable at its unique maximizer for every $n\geq2$. In particular, the uniform duopoly solution can be established analytically without invoking Proposition~\ref{prop:noe}.

\subsection{The Optimal Search Order}

Under uniform valuations, the density of consumers with valuation difference $t$ and second-highest valuation between $p$ and $k$ is
\[
 n(n-1)\int_p^k y^{n-2}\dd y=n(k^{n-1}-p^{n-1}).
\]
Equating this expression to the required density $-H_p'(t)$ and solving for $k$ yields
\[
 k_p(t)=\left[p^{n-1}+(1-t)^{n-1}-\frac{pQ}{n(p+t)^2}\right]^{\frac1{n-1}}.
\]
Finally, the fraction of consumers purchasing their second choices is
\[
 \int_a^b\mu_p(t)\dd t=H_p(a)-H_p(b)=H_p(a).
\]
This completes the proof.\pfend%
\section{Proof of Theorem~\ref{thm:large}}\label{app:limit}

Write $r_n=(nC)^{1/\alpha}$. We first characterize the limiting distribution of the two highest valuations and the limiting Bertrand price. We then derive the platform's limiting optimization problem and establish that it admits a unique interior solution.

\subsection{The Two Highest Valuations}

Let $E_1$ and $E_2$ be independent standard exponential random variables. We first establish that
\begin{equation}\label{eq:oslimit}
 \big(r_n(\V-X),r_n(\V-Y)\big)
 \xrightarrow{d}\big(E_1^{1/\alpha},(E_1+E_2)^{1/\alpha}\big).
\end{equation}
Since $S(v_i)$ is uniformly distributed on $[0,1]$, the joint density of the two smallest observations among $nS(v_1),\ldots,nS(v_n)$ is
\[
 \left(1-\frac1n\right)\left(1-\frac vn\right)^{n-2},
 \qquad 0<u<v<n.
\]
This density converges to $e^{-v}$ on $0<u<v$, which is the joint density of $(E_1,E_1+E_2)$. Inverting \eqref{eq:tail} establishes \eqref{eq:oslimit}.

Consequently, for every $y\geq0$, $\Prb(r_n\Delta\geq y)\longrightarrow G_\alpha(y)$, where
\begin{equation}\label{eq:Galpha}
 G_\alpha(y)=\int_0^\infty\alpha u^{\alpha-1}e^{-(u+y)^\alpha}\dd u.
\end{equation}

We next establish convergence of all positive moments in \eqref{eq:oslimit}. By \eqref{eq:tail}, there exists $c>0$ such that $S(\V-h)\geq ch^\alpha$ for every $h\in[0,\V]$.

The event $r_n(\V-Y)>y$ requires that at most one valuation exceed $\V-y/r_n$. For $0\leq y\leq r_n\V$, the probability of each valuation exceeding this threshold is at least $ky^\alpha/n$, where $k=c/C$. The binomial distribution therefore implies
\begin{equation}\label{eq:taildom}
 \Prb(r_n(\V-Y)>y)\leq(1+ky^\alpha)e^{-ky^\alpha/2}.
\end{equation}
For larger $y$ the probability is zero. The same bound applies to $r_n(\V-X)$ and $r_n\Delta$. Convergence of all positive moments follows by dominated convergence.

\subsection{The Limiting Bertrand Price}

Log-concavity implies that $f$ is monotone in a neighborhood of $\V$. Consequently, \eqref{eq:tail} implies
\[
 f(\V-h)\sim C\alpha h^{\alpha-1}\qquad\text{as }h\downarrow0.
\]
To see this, bound $f(\V-h)$ by the average densities over the intervals corresponding to distances $[(1-\varepsilon)h,h]$ and $[h,(1+\varepsilon)h]$ from the upper endpoint. Apply \eqref{eq:tail} and let $\varepsilon\downarrow0$.

Let $W$ denote the highest of $n-1$ rival valuations and define $Z_n=\max\{W,\pb_n\}$. Since the Bertrand price is bounded above by the monopoly price, which is strictly below $\V$, $r_n(\V-Z_n)$ has the same limiting distribution and moment convergence as $r_n(\V-X)$.

It follows that
\[
 \frac{n}{r_n}\E[f(Z_n)]\longrightarrow
 \alpha\E[E_1^{1-1/\alpha}]=\alpha\Gamma(2-1/\alpha).
\]
To justify the convergence of expectations, observe that near $\V$, the scaled density is bounded by a constant multiple of $[r_n(\V-Z_n)]^{\alpha-1}$. Outside this neighborhood, the probability decays exponentially, and $f$ is bounded.

Applying Lemma~\ref{lem:full} and using $F(\pb_n)^n\to0$, we obtain
\begin{equation}\label{eq:berlim}
 r_n\pb_n\longrightarrow z_\alpha^B\equiv\frac{1}{\alpha\Gamma(2-1/\alpha)}.
\end{equation}

\subsection{The Limiting Optimization Problem}

Consider a sequence of prices $p_n\in[0,\pb_n]$ satisfying $r_np_n\to z\geq0$. Define
\begin{equation}\label{eq:limitB}
 B_z^\infty(y)=\sup_{v\geq y}
 \left\{G_\alpha(v)-\frac{z}{z+v}\right\}_+,
\end{equation}
with $B_0^\infty(y)=G_\alpha(y)$, and let
\begin{equation}\label{eq:limitL}
 L_\alpha(z)=\Gamma(1+1/\alpha)+z+\int_0^\infty B_z^\infty(y)\dd y.
\end{equation}
We establish that
\begin{equation}\label{eq:limvalue}
 r_n[\V-U_n(p_n)]\longrightarrow L_\alpha(z).
\end{equation}

The three terms in \eqref{eq:limitL} have natural economic interpretations. They capture, respectively, the difference between the highest possible valuation and the consumer's highest realized valuation, the equilibrium price, and the loss in match value from purchasing the second choice.

For the first two terms, \eqref{eq:oslimit} and moment convergence imply $r_n\E[\V-X]\to\Gamma(1+1/\alpha)$. Moreover, $r_n\E[(p_n-X)_+]\leq r_np_nF(p_n)^n\to0$. Hence,
\[
 r_n[\V-\cs_0(p_n)]\longrightarrow\Gamma(1+1/\alpha)+z.
\]

For the third term, recall from Proposition~\ref{prop:many} that, for $n\geq3$, the minimum loss in match value required to implement an interior price $p_n$ is the integral of $B_{p_n}$. At the endpoints take $B_0(t)=\Prb(\Delta>t)$ and $B_{\pb_n}(t)=0$.

For every $y>0$,
\[
 0\leq\Prb(r_n\Delta\geq y)-n\db(p_n+y/r_n,p_n)
 \leq\Prb(Y<p_n)\longrightarrow0.
\]
Since the limiting distribution of $r_n\Delta$ is continuous, convergence of its distribution function is uniform. Furthermore, for every fixed $y>0$,
\[
 \frac{r_np_nQ(p_n)}{r_np_n+v}\longrightarrow\frac{z}{z+v}
\]
uniformly over $v\geq y$. Taking the supremum in \eqref{eq:B} therefore yields
\begin{equation}\label{eq:tailconv}
 B_{p_n}(y/r_n)\longrightarrow B_z^\infty(y).
\end{equation}
When $z>0$, this convergence also holds at $y=0$.

Since $B_{p_n}(y/r_n)\leq\Prb(r_n\Delta\geq y)$, equation~\eqref{eq:taildom} provides an integrable upper bound. A change of variables and dominated convergence give
\[
 r_n\int_0^{\V-p_n}B_{p_n}(t)\dd t
 \longrightarrow\int_0^\infty B_z^\infty(y)\dd y.
\]
This establishes \eqref{eq:limvalue}.

\subsection{The Limiting Consumer-Optimal Price}

We next establish that $L_\alpha$ admits a unique minimizer $z_\alpha^o$ satisfying $0<z_\alpha^o<z_\alpha^B$.

\phead{Strict convexity.} By Prékopa's theorem, $G_\alpha$ is log-concave. Differentiating \eqref{eq:Galpha} gives $G_\alpha'(0)=-\alpha\Gamma(2-1/\alpha)$. Consequently, the strictly log-concave function $(z+y)G_\alpha(y)$ has a positive derivative at zero if and only if $z<z_\alpha^B$. Thus, $B_z^\infty(0)>0$ for $0<z<z_\alpha^B$, whereas $B_z^\infty$ vanishes identically for $z\geq z_\alpha^B$.

For each $y>0$, $B_z^\infty(y)$ is convex in $z$, since it is the supremum of convex functions. Moreover, it is bounded above by $G_\alpha(y)$ and continuous at zero. Hence, $L_\alpha$ is continuous and convex.

To establish strict convexity on $[0,z_\alpha^B]$, consider a strict convex combination of two distinct prices in this interval. At the intermediate price, the supremum in \eqref{eq:limitB} is positive for a nondegenerate interval of $y>0$ and is attained at some finite $v\geq y$. Since $-z/(z+v)$ is strictly convex in $z$, evaluating the objective at this same $v$ at the two original prices establishes a strict convexity inequality over that interval of $y$. Integrating yields strict convexity of $L_\alpha$.

\phead{The lower endpoint.} For fixed $y>0$, let $v_z$ be a maximizer in \eqref{eq:limitB} for sufficiently small $z$. Since $G_\alpha$ is strictly decreasing, $v_z\to y$ as $z\downarrow0$. For sufficiently small $z$,
\[
 \frac1{z+v_z}\leq\frac{G_\alpha(y)-B_z^\infty(y)}{z}\leq\frac1{z+y}.
\]
The middle expression therefore converges to $1/y$. By Fatou's lemma,
\[
 \liminf_{z\downarrow0}\int_0^\infty\frac{G_\alpha(y)-B_z^\infty(y)}{z}\dd y=\infty.
\]
Consequently, the saving in match value exceeds the price increase for sufficiently small $z>0$. The zero price cannot minimize $L_\alpha$.

\phead{The upper endpoint.} At $z=z_\alpha^B$, strict log-concavity implies
\[
 (z_\alpha^B+v)G_\alpha(v)<z_\alpha^B\qquad\text{for every }v>0.
\]
As $z\uparrow z_\alpha^B$, the interval over which $B_z^\infty$ is positive shrinks to zero. Indeed, the exponential tail excludes large $v$ uniformly, and the preceding inequality is strict on every compact interval bounded away from zero. Moreover, since $v/(z+v)^2\leq1/(4z)$,
\[
 \sup_{y\geq0}B_z^\infty(y)=O(z_\alpha^B-z).
\]
It follows that $\int_0^\infty B_z^\infty(y)\dd y=o(z_\alpha^B-z)$. Thus, a sufficiently small reduction in price strictly reduces $L_\alpha$.

Since $L_\alpha$ is strictly convex on $[0,z_\alpha^B]$ and strictly increasing above $z_\alpha^B$, it admits a unique minimizer $z_\alpha^o\in(0,z_\alpha^B)$.

\subsection{Convergence of Equilibrium Outcomes}

Since $\po_n<\pb_n$, equation~\eqref{eq:berlim} implies that the sequence $r_n\po_n$ is bounded. Consider any convergent subsequence with limit $z^*$.

By optimality of $\po_n$, for every fixed $z\in(0,z_\alpha^B)$ and sufficiently large $n$,
\[
 U_n(\po_n)\geq U_n(z/r_n).
\]
Applying \eqref{eq:limvalue} along the subsequence yields $L_\alpha(z^*)\leq L_\alpha(z)$. By uniqueness of the minimizer, $z^*=z_\alpha^o$. Consequently,
\[
 r_n\po_n\longrightarrow z_\alpha^o,\qquad
 \frac{\po_n}{\pb_n}\longrightarrow\frac{z_\alpha^o}{z_\alpha^B}\in(0,1).
\]
Furthermore, since $z_\alpha^o>0$, equation~\eqref{eq:tailconv} holds at zero. At any optimum with $n\geq3$, the mass of second-choice purchases equals $B_{\po_n}(0)$. Hence,
\[
 M_n^o\longrightarrow B_{z_\alpha^o}^\infty(0)>0.
\]
Both limiting constants depend only on $\alpha$.

\needspace{15\baselineskip}
\subsection{Positive Density at the Upper Endpoint}

When $f(\V-)>0$, we have $\alpha=1$, $C=f(\V-)$, and $G_1(y)=e^{-y}$. Equation~\eqref{eq:berlim} gives $z_1^B=1$.

For any $z\in(0,1)$, let $A$ and $B$ denote the maximizer and the positive zero of $e^{-y}-z/(z+y)$, respectively. They satisfy
\[
 e^{-A}=\frac{z}{(z+A)^2},\qquad e^{-B}=\frac{z}{z+B}.
\]
The first-order condition for minimizing $L_1(z)$ is
\[
 1=\frac{A^2}{(z+A)^2}+\log\frac{z+B}{z+A}+\frac{z}{z+B}-\frac{z}{z+A}.
\]
Solving these three equations numerically gives $z_1^o\simeq0.36259$, $A\simeq0.35737$, and $B\simeq1.77341$. Consequently,
\[
 \lim_{n\to\infty}\frac{\po_n}{\pb_n}\simeq0.36259,
 \qquad \lim_{n\to\infty}M_n^o\simeq0.19589.
\]
Finally, $L_1(z_1^B)=2$ and $L_1(z_1^o)\simeq1.56804$. Therefore,
\[
 \lim_{n\to\infty}\frac{\cs_n^o-\cs_n^B}{\pb_n-\po_n}
 =\frac{L_1(z_1^B)-L_1(z_1^o)}{z_1^B-z_1^o}\simeq0.67768.
\]
This completes the proof of Theorem~\ref{thm:large}.\pfend%

\begin{thebibliography}{99}

\bibitem[Armstrong(2017)]{Armstrong}
Armstrong, Mark (2017). ``Ordered Consumer Search.'' \emph{Journal of the European Economic Association}, 15(5), 989--1024.

\bibitem[Armstrong, Vickers, and Zhou(2009)]{AVZ}
Armstrong, Mark, John Vickers, and Jidong Zhou (2009). ``Prominence and Consumer Search.'' \emph{RAND Journal of Economics}, 40(2), 209--233.

\bibitem[Armstrong and Zhou(2022)]{AZ}
Armstrong, Mark, and Jidong Zhou (2022). ``Consumer Information and the Limits to Competition.'' \emph{American Economic Review}, 112(2), 534--577.

\bibitem[Chen, Huang, and Lian(2025)]{CHL}
Chen, Xiaoyu, Jingmin Huang, and Yibo Lian (2025). ``The Limits of Search Algorithms.'' \href{https://arxiv.org/abs/2503.03497}{arXiv:2503.03497}.

\bibitem[Condorelli and Szentes(2026)]{CS}
Condorelli, Daniele, and Balázs Szentes (2026). ``Buyer-Optimal Platform Design.'' \emph{RAND Journal of Economics}, 57(2), 285--299.

\bibitem[Friedler et~al.(2025)]{FFKT}
Friedler, Ophir, Hu Fu, Anna Karlin, and Ariana Tang (2025). ``Price Stability and Improved Buyer Utility with Presentation Design: A Theoretical Study of the Amazon Buy Box.'' \href{https://doi.org/10.1145/3696410.3714688}{\emph{Proceedings of the ACM Web Conference 2025}}.

\bibitem[Gabaix et~al.(2016)]{Gabaix}
Gabaix, Xavier, David Laibson, Deyuan Li, Hongyi Li, Sidney Resnick, and Casper G. de Vries (2016). ``The Impact of Competition on Prices with Numerous Firms.'' \emph{Journal of Economic Theory}, 165, 1--24.

\bibitem[Hagiu and Jullien(2011)]{HJ}
Hagiu, Andrei, and Bruno Jullien (2011). ``Why Do Intermediaries Divert Search?'' \emph{RAND Journal of Economics}, 42(2), 337--362.

\bibitem[Li(2026)]{Li}
Li, Wenhao (2026). ``How to Mismatch Consumers.'' \href{https://arxiv.org/abs/2611.29502}{arXiv:2611.29502}.

\bibitem[Prékopa(1973)]{Prekopa}
Prékopa, András (1973). ``On Logarithmic Concave Measures and Functions.'' \emph{Acta Scientiarum Mathematicarum (Szeged)}, 34, 335--343.

\bibitem[Roesler and Szentes(2017)]{RS}
Roesler, Anne-Katrin, and Balázs Szentes (2017). ``Buyer-Optimal Learning and Monopoly Pricing.'' \emph{American Economic Review}, 107(7), 2072--2080.

\bibitem[Zhou(2011)]{Zhou}
Zhou, Jidong (2011). ``Ordered Search in Differentiated Markets.'' \emph{International Journal of Industrial Organization}, 29(2), 253--262.

\end{thebibliography}
\end{document}